\documentclass[10pt]{amsart}
\usepackage[T1]{fontenc}
\usepackage[utf8]{inputenc}
\usepackage{lmodern}
\usepackage{amsmath,amssymb,amsthm,mathtools}
\usepackage[margin=1in]{geometry}
\usepackage{microtype}
\ifdefined\pdfinfoomitdate\pdfinfoomitdate=1\fi
\ifdefined\pdftrailerid\pdftrailerid{}\fi
\usepackage{enumitem}
\usepackage[numbers]{natbib}
\usepackage[hidelinks]{hyperref}
\usepackage{aliascnt}
\usepackage[capitalise,nameinlink]{cleveref}
\hypersetup{pdftitle={Toadwidth and the complexity of counting temporal homomorphisms},pdfauthor={Michal \v{C}ert\'{\i}k}}

\newtheorem{theorem}{Theorem}[section]
\newaliascnt{lemma}{theorem}
\newtheorem{lemma}[lemma]{Lemma}
\aliascntresetthe{lemma}
\crefname{lemma}{Lemma}{Lemmas}
\newaliascnt{proposition}{theorem}
\newtheorem{proposition}[proposition]{Proposition}
\aliascntresetthe{proposition}
\crefname{proposition}{Proposition}{Propositions}
\newaliascnt{corollary}{theorem}
\newtheorem{corollary}[corollary]{Corollary}
\aliascntresetthe{corollary}
\crefname{corollary}{Corollary}{Corollaries}
\theoremstyle{definition}
\newaliascnt{definition}{theorem}
\newtheorem{definition}[definition]{Definition}
\aliascntresetthe{definition}
\crefname{definition}{Definition}{Definitions}
\newaliascnt{example}{theorem}
\newtheorem{example}[example]{Example}
\aliascntresetthe{example}
\crefname{example}{Example}{Examples}
\newaliascnt{remark}{theorem}
\newtheorem{remark}[remark]{Remark}
\aliascntresetthe{remark}
\crefname{remark}{Remark}{Remarks}
\newaliascnt{question}{theorem}
\newtheorem{question}[question]{Question}
\aliascntresetthe{question}
\crefname{question}{Question}{Questions}

\newcommand{\ZZ}{\mathbb{Z}}
\newcommand{\QQ}{\mathbb{Q}}
\newcommand{\tw}{\operatorname{tw}}
\newcommand{\cqw}{\operatorname{cqw}}

\newcommand{\tdw}{\operatorname{tdw}}

\newcommand{\Cov}{\operatorname{Cov}}
\newcommand{\Comp}{\operatorname{Comp}}
\newcommand{\Aut}{\operatorname{Aut}}
\newcommand{\oad}{\operatorname{oad}}
\newcommand{\rk}{\operatorname{rank}}

\newcommand{\hw}{\hom_{\mathrm{w}}}
\newcommand{\hs}{\hom_{\mathrm{s}}}
\newcommand{\hsem}{\hom_{\mathrm{sem}}}
\newcommand{\shom}{\#\mathrm{Hom}}
\newcommand{\Om}{\overline{\Omega}}
\newcommand{\TempHom}{\textup{\#\textsc{TempHom}}}
\newcommand{\pHom}{\textup{\#\textsc{Hom}}}
\newcommand{\Clique}{\textup{\#\textsc{Clique}}}
\newcommand{\cpar}{\mathrm{Par}}
\newcommand{\Split}{\mathrm{Split}}
\newcommand{\ind}[1]{\mathbf{1}[#1]}
\newcommand{\abs}[1]{\lvert #1\rvert}
\newcommand{\sem}{\mathrm{sem}}

\title[Counting temporal homomorphisms]{Toadwidth and the complexity of counting temporal homomorphisms}
\author[Michal \v{C}ert\'{\i}k]{Michal \v{C}ert\'{\i}k\\{\normalfont\small\NoCaseChange{The World bank Group}}}
\date{25 December 2026}

\begin{document}

\begin{abstract}
A temporal homomorphism maps vertices and edge events of a simple graph pattern into a timestamped host, respecting prescribed equalities and a partial order on time classes. We study weak and strict counting, parameterized by the full pattern. A host-stretch realization of classical order-polynomial reciprocity makes the two variants equivalent by counting Turing reductions that keep the exact pattern, separately on simple and temporal multigraph hosts. For every recursively enumerable pattern class, all four host/semantics variants have the same counting Turing degree.

On recursively enumerable classes, unbounded connected quotient width gives $\#\mathrm W[1]$-hardness on simple hosts. We obtain dichotomies for cover graphs of bounded total cycle rank, including all Hasse forests and one selected total order per pattern; for specified mixtures of cyclic, ordinal and dense components; and for spindle orders whose incidence graphs exclude a fixed clique minor. The last result follows from a contraction-or-deletion theorem proved using regular flat walls. Threshold factor graphs give tractability and a comparison with toadwidth. The weak bounded-toadwidth algorithm of Madathil, Meeks and Roth also gives strict tractability through our semantic reduction. Stars with grid-shaped posets nevertheless have unbounded toadwidth and tractable counting. This answers a question of Madathil, Meeks and Roth: bounded toadwidth is not necessary for tractability. The unrestricted connected-quotient classification remains open.
\end{abstract}

\maketitle
\noindent\textit{Corresponding author:} \href{mailto:michal.certik@gmail.com}{\texttt{michal.certik@gmail.com}}. \textit{ORCID:} \href{https://orcid.org/0009-0008-6880-4896}{0009-0008-6880-4896}.\par\smallskip
\enlargethispage{2pt}

\section{Introduction}\label{sec:intro}

Counting small timestamped patterns is a basic task in temporal-network analysis \cite{PBL17,KKK02,HS12}. Madathil, Meeks and Roth \cite{MMR26} formulate it using homomorphisms: a pattern consists of a graph $H$, a poset $R$ of time classes and a surjection $\theta\colon E(H)\to R$. Vertex and edge-event maps preserve incidence, give equal timestamps to edges in one class, and respect comparisons weakly or strictly. Incomparable classes may tie; neither map need be injective. We consider simple loopless patterns, arbitrary equality fibres and isolates, and loopless temporal hosts whose parallel edges have distinct timestamps. The parameter is the full pattern. Hardness and equivalence mean parameterized counting Turing reductions; no closure under modifying patterns is assumed.

MMR introduced \emph{toadwidth}, the clique-width of the mixed graph on pattern edges recording incidence and comparisons \cite[Definitions~1.7--1.10]{MMR26}. They proved weak FPT counting for simple patterns of bounded toadwidth \cite[Theorem~1.12]{MMR26}, classified classes containing \emph{all} total orders on each graph of an underlying recursively enumerable class \cite[Theorem~1.15]{MMR26}, and asked whether unbounded toadwidth forces intractability in general \cite[Section~6]{MMR26}. Our patterns carry their own prescribed orders; the total-order case requires only one selected order per pattern.

\subsection{Results}

\Cref{eqv:sr} makes weak and strict counting equivalent using the \emph{same full pattern in every query}, separately on simple and temporal multigraph hosts, for every class. It realizes classical order-polynomial reciprocity by timestamp stretching and a simple-host simulation. Hence MMR's weak bounded-toadwidth algorithm also gives strict FPT unconditionally. For every recursively enumerable class, \cref{eqv:hm} equates all four host/semantics variants. Bounded-degeneracy simulation preserves the pattern; the hardness case may query other original class members. Its case split is existential, not a procedure deciding a class property from an enumerator.

The hardness parameter is \emph{connected quotient width}, $\cqw(P)$. Partition $R$ into connected sets ordered isotonically, and add to $H$ without its isolates a vertex for each part, adjacent to endpoints of its edges. The maximum treewidth of these quotients is $\cqw(P)$. Unbounded $\cqw$ on a recursively enumerable class gives $\#\mathrm W[1]$-hardness for both counts on simple hosts, with full original oracle patterns (\cref{thm:criterion}). For star-forest patterns, hardness holds already on disjoint-star hosts with isolates (\cref{thm:star-hosts}).

The incidence graph $T(P)$ consists of $H$, the class--endpoint incidences and the undirected covers of $R$. Bounded $\tw(T(P))$ gives FPT for both counts (\cref{thm:algorithm}). Large incidence treewidth forces large $\cqw$ when the cover graph has bounded \emph{total} cycle rank (\cref{thm:cycle-rank,thm:classification}); this includes all Hasse forests, with arbitrary orientations and equality fibres. The width comparison gives:
\begin{corollary}\label{cor:intro-mmr}
Let $\mathcal C$ be a recursively enumerable class of patterns of bounded total cycle rank. If $\mathcal C$ has bounded toadwidth, both counts are fixed-parameter tractable. If it has unbounded toadwidth, both counts are $\#\mathrm W[1]$-hard, already on simple hosts.
\end{corollary}

\Cref{mix:transfer,mix:classification} extend the classification to mixtures of bounded-size cyclic pieces with bounded residual total rank, bounded-size ordinal summands and dense comparison components under explicit interior-clique conditions. Threshold factor graphs give tractability and bound toadwidth (\cref{mix:toad}); the converse width implication for these mixed classes is conditional on $\mathrm{FPT}\ne\#\mathrm W[1]$.

\Cref{sp:minor-transfer} proves a contraction-or-deletion theorem for disjoint double stars in graphs excluding a fixed clique minor. Its temporal consequence classifies \emph{spindle} orders in that minor-excluded setting: nonsingleton components have a least and a greatest element with a nonempty antichain between them. The proof uses regular flat walls, a local plane-wall window and a bounded-thread lifting argument. Arbitrary equality fibres remain allowed. The unrestricted double-star problem and the full $\cqw$ classification remain open.

Unconditionally, bounded toadwidth is not necessary for fixed-parameter tractability: the grid-star class has $\cqw=2$ and unbounded toadwidth, and both counts are FPT on it (\cref{prop:grid-stars,lem:star-count}). This answers the question of MMR recalled above. In terms of hardness, counting on this class is not $\#\mathrm W[1]$-hard unless $\mathrm{FPT}=\#\mathrm W[1]$, and not $\mathrm W[1]$-hard in the sense of \cite[Section~2.3]{MMR26} unless $\mathrm{FPT}=\mathrm W[1]$. On recursively enumerable classes of bounded total cycle rank, including Hasse forests and one selected total order per pattern, the answer is affirmative: unbounded toadwidth gives $\#\mathrm W[1]$-hardness of both counts (\cref{cor:intro-mmr}). The preprint \cite{Certik26v1} also asked whether bounded $\cqw$ implies FPT on recursively enumerable classes (its Question~11.5), and whether unbounded $\tw(T(P))$ implies unbounded $\cqw$ if the blocks of the cover graphs have bounded cycle rank, or if the cover graphs have bounded treewidth (its Question~11.6). \Cref{sp:classification} answers both affirmatively for spindle classes whose incidence graphs exclude a fixed clique minor, the second in its bounded-treewidth form. \Cref{mix:transfer,mix:classification} answer the first affirmatively for every fixed mixed type, and the second for fixed mixed types with $R_2=R_{\rm free}=\emptyset$. In general both questions remain open (\cref{q:cqw,q:blocks}).

The preprint \cite{Certik26v1} already contains the connected-quotient hardness criterion, total-cycle-rank classification, width comparison and grid-star counterclass, including the star-host refinement. The same-pattern and host-model equivalences, mixed classification and spindle classification are later extensions, proved here in full.

\subsection{Methods and antecedents}\label{sec:related}

We use static homomorphism hardness \cite{DJ04,RW20}. A signed connectivity detector removes split keys without cancellation between automorphisms; ownership coordinates ensure simple hosts and actual-host normalization handles isolates. For naturally labelled posets, the full $P$-partition generating function detects connectedness \cite[Theorem~4.19]{LW21}; the expansion of \cite[Theorem~5.4]{AS21} uses fibres with a unique minimum. The detector also has classical antecedents in root cones \cite[Corollary~5.2(i)]{BFLR12}, and cone-indicator duality \cite[Theorem~2.7]{BP99}\cite[Lemma~4.6]{ArS23}. \Cref{sec:detector} proves the needed identity and states the exact relationship; the identity is not claimed as new. Reciprocity is classical \cite[Corollary~3.15.12]{Sta11}; MMR's strict-to-weak reduction modifies patterns \cite[Lemma~3.4]{MMR26}. The width comparison adapts line-graph arguments \cite{GW00,GW07}, with additional proofs for covers and equality fibres. Every nonstandard realization and structural dependency is proved below.

\section{Preliminaries}\label{sec:prelim}

For an integer $n\ge0$ let $[n]=\{1,\dots,n\}$. We write $\ind{\mathsf A}$ for the indicator of a statement $\mathsf A$, and use $0^0=1$.

\subsection{Graphs and treewidth}

Unless stated otherwise, a \emph{graph} is finite, simple and loopless. Multigraphs appear only as temporal hosts. For a graph $F$ and $X\subseteq V(F)$, $F[X]$ is the induced subgraph. A \emph{minor} of $F$ is obtained by deleting vertices and edges and contracting edges, where loops and parallel edges created by a contraction are discarded. A \emph{homomorphism} from a graph $F$ to a graph $G$ is a map $\phi\colon V(F)\to V(G)$ with $\phi(u)\phi(v)\in E(G)$ for all $uv\in E(F)$; their number is $\shom(F,G)$.

A \emph{tree decomposition} of $F$ is a pair $(\mathcal T,(X_t)_{t\in V(\mathcal T)})$ of a tree $\mathcal T$ and \emph{bags} $X_t\subseteq V(F)$ such that every vertex and every edge of $F$ is contained in some bag, and for every $v\in V(F)$ the set $\mathcal T_v=\{t:v\in X_t\}$ induces a connected subtree. Its width is $\max_t\abs{X_t}-1$, and the \emph{treewidth} $\tw(F)$ is the minimum width of a tree decomposition; the empty graph has treewidth $-1$. The \emph{degeneracy} $\delta(F)$ is the maximum, over all subgraphs $F'$ with at least one vertex, of the minimum degree of $F'$, and $0$ if $F$ has no vertices. The \emph{cycle rank} of $F$ is $\abs{E(F)}-\abs{V(F)}+c(F)$, where $c(F)$ is the number of connected components. The $k\times k$ \emph{grid} has vertex set $[k]^2$, with $(i,j)$ and $(i',j')$ adjacent when $\abs{i-i'}+\abs{j-j'}=1$.

\begin{lemma}\label{lem:tw-facts}
Let $F$ be a graph.
\begin{enumerate}[label=\textup{(\alph*)}]
\item If $F'$ is a minor of $F$, then $\tw(F')\le\tw(F)$.
\item For distinct $x,y\in V(F)$, $\tw(F+xy)\le\tw(F)+1$.
\item If $F$ has at least one vertex, then $\delta(F)\le\tw(F)$.
\item Pairwise intersecting subtrees of a tree have a common vertex. Consequently, in every tree decomposition each clique of $F$ is contained in some bag.
\item For $k\ge2$, the $k\times k$ grid has treewidth at least $k$.
\end{enumerate}
\end{lemma}

These facts are standard; for completeness, proofs are given in \cref{app:facts}.

\begin{lemma}\label{lem:rank-degeneracy}
If $F$ has cycle rank at most $d$, then $\delta(F)\le\max(2,d+1)$.
\end{lemma}

\begin{proof}
Removing an edge lowers the cycle rank by one or, if the edge is a bridge, leaves it unchanged; removing an isolated vertex leaves it unchanged. Hence every subgraph of $F$ has cycle rank at most $d$. Let $F'$ be a subgraph of minimum degree $\delta'\ge3$. Then $\abs{V(F')}\ge\delta'+1$ and $\abs{E(F')}\ge\delta'\abs{V(F')}/2$, so the cycle rank of $F'$ is at least $(\delta'/2-1)\abs{V(F')}+1\ge(\delta'/2-1)(\delta'+1)+1=(\delta'^2-\delta')/2$. Since $(\delta'^2-\delta')/2-(\delta'-1)=(\delta'-1)(\delta'-2)/2\ge0$, we get $\delta'-1\le d$.
\end{proof}

\subsection{Preorders and posets}

A \emph{preorder} $U=(B,\preccurlyeq)$ is a reflexive and transitive relation on a finite set $B$; a \emph{poset} is an antisymmetric preorder. Its \emph{comparability graph} $\Comp(U)$ has vertex set $B$, with distinct $x,y$ adjacent if $x\preccurlyeq y$ or $y\preccurlyeq x$. We call $U$ \emph{connected} if $\Comp(U)$ is connected. A set $S\subseteq B$ is an \emph{upper set} if $x\in S$ and $x\preccurlyeq y$ imply $y\in S$; lower sets are defined dually. Unions and intersections of upper sets are upper sets, and the connected components of $\Comp(U)$ are upper sets and lower sets. For $X\subseteq B$, $U[X]$ is the induced preorder. A map $f$ from $B$ to a totally ordered set is \emph{isotone} on $U$ if $x\preccurlyeq y$ implies $f(x)\le f(y)$.

Let $R$ be a finite poset. An element $y$ \emph{covers} $x$, written $x\lessdot y$, if $x<y$ and no $z$ satisfies $x<z<y$. The \emph{cover graph} $\Cov(R)$ is the undirected graph on $R$ whose edges are the pairs $\{x,y\}$ with $x\lessdot y$; orienting each such edge from $x$ to $y$ gives the \emph{Hasse orientation}. Since $R$ is finite, if $x<y$ there is a \emph{saturated chain} $x=z_0\lessdot z_1\lessdot\dots\lessdot z_\ell=y$, and all its elements lie in the interval $[x,y]=\{z:x\le z\le y\}$. The Hasse orientation has no directed cycle, by antisymmetry. An element is \emph{interior} if it is neither minimal nor maximal, equivalently if $a<x<c$ for some $a,c\in R$. The \emph{total cycle rank} of a pattern with poset $R$ is the cycle rank of $\Cov(R)$, summed over all cover components. A set $X\subseteq R$ is \emph{convex} if $x,y\in X$ and $x\le z\le y$ imply $z\in X$.

\begin{lemma}\label{lem:convex-connected}
If $X\subseteq R$ is convex, then $R[X]$ is connected if and only if the induced subgraph $\Cov(R)[X]$ is connected. Moreover, $\Cov(R)$ and $\Comp(R)$ have the same connected components.
\end{lemma}

\begin{proof}
Every edge of $\Cov(R)[X]$ is an edge of $\Comp(R[X])$. Conversely, if $x<y$ are elements of $X$, a saturated chain from $x$ to $y$ lies in $[x,y]\subseteq X$ and is a path in $\Cov(R)[X]$. For $X=R$ these two observations show that $\Cov(R)$ and $\Comp(R)$ have the same connected components.
\end{proof}

For a finite poset $U$, let $\Omega_U(s)$ and $\Om_U(s)$ count, respectively, weakly and strictly isotone maps $U\to[s]$. The binomial polynomial is $\binom{x}{d}=x(x-1)\cdots(x-d+1)/d!$.

\begin{lemma}[Order-polynomial reciprocity {\cite[Corollary~3.15.12]{Sta11}}]\label{lem:strict-poly}
For a poset $U$ on $d$ elements, $\Omega_U$ and $\Om_U$ are polynomials of degree $d$ and
\[
\Omega_U(-s)=(-1)^d\Om_U(s),\qquad \Om_U(-1)=(-1)^d.
\]
For $d=0$ both are $1$; for $d>0$ both vanish at $0$.
\end{lemma}

Stanley's order-reversing convention gives the same counts by reversing $[s]$. The special value follows from $\Omega_U(1)=1$. For preorders, maps are constant on equivalence classes, so the sign is the number of classes, not the size of the underlying set; this is also Foissy's formulation \cite[Definition~21, Proposition~22 and Theorem~38]{Foi19}.

\subsection{Temporal hosts, patterns and homomorphisms}

\begin{definition}[Temporal host]\label{def:temporal-host}
A \emph{temporal host} $\Gamma$ consists of a finite vertex set $V(\Gamma)$, a finite edge set $E(\Gamma)$, an assignment of a set of two distinct endpoints to each edge, and a timestamp map $\tau\colon E(\Gamma)\to\{1,2,\dots\}$ such that distinct edges with the same pair of endpoints have distinct timestamps. The host is \emph{simple} if no two edges have the same endpoints.
\end{definition}

Edges with different endpoint pairs may share a timestamp. This is the model of \cite[Definition~2.1]{MMR26}. In a host, an edge is determined by its pair of endpoints and its timestamp.

\begin{definition}[Pattern]\label{def:pattern}
A \emph{pattern} is a triple $P=(H,R,\theta)$, where $H$ is a finite simple loopless graph, $R$ is a finite poset and $\theta\colon E(H)\to R$ is surjective. The elements of $R$ are the \emph{time classes} of $P$. We write $N=\abs{E(H)}$ and $h=\abs{R}$, we let $z$ be the number of isolated vertices of $H$, $H^\circ$ the graph obtained by deleting them, and $r=\abs{V(H^\circ)}$. The \emph{preorder of $P$} is the relation $\preccurlyeq$ on $E(H)$ defined by $e\preccurlyeq f$ if $\theta(e)\le_R\theta(f)$; its equivalence classes are the fibres of $\theta$. The size $\abs P$ is the length of a standard encoding of $P$.
\end{definition}

\begin{definition}[Temporal homomorphism]\label{def:hom}
Let $P=(H,R,\theta)$ be a pattern and $\Gamma$ a temporal host. A \emph{weak homomorphism} from $P$ to $\Gamma$ is a pair $(\nu,\xi)$ of maps $\nu\colon V(H)\to V(\Gamma)$ and $\xi\colon E(H)\to E(\Gamma)$ such that for each edge $e=uv$ the endpoints of $\xi(e)$ are $\nu(u)$ and $\nu(v)$, and $\tau(\xi(e))\le\tau(\xi(f))$ whenever $\theta(e)\le\theta(f)$. It is a \emph{strict homomorphism} if in addition $\tau(\xi(e))<\tau(\xi(f))$ whenever $\theta(e)<\theta(f)$. We write $\hw(P,\Gamma)$ and $\hs(P,\Gamma)$ for their numbers, and $\hsem$ with $\sem\in\{\mathrm w,\mathrm s\}$ when a statement applies to both.
\end{definition}

In both semantics, edges in one time class receive equal timestamps, which does not mean that they receive equal host edges, and edges in incomparable classes are unconstrained and may tie. Neither $\nu$ nor $\xi$ needs to be injective. The weak semantics is that of \cite[Definition~2.4]{MMR26}; the strict homomorphisms are those of \cite[Definition~3.3]{MMR26}. For a total order $R$ and bijective $\theta$, strict homomorphisms are the homomorphisms of totally ordered patterns in \cite[Section~2.2]{MMR26}. The patterns of \cite[Definition~2.3]{MMR26} may have parallel edges; we only consider simple loopless patterns, as \cite[Theorem~1.12]{MMR26} does for its algorithm.

Isolated vertices are mapped independently, so with $P^\circ=(H^\circ,R,\theta)$,
\begin{equation}\label{eq:isolates}
\hsem(P,\Gamma)=\abs{V(\Gamma)}^{z}\,\hsem(P^\circ,\Gamma).
\end{equation}
If $N=0$, then $R$ is empty by surjectivity and $\hsem(P,\Gamma)=\abs{V(\Gamma)}^{\abs{V(H)}}$. If $N\ge1$ and $\Gamma$ has no edges, the count is $0$.

The following lemma shows that one query about a pattern on a product host determines the number of static homomorphisms from its underlying graph. For a pattern $P$, fix an injective isotone map $\ell\colon R\to[h]$, which exists by taking a linear extension, and let $\Gamma_P$ be the simple temporal host with underlying graph $H$ in which the edge $e$ has timestamp $\ell(\theta(e))$. For a graph $G$, the \emph{product} $\Gamma_P\times G$ is the simple temporal host with vertex set $V(H)\times V(G)$ in which $(u,a)$ and $(v,b)$ are joined by an edge if $uv\in E(H)$ and $ab\in E(G)$, with the timestamp of $uv$ in $\Gamma_P$.

\begin{lemma}\label{lem:static-product}
For every pattern $P$, every graph $G$ and $\sem\in\{\mathrm w,\mathrm s\}$, we have $\hsem(P,\Gamma_P\times G)=\hsem(P,\Gamma_P)\cdot\shom(H,G)$ and $\hsem(P,\Gamma_P)\ge1$.
\end{lemma}

\begin{proof}
Both hosts are simple, so an edge map is determined by the vertex map. A vertex map $\nu=(\nu_1,\nu_2)$ into $\Gamma_P\times G$ extends to a homomorphism exactly when $\nu_1(u)\nu_1(v)\in E(H)$ and $\nu_2(u)\nu_2(v)\in E(G)$ for every $uv\in E(H)$ and the timestamps satisfy the temporal condition. The timestamp of the image of $uv$ is that of $\nu_1(u)\nu_1(v)$ in $\Gamma_P$. Hence $\nu$ is a homomorphism if and only if $\nu_1$ induces a homomorphism into $\Gamma_P$ and $\nu_2\in\mathrm{Hom}(H,G)$; this includes isolated vertices, whose images are arbitrary pairs. The identity of $H$ is a homomorphism from $P$ to $\Gamma_P$ in both semantics because $\ell$ is injective and isotone.
\end{proof}

\subsection{Parameterized counting complexity}

We follow \cite{FG04,FG06} and \cite[Section~2.3]{MMR26}. A parameterized counting problem is a function $A$ from inputs to rational numbers together with a computable parameterization $\kappa$. It is \emph{fixed-parameter tractable} (FPT) if it can be computed in time $f(\kappa(x))\abs{x}^{O(1)}$ for a computable $f$. A \emph{parameterized Turing reduction} from $(A,\kappa)$ to $(A',\kappa')$ is an algorithm with an oracle for $A'$ that computes $A$ in time $f(\kappa(x))\abs x^{O(1)}$ such that every oracle query $y$ satisfies $\kappa'(y)\le g(\kappa(x))$, for computable $f,g$; for counting problems we also call it a parameterized counting Turing reduction. The problem $\Clique$ asks for the number of $k$-cliques of a graph, with parameter $k$. A problem is $\#\mathrm W[1]$-\emph{hard} if $\Clique$ has a parameterized Turing reduction to it, and \emph{$\mathrm{FPT}\neq\#\mathrm W[1]$} means that $\Clique$ is not FPT. A problem is $\mathrm W[1]$-hard in the sense of \cite[Section~2.3]{MMR26} if the decision version of the clique problem reduces to it by a parameterized Turing reduction; since the decision version reduces to $\Clique$ with one query, every $\#\mathrm W[1]$-hard problem is $\mathrm W[1]$-hard in this sense. We write $\mathrm{FPT}\ne\mathrm W[1]$ for the assumption that the decision version of the clique problem is not FPT. For the same reason, $\mathrm{FPT}\ne\mathrm W[1]$ implies $\mathrm{FPT}\ne\#\mathrm W[1]$.

Patterns $(H,R,\theta)$ and $(H',R',\theta')$ are \emph{isomorphic} if there are a graph isomorphism $\phi\colon H\to H'$ and a poset isomorphism $\psi\colon R\to R'$ with $\theta'(\phi(u)\phi(v))=\psi(\theta(uv))$ for every edge $uv$ of $H$; isomorphic patterns have the same homomorphism counts and the same values of all width parameters in this paper. A class of patterns or graphs is \emph{recursively enumerable} if some algorithm outputs a sequence of members of the class that contains every member up to isomorphism. For a class $\mathcal C$ of patterns, $\TempHom_{\sem}(\mathcal C)$ is the problem that, given $P\in\mathcal C$ and a temporal host $\Gamma$, asks for $\hsem(P,\Gamma)$, with parameter $\abs P$. Its restriction to simple hosts requires $\Gamma$ to be simple. For a class $\mathcal F$ of graphs, $\pHom(\mathcal F)$ asks, given $F\in\mathcal F$ and a graph $G$, for $\shom(F,G)$, with parameter $\abs F$.

\begin{theorem}[Dalmau and Jonsson {\cite{DJ04}}; see {\cite[Theorem~A.1]{RW20}}]\label{thm:dj}
Let $\mathcal F$ be a recursively enumerable class of graphs of unbounded treewidth. Then $\pHom(\mathcal F)$ is $\#\mathrm W[1]$-hard under parameterized Turing reductions.
\end{theorem}

Further external inputs are the excluded grid theorem (\cref{thm:wall}), nice tree decompositions \cite[Lemma~7.4]{CFK15}, and the flat-wall and plane-embedding theorems cited at their use in \cref{sp:minor-transfer}.

\section{Changing semantics and host models}\label{eqv:section}

The weak and strict variants have the same counting complexity even on classes
not closed under any modification of their patterns. We first prove this with
the \emph{same pattern in every query}. The subsequent comparison of host models
has a weaker same-class guarantee in its hardness case. Throughout this section
put $v=\abs{V(H)}$, $N=\abs{E(H)}$, and $h=\abs R$. For a host write
$n=\abs{V(\Gamma)}$, $M=\abs{E(\Gamma)}$, and $q=\abs{\tau(E(\Gamma))}$.
Edgeless patterns have count $n^v$, with $0^0=1$, and edged patterns on
event-empty hosts have count zero; these cases are returned directly.

\subsection{Reciprocity and same-pattern reductions}

For $s\ge1$ let $\Gamma^{[s]}$ replace each event $e$ of $\Gamma$ by $s$ events
$(e,i)$ with the same endpoints and timestamp $(\tau(e),i)$, ordered
lexicographically. Equal pairs receive equal ranks when these timestamps are
encoded as positive integers; no colour or endpoint coordinate breaks ties.
Distinct original parallel events have distinct first coordinates, so this is
a legal temporal host, although generally not a simple one.

\begin{lemma}[Temporal reciprocity]\label{eqv:reciprocity}
For $N\ge1$ there are polynomials $F_{\mathrm w},F_{\mathrm s}$ of degree at
most $h$ such that $F_{\sem}(s)=\hsem(P,\Gamma^{[s]})$ for positive integers $s$,
$F_{\sem}(0)=0$, and
\[
 F_{\mathrm w}(-s)=(-1)^hF_{\mathrm s}(s).
\]
Consequently, if $\sigma,\bar\sigma$ are the two semantics in either order, then
\begin{equation}\label{eqv:interpolation}
 \hom_{\bar\sigma}(P,\Gamma)=
 \sum_{i=1}^{h}(-1)^{h+i}\binom{h+1}{i+1}
                  \hom_\sigma(P,\Gamma^{[i]}).
\end{equation}
\end{lemma}

\begin{proof}
Write $\Omega_U$ and $\Om_U$ for the weak and strict order polynomials of a
finite poset $U$. Classical order-polynomial reciprocity
\cite[Corollary~3.15.12]{Sta11} states
$\Omega_U(-s)=(-1)^{\abs U}\Om_U(s)$; both have degree $\abs U$ and vanish at
zero when $U$ is nonempty.
Fix a weak homomorphism $\phi=(\nu,\xi)$ to $\Gamma$. Surjectivity of $\theta$
defines its timestamp map $\gamma_\phi\colon R\to\tau(E(\Gamma))$.
For each timestamp $t$ let $U_t=R[\gamma_\phi^{-1}(t)]$.
A lift of $\phi$ to $\Gamma^{[s]}$ chooses one coordinate in $[s]$ per time
class. Its image of an edge $e$ is the unique event
$(\xi(e),i_{\theta(e)})$. Inside $U_t$ these coordinates must be weakly or
strictly isotone, respectively. Across distinct coarse timestamps all required
inequalities hold strictly already. Conversely, forgetting the last coordinate
of either kind of lifted homomorphism gives a weak $\phi$. Thus
\[
 F_{\mathrm w}(s)=\sum_{\phi\ {\rm weak}}\prod_t\Omega_{U_t}(s),
 \qquad
 F_{\mathrm s}(s)=\sum_{\phi\ {\rm weak}}\prod_t\Om_{U_t}(s).
\]
The induced fibre posets partition $R$, so every product has degree at most
$h$, vanishes at zero, and receives the same reciprocity sign $(-1)^h$.
This proves the polynomial assertions, including multiplicities from isolated
vertices and individual edge maps. At $s=1$ the host is $\Gamma$ up to timestamp
relabeling. For a polynomial $p$ of degree at most $h$, the Lagrange coefficient
at $-1$ of node $i\in\{0,\ldots,h\}$ is
$\prod_{j\ne i}(-1-j)/(i-j)=(-1)^i\binom{h+1}{i+1}$.
Apply this formula to $F_\sigma$ and use its known zero value at node $0$.
\end{proof}

To keep the oracle hosts simple we use ownership coordinates, as in
\cref{lem:simple-host}. The following common construction also handles the
host-model comparison.

\begin{lemma}[Simple realization]\label{eqv:realization}
Assume $N,M\ge1$. Fix an owner endpoint $o(e)$ for every edge of $H$, and put
$O_u=o^{-1}(u)$, $d_u=\abs{O_u}$.
\begin{enumerate}[label=\textup{(\alph*)}]
\item If $\Gamma$ is simple and $s\ge1$, there is a simple host $K$ with at most
$vns^N$ vertices and $2NMs^N$ edges such that
\[
 \sum_{S\subseteq V(H)}(-1)^{v-\abs S}\hsem(P,K[S])
       =\abs{\Aut(H)}\,\hsem(P,\Gamma^{[s]}).
\]
\item For any temporal host $\Gamma$, if $d_u\le t$ for every $u$, there is a
simple host $K$ with at most $vnq^t$ vertices and $Nn^2q^{2t}$ edges such that
\[
 \sum_{S\subseteq V(H)}(-1)^{v-\abs S}\hsem(P,K[S])
       =\abs{\Aut(H)}\,\hsem(P,\Gamma).
\]
\end{enumerate}
Here $K[S]$ is the subhost induced by vertex colours in $S$. All coordinate
slots of retained vertices remain present.
\end{lemma}

\begin{proof}
Use alphabet $A=[s]$ in (a), and $A=\tau(E(\Gamma))$ in (b). The vertices of
$K$ are $(u,a,\lambda)$ with $u\in V(H)$, $a\in V(\Gamma)$ and
$\lambda\colon O_u\to A$. For $e=uw\in E(H)$ and a pair of clones with colours
$u,w$ and base vertices $a,b$, let $c$ be the coordinate of $e$ at its owner.
In (a), join the pair if $\Gamma$ has edge $ab$, and use timestamp
$(\tau(ab),c)$. In (b), join it if $\Gamma$ has an event with endpoints $a,b$
and timestamp $c$, and use timestamp $c$. Every assignment of the two base
endpoints is considered, so both orientations of every host edge are present.
There are no other edges. A clone pair determines its colour edge because
$H$ is simple. In (a) its base edge is unique because $\Gamma$ is simple;
in (b) its owner coordinate determines a unique candidate timestamp.
Consequently $K$ is simple and loopless in both cases.

Inclusion--exclusion counts precisely the homomorphisms whose colour map is
onto $V(H)$: an image colour set $C$ has coefficient
$\sum_{S\supseteq C}(-1)^{v-\abs S}=\ind{C=V(H)}$.
Such a colour map $\alpha$ is a bijective endomorphism of $H$.
It injects the finite edge set into itself and therefore permutes it, so
$\alpha\in\Aut(H)$.

Fix this static automorphism. Projecting a surviving map to the base vertices
and its edge timestamps gives a homomorphism into $\Gamma^{[s]}$ in (a),
or into $\Gamma$ in (b). The corresponding event is unique by the
endpoint--timestamp convention. Conversely, given such a homomorphism, send
source vertex $x$ to a clone of colour $\alpha(x)$ and its prescribed base
image. For each $f\in O_{\alpha(x)}$, set the coordinate indexed by $f$ equal
to the stretch coordinate of the image of $\alpha^{-1}(f)$ in (a), or to
its timestamp in (b). This is an edge incident with $x$, and every slot is
used exactly once because $\alpha$ permutes $E(H)$. The required clone edges
then exist with exactly the prescribed timestamps. This uniquely inverts the
projection and preserves all equality and order constraints, without requiring
$\alpha$ to preserve $\theta$, $R$ or the ownership.
Each static automorphism therefore contributes exactly the desired count.

The full colour set includes isolates; they have one empty coordinate tuple
per base vertex. Thus the displayed identities require no isolate
normalization. Rebuilding shorter coordinate tuples separately for $K[S]$
would invalidate inclusion--exclusion and is not done.
The vertex counts are $n\sum_u\abs A^{d_u}$.
In (a) the edge count is $2M\sum_{uw\in E(H)}s^{d_u+d_w}\le2NMs^N$,
since distinct ownership sets are disjoint. In (b) examining all clone pairs
gives at most $n^2\sum_{uw\in E(H)}q^{d_u+d_w}\le Nn^2q^{2t}$ candidates.
\end{proof}

\begin{theorem}[Same-pattern semantic equivalence]\label{eqv:sr}
For every class $\mathcal C$ of patterns, weak and strict counting are
equivalent under parameterized counting Turing reductions, both on all
temporal hosts and separately on simple hosts. Every oracle query retains the
exact full input pattern. No closure or recursive-enumerability assumption is
needed. For an edged pattern the reductions use at most $h$ queries on all
hosts and $h2^v$ queries on simple hosts.
\end{theorem}

\begin{proof}
Use \cref{eqv:interpolation} directly on all hosts. For a simple input host,
compute each stretched count by \cref{eqv:realization}(a), dividing by the
positive pattern-computable integer $\abs{\Aut(H)}$.
Here $s\le h$ is parameter-bounded, so arbitrary ownership gives hosts with
$f(\abs P)n$ vertices and $f(\abs P)M$ edges. Both constructions therefore
take fixed-parameter time and leave $P$ unchanged.
\end{proof}

The reciprocity identity is classical. Madathil, Meeks and Roth
\cite[Lemma~3.4]{MMR26} already express strict counts using weak counts of
\emph{modified patterns}, identifying time classes. The distinction in
\cref{eqv:sr} is that its oracle patterns remain unchanged, including on simple
hosts. In particular their weak algorithm \cite[Theorem~1.12]{MMR26} gives
\emph{both} counts in FPT time on every class of bounded toadwidth, with no
complexity-separation assumption.

\subsection{Four-regime equivalence}

\begin{theorem}\label{eqv:hm}
For every recursively enumerable class $\mathcal C$, the weak and strict
counting problems on all temporal hosts and on simple hosts have the same
parameterized counting Turing degree. If the underlying graphs have uniformly
bounded degeneracy, all these reductions can keep the input pattern unchanged.
For unbounded underlying treewidth, all four problems are Turing-equivalent to
$\Clique$; reductions through this case may query other full members of
$\mathcal C$.
\end{theorem}

\begin{proof}
\emph{Bounded degeneracy.}
If the underlying graphs have degeneracy at most a class-wide constant $t$,
repeatedly delete a vertex of degree at most $t$, reverse the deletion order,
and let the later endpoint in the reversed order own each edge.
Each vertex then owns at most $t$ edges: these are precisely its edges to
vertices still present when it was deleted.
\Cref{eqv:realization}(b) gives the same-pattern reduction from arbitrary to
simple hosts. After timestamp indexing, at most $2^v$ queries and
$f(\abs P)(n+M+1)^{2t+2}$ RAM operations suffice. This is a class-wide exponent,
not a bound valid with an arbitrary pattern-dependent $t$.
The reverse reduction is inclusion of simple hosts, and \cref{eqv:sr}
changes semantics.

\emph{Membership through cliques.}
For any $P,\Gamma$, make $k=v+h+N$ variables: $X_u$ with domain $V(\Gamma)$
for each $u\in V(H)$, $T_x$ with domain $\tau(E(\Gamma))$ for each $x\in R$,
and $Y_e$ with domain the $2M$ oriented individual host events for each
$e\in E(H)$. Fix an orientation $e=(u,w)$ of each pattern edge. Binary
constraints require the endpoints of $Y_e$ to equal $X_u,X_w$, its timestamp
to equal $T_{\theta(e)}$, and $T_x\le T_y$ (respectively $T_x<T_y$) whenever
$x<y$. Build the $k$-partite graph of domain values, with no edges within
parts and an edge between values in different parts exactly when all their
binary constraints hold. A $k$-clique chooses one value per part and is
exactly a satisfying assignment. Its event orientations are uniquely forced
by looplessness, and its class timestamps by surjectivity of $\theta$.
Thus the reduction to $\Clique$ is parsimonious, with no factor $2^N$ or $k!$.
The graph has $vn+hq+2NM$ vertices and at most quadratically many edges.

\emph{Unbounded underlying treewidth.}
Fix an enumerator of $\mathcal C$. Select a computable sequence $P_i$ whose
underlying graphs $H_i$ satisfy
$\tw(H_i)\ge\max(i,\tw(H_{i-1})+1)$, starting with $\tw(H_0)=-1$.
Every search terminates. The class $\mathcal F$ of graphs isomorphic to some
$H_i$ is recursively enumerable and has unbounded treewidth.
For a promised $F\in\mathcal F$ on $m$ vertices, any matching index satisfies
$i\le\tw(F)\le m-1$. Computing the first $m-1$ witnesses and testing
isomorphism recovers a corresponding full $P_i$ in a computable function of
$m$, including a computable bound on $\abs{P_i}$.
By \cref{thm:dj}, $\pHom(\mathcal F)$ is $\#\mathrm W[1]$-hard.
The simple product host of \cref{lem:static-product} gives
\[
 \shom(H_i,G)=
 \frac{\hsem(P_i,\Gamma_{P_i}\times G)}
      {\hsem(P_i,\Gamma_{P_i})}.
\]
The denominator is positive and computable from $P_i$; isolates are included
in that identity. This reduces $\pHom(\mathcal F)$ to either simple-host
problem using only full members of $\mathcal C$. Composing with clique
membership proves the claimed equivalences in this case.

Every fixed class has either bounded underlying treewidth, hence bounded
degeneracy, or unbounded underlying treewidth. The two cases prove the theorem.
No algorithm deciding the case from an arbitrary enumerator is asserted.
\end{proof}

The hardness part is the static-product argument also used in
\cref{thm:criterion}; the theorem adds the same-pattern host simulation and
the reverse reduction through cliques. All results compare counting Turing
degrees, not parsimonious equivalence or a characterization of the FPT classes.
Input scanning, timestamp sorting and event indexing incur their own polynomial
cost. Counts on a host are at most $n^vq^h$, since endpoints and a timestamp
determine an event. On the constructed hosts, intermediate counts and
coefficients have $f(\abs P)+O_P(\log(n+M+2))$ bits.
Exact arithmetic adds polynomial logarithmic overhead to the RAM bounds;
original timestamp bit lengths remain part of the input size.

\section{Incidence graphs, connected quotients and toadwidth}\label{sec:quotients}

Throughout this section $P=(H,R,\theta)$ is a pattern.

\begin{definition}[Incidence graph]\label{def:T}
The \emph{incidence graph} $T(P)$ has vertex set $V(H)\sqcup R$. Its edges are the edges of $H$, the pairs $\{u,x\}$ for which $u\in V(H)$ is an endpoint of some edge $e$ with $\theta(e)=x$, and the edges of $\Cov(R)$. More generally, for a graph $F$ with vertex set $R$ let $T_F(P)$ be the graph defined in the same way with $F$ in place of $\Cov(R)$; thus $T(P)=T_{\Cov(R)}(P)$.
\end{definition}

For every edge $e=uv$ of $H$ the triangle $\{u,v,\theta(e)\}$ lies in $T(P)$. When $\theta$ is a bijection we identify $R$ with $E(H)$, and $T(P)$ is the graph of vertices and edge events of $H$ with the cover edges added. A time class may be incident with arbitrarily many vertices of $H$.

\begin{definition}[Connected isotone partitions and quotients]\label{def:quotient}
An \emph{ordered partition} of $R$ is a sequence $C=(C_1,\dots,C_m)$ of nonempty pairwise disjoint sets with union $R$; let $\pi\colon R\to[m]$ map each element to the index of its part. The ordered partition is \emph{isotone} if $\pi$ is isotone on $R$, and \emph{connected} if every $R[C_j]$ is connected. Its \emph{quotient} $Q_C$ is the graph with vertex set $V(H^\circ)\sqcup[m]$ whose edges are the edges of $H$ and the pairs $\{x,j\}$ for which $x$ is an endpoint of an edge $e$ with $\theta(e)\in C_j$. For an unordered partition $\mathcal P$ of $R$ the quotient $Q_{\mathcal P}$ is defined in the same way, with one vertex per part. The \emph{connected quotient width} $\cqw(P)$ is the maximum of $\tw(Q_C)$ over all connected isotone ordered partitions $C$ of $R$.
\end{definition}

If $N=0$, the only ordered partition of $R=\emptyset$ is the empty sequence, its quotient is the empty graph, and $\cqw(P)=-1$. If $N\ge1$, the singletons of $R$ listed along a linear extension form a connected isotone ordered partition, so the maximum is taken over a nonempty set; moreover every quotient contains a triangle and has treewidth at least $2$. If $C$ is isotone, every part is convex: if $x\le z\le y$ with $\pi(x)=\pi(y)=j$, then $j\le\pi(z)\le j$. By \cref{lem:convex-connected}, a part of an isotone ordered partition is connected exactly when it induces a connected subgraph of $\Cov(R)$.

Forgetting the order of the parts, the partitions that occur in \cref{def:quotient} are the partitions of $R$ that are \emph{connected} and \emph{compatible} in the sense of Stanley \cite[Section~1]{Sta86}: every part induces a connected subposet, and the transitive closure of the relation $A\to A'$ on distinct parts, which holds if $x<y$ for some $x\in A$ and $y\in A'$, is antisymmetric. Indeed, an ordering of the parts is isotone exactly when $A\to A'$ implies that $A$ comes before $A'$, and such an ordering exists exactly when this relation has no directed cycle. In Stanley's description of the faces of the order polytope, which he attributes to Geissinger, the closed face partitions of the poset with a least and a greatest element adjoined are exactly the connected compatible partitions \cite[Theorem~1.2]{Sta86}; for preorders, the corresponding notion is Foissy's compatible equivalence relation \cite[Definition~15]{Foi19}. The quotient $Q_C$ records more than the partition: it also contains $H^\circ$ and the incidences of the parts with the endpoints of edges.

\begin{lemma}\label{lem:quotient-minor}
Let $F$ be a graph on $R$ and $\mathcal P$ a partition of $R$ such that every part induces a connected subgraph of $F$. If $N\ge1$, then $Q_{\mathcal P}$ is a minor of $T_F(P)$. In particular $\cqw(P)\le\tw(T(P))$ for every pattern $P$.
\end{lemma}

\begin{proof}
Delete the isolated vertices of $H$; they are isolated in $T_F(P)$. In each part, contract the edges of a spanning tree of the subgraph of $F$ induced by the part, and then delete all remaining edges between elements of $R$. Each part becomes a single vertex, which is adjacent to $x\in V(H^\circ)$ exactly when some class in the part is incident with $x$. Edges of $H$ are unaffected. The result is $Q_{\mathcal P}$. For the second statement, if $N=0$ then $\cqw(P)=-1$; otherwise take $F=\Cov(R)$ and use \cref{lem:convex-connected} and \cref{lem:tw-facts}(a).
\end{proof}

\subsection{Toadwidth}

We recall the definitions of \cite[Definitions~1.7--1.10]{MMR26}. A \emph{mixed graph} has undirected edges and directed arcs. A labelled mixed graph is a mixed graph with a map $\mu$ from its vertices to the positive integers. The operations are: $\mathrm{intro}_i(v)$, creating a vertex $v$ with label $i$; $\mathrm{union}$, the disjoint union of two labelled mixed graphs $(M_1,\mu_1)$ and $(M_2,\mu_2)$, allowed only if $\mu_1(V(M_1))\cap\mu_2(V(M_2))=\emptyset$; $\mathrm{relabel}_{i,j}$, changing every label $i$ to $j$; $\text{e-join}_{i,j}$, adding an edge between every vertex of label $i$ and every vertex of label $j$; and $\text{a-join}_{i,j}$, adding an arc from every vertex of label $i$ to every vertex of label $j$. In the last three operations $i\ne j$. A \emph{$k$-expression} is a sequence of these operations using at most $k$ labels, and the \emph{clique-width} of a mixed graph $M$ is the least $k$ such that some $k$-expression constructs $M$ (up to the labels).

\begin{definition}[Toadwidth {\cite[Definitions~1.9 and~1.10]{MMR26}}]\label{def:toad}
The \emph{order-augmented dual} $\oad(P)$ is the mixed graph with vertex set $E(H)$, an undirected edge between distinct $e,f$ that share an endpoint, and an arc from $e$ to $f$ for distinct $e,f$ with $\theta(e)\le\theta(f)$. The \emph{toadwidth} $\tdw(P)$ is the clique-width of $\oad(P)$ if $N\ge1$, and $0$ if $N=0$.
\end{definition}

Two distinct edges in one time class are joined by arcs in both directions; between edges of distinct classes there is at most one arc. A pattern with at least one edge has toadwidth at least one.

\section{A signed chain detector for connectivity}\label{sec:detector}

Let $B$ be a finite nonempty set. A \emph{weight} on $B$ is a map $v\colon B\to\ZZ$ with $v(B)=0$, where $v(S)=\sum_{q\in S}v(q)$. It is \emph{generic} if $v(S)\ne0$ for every $S$ with $\emptyset\ne S\subsetneq B$. A set $S\subseteq B$ is \emph{negative} if $v(S)<0$; a negative set is nonempty and proper. A \emph{flag} is a sequence $\mathcal S=(S_1,\dots,S_p)$, $p\ge0$, of negative sets with $S_1\subsetneq S_2\subsetneq\dots\subsetneq S_p$; its \emph{length} is $\abs{\mathcal S}=p$, and the empty flag has length $0$. The \emph{level vector} of $\mathcal S$ is
\[
c_{\mathcal S}(q)=\abs{\{i\in[p]:q\in S_i\}}\qquad(q\in B).
\]
For $q\in S_i$ we have $q\in S_{i'}$ for all $i'\ge i$, so $\{q:c_{\mathcal S}(q)\ge p-i+1\}=S_i$ for $i\in[p]$. Hence $\mathcal S$ is determined by $c_{\mathcal S}$, whose values lie in $\{0,\dots,\abs B-1\}$, and there are at most $\abs B^{\abs B}$ flags. For a preorder $U$ on $B$ define
\[
D_v(U)=\sum_{\mathcal S}(-1)^{\abs{\mathcal S}}\,\ind{c_{\mathcal S}\text{ is isotone on }U},
\]
the sum running over all flags, including the empty one.

\begin{lemma}\label{lem:flag}
Let $v$ be a weight on $B$ and $U$ a preorder on $B$. Then $D_v(U)=1$ if $U$ has no negative upper set, and $D_v(U)=0$ otherwise.
\end{lemma}

\begin{proof}
The level vector $c_{\mathcal S}$ is isotone on $U$ if and only if every $S_i$ is an upper set of $U$. Indeed, if every $S_i$ is an upper set and $q\preccurlyeq q'$, then $q'$ lies in every $S_i$ containing $q$, so $c_{\mathcal S}(q)\le c_{\mathcal S}(q')$; conversely, every $S_i$ is a superlevel set of $c_{\mathcal S}$, and superlevel sets of isotone maps are upper sets. Let $\mathcal U$ be the set of negative upper sets of $U$, ordered by inclusion. Then $D_v(U)=\sum_{\mathcal K}(-1)^{\abs{\mathcal K}}$, where $\mathcal K$ runs over the chains of $\mathcal U$, including the empty chain. If $\mathcal U=\emptyset$, only the empty chain occurs and $D_v(U)=1$.

Suppose $\mathcal U\neq\emptyset$. Choose an upper set $M$ of $U$ minimizing $v(M)$ among all upper sets, including $\emptyset$ and $B$. Then $v(M)<0$, so $M\in\mathcal U$. For $A\in\mathcal U$ the set $A\cap M$ is an upper set, so $v(A\cap M)\ge v(M)$, and
\[
v(A\cup M)=v(A)+v(M)-v(A\cap M)\le v(A)<0.
\]
Hence $\varphi(A)=A\cup M$ defines a map $\varphi\colon\mathcal U\to\mathcal U$ with $A\subseteq\varphi(A)$, $\varphi(A)\subseteq\varphi(A')$ for $A\subseteq A'$, and $\varphi(\varphi(A))=\varphi(A)$. Let $A_1,\dots,A_t$ be the elements of $\mathcal U$ with $\varphi(A_i)\ne A_i$, listed so that $A_i\supsetneq A_j$ implies $i<j$. Put $\mathcal U_i=\mathcal U\setminus\{A_1,\dots,A_i\}$ and let $\Sigma_i$ be the signed number of chains of $\mathcal U_i$.

We claim $\Sigma_{i-1}=\Sigma_i$ for $i\in[t]$. The chains of $\mathcal U_{i-1}$ not containing $A_i$ are the chains of $\mathcal U_i$, so it suffices to show that the chains of $\mathcal U_{i-1}$ containing $A_i$ have signed sum zero. The set $\varphi(A_i)$ is fixed by $\varphi$, so it lies in $\mathcal U_{i-1}$, and $\varphi(A_i)\supsetneq A_i$. Let $\mathcal K$ be a chain of $\mathcal U_{i-1}$ containing $A_i$ and let $Y\in\mathcal K$. If $Y\supsetneq A_i$, then $Y$ is not among $A_1,\dots,A_{i-1}$ and, by the choice of the listing, not among $A_{i+1},\dots,A_t$; so $Y$ is fixed and $Y=\varphi(Y)\supseteq\varphi(A_i)$. If $Y\subseteq A_i$, then $Y\subsetneq\varphi(A_i)$. Hence adding $\varphi(A_i)$ to $\mathcal K$, or removing it, gives again a chain of $\mathcal U_{i-1}$ containing $A_i$. This toggle is an involution that changes the length by one, which proves the claim.

Finally $\mathcal U_t$ is the set of fixed points of $\varphi$, that is, the negative upper sets containing $M$, and $M$ is its least element. Toggling $M$ is an involution on all chains of $\mathcal U_t$ that changes the length by one, so $\Sigma_t=0$. Therefore $D_v(U)=\Sigma_0=\Sigma_t=0$.
\end{proof}

\begin{lemma}\label{lem:flag-disconnected}
If $v$ is generic and the preorder $U$ is not connected, then $D_v(U)=0$.
\end{lemma}

\begin{proof}
Let $K_1,\dots,K_p$, $p\ge2$, be the components of $\Comp(U)$. Each is an upper set and a proper nonempty subset of $B$, so $v(K_i)\ne0$. Since $\sum_iv(K_i)=v(B)=0$, some $K_i$ is negative, and \cref{lem:flag} applies.
\end{proof}

\begin{lemma}\label{lem:flag-weight}
For every connected preorder $J$ on $B$ there is a generic weight $v$ on $B$ such that no upper set of $J$ is negative; in particular $D_v(J)=1$.
\end{lemma}

\begin{proof}
If $\abs B=1$, let $v=0$; there is no proper nonempty subset. Otherwise choose a spanning tree of $\Comp(J)$ and orient each of its edges $\{a,b\}$ as a pair $(a,b)$ with $a\preccurlyeq b$, choosing either orientation if both hold. List the oriented tree edges as $(a_0,b_0),\dots,(a_{\abs B-2},b_{\abs B-2})$ and put
\[
v=\sum_{i=0}^{\abs B-2}2^i\bigl(\mathbf 1_{b_i}-\mathbf 1_{a_i}\bigr),
\]
where $\mathbf 1_x$ is the indicator vector of $x$. Then $v(B)=0$, and for $S\subseteq B$ only the tree edges with exactly one end in $S$ contribute to $v(S)$, each with value $\pm2^i$. If $\emptyset\ne S\subsetneq B$, some tree edge leaves $S$; if $2^{i}$ is the largest contributing weight, the others contribute at most $2^i-1$ in absolute value, so $v(S)\ne0$. If $S$ is an upper set of $J$ and $a_i\in S$, then $b_i\in S$; hence every contributing edge has $b_i\in S$ and $a_i\notin S$, and $v(S)\ge0$. The last assertion follows from \cref{lem:flag}.
\end{proof}

\begin{remark}\label{rem:detector}
A weight is chosen for one intended connected preorder; it is not a universal test. For instance, on the two-element chain $q_1<q_2$ the weight with $v(q_1)=1$ and $v(q_2)=-1$ is generic and gives $D_v=0$, because $\{q_2\}$ is a negative upper set. In our application, a weight is chosen for the intended order of each part, and every other order that occurs receives the value $0$ or $1$.

By Philip Hall's theorem \cite[Proposition~3.8.5]{Sta11}, $-D_v(U)$ is the Möbius number $\mu(\hat0,\hat1)$ of the poset $\mathcal U$ of negative upper sets with a least element $\hat0$ and a greatest element $\hat1$ adjoined: a chain of $\mathcal U$ with $p$ elements corresponds to a chain from $\hat0$ to $\hat1$ of length $p+1$. The argument above is a direct proof that this number vanishes when $\mathcal U$ is nonempty.
\end{remark}

The value $D_v(U)$ is the indicator function of a classical cone, evaluated at $v$. For $x\in\mathbb R^B$ and $S\subseteq B$ write $x(S)=\sum_{q\in S}x_q$ and $\mathbf 1_S=\sum_{q\in S}\mathbf 1_q$, with $\mathbf 1_q$ as in the proof of \cref{lem:flag-weight}, and let $K_U\subseteq\mathbb R^B$ be the cone generated by the vectors $\mathbf 1_b-\mathbf 1_a$ with $a\preccurlyeq b$. A weight $v$ lies in $K_U$ if and only if $U$ has no negative upper set. Indeed, every generator has nonnegative weight on every upper set. Conversely, if $v\notin K_U$, Farkas' lemma gives $y\in\mathbb R^B$ with $y_a\le y_b$ whenever $a\preccurlyeq b$ and $\sum_qy_qv(q)<0$. If $\lambda_1<\dots<\lambda_r$ are the values of $y$ and $Y_i=\{q:y_q\ge\lambda_i\}$, then $y=\lambda_1\mathbf 1_B+\sum_{i=2}^r(\lambda_i-\lambda_{i-1})\mathbf 1_{Y_i}$, so $\sum_{i=2}^r(\lambda_i-\lambda_{i-1})v(Y_i)<0$ because $v(B)=0$, and one of the upper sets $Y_i$ is negative. By \cref{lem:flag}, $D_v(U)=\ind{v\in K_U}$ for every weight $v$.

For a poset $U$, the cone $-K_U$ is the cone $K^{\mathrm{root}}_U$ of Boussicault, F\'eray, Lascoux and Reiner, which is generated by the vectors $\mathbf 1_a-\mathbf 1_b$ with $a<b$ \cite[Section~1.4]{BFLR12}; thus $K_U$ is their root cone of the dual poset. They show that $K^{\mathrm{root}}_U$ is full-dimensional in the zero-sum hyperplane $x(B)=0$ exactly when $U$ is connected \cite[Corollary~5.2(i)]{BFLR12}. \Cref{lem:flag-disconnected,lem:flag-weight} are the corresponding statements for preorders at generic weights: if $U$ is not connected and $Z$ is a component of $\Comp(U)$, every generator of $K_U$ has coordinate sum $0$ on $Z$, so $K_U$ lies in the hyperplane $x(Z)=0$, which contains no generic weight; if $U$ is connected, the weight of \cref{lem:flag-weight} is a generic weight in $K_U$.

The formula of \cref{lem:flag} also follows from the duality of Barvinok and Pommersheim \cite[Theorem~2.7]{BP99}. This is a linear map $\mathcal D$ on the span of the indicator functions of polyhedral cones in $\mathbb R^B$ that sends the indicator function of each such cone $C$ to that of $C^*=\{x:\sum_qx_qy_q\ge0\text{ for all }y\in C\}$. Let $I_U$ be the cone of the vectors $y$ with $y_a\le y_b$ whenever $a\preccurlyeq b$; then $I_U^*=K_U$ by Farkas' lemma. Every $y\in I_U$ is uniquely of the form $\lambda\mathbf 1_B+\sum_{i=1}^p\mu_i\mathbf 1_{S_i}$ with $\lambda\in\mathbb R$, $\mu_1,\dots,\mu_p>0$ and a chain $S_1\subsetneq\dots\subsetneq S_p$, $p\ge0$, of proper nonempty upper sets, namely the superlevel sets of $y$ other than $B$, and every vector of this form lies in $I_U$. For a fixed chain, the vectors $\mathbf 1_B,\mathbf 1_{S_1},\dots,\mathbf 1_{S_p}$ are linearly independent, so by inclusion and exclusion the indicator function of the set of these vectors is $\sum_{L\subseteq[p]}(-1)^{p-\abs L}$ times that of the cone $C_L=\{\lambda\mathbf 1_B+\sum_{i\in L}\mu_i\mathbf 1_{S_i}:\lambda\in\mathbb R,\ \mu_i\ge0\}$, and $C_L^*=\{x:x(B)=0,\ x(S_i)\ge0\text{ for }i\in L\}$. Applying $\mathcal D$ to the resulting expression for the indicator function of $I_U$ and evaluating at a weight $v$ gives
\[
\ind{v\in K_U}=\sum_{S_1\subsetneq\dots\subsetneq S_p}\ \sum_{L\subseteq[p]}(-1)^{p-\abs L}\prod_{i\in L}\ind{v(S_i)\ge0}=\sum_{S_1\subsetneq\dots\subsetneq S_p}(-1)^p\prod_{i=1}^p\ind{v(S_i)<0},
\]
the sums running over the chains of proper nonempty upper sets. The right-hand side is the signed number of chains of negative upper sets, which is $D_v(U)$ by the proof of \cref{lem:flag}.

Ardila and Sanchez expand the indicator function of the same cone differently \cite[Lemma~4.6]{ArS23}: $\ind{x\in K_U}=\sum_T(-1)^{c(U)-c(T)}\ind{x\in K_T}$ for all $x\in\mathbb R^B$, where $T$ runs over the total preorders on $B$ such that $a\preccurlyeq b$ implies $a\le_Tb$, and $a<_Tb$ if moreover $b\not\preccurlyeq a$, and $c$ counts equivalence classes. We use \cref{lem:flag} because its terms are the tests on levels that the hosts of \cref{sec:extraction} realize.

\begin{example}\label{ex:fence}
Let $B=\{a,b,c,d\}$ and let $J$ be the fence $a<b$, $c<b$, $c<d$, which has neither a least nor a greatest element. Using the tree edges $(a,b),(c,b),(c,d)$ with weights $1,2,4$ we obtain $v(a)=-1$, $v(b)=3$, $v(c)=-6$ and $v(d)=4$. The proper nonempty upper sets of $J$ are $\{b\}$, $\{d\}$, $\{b,d\}$, $\{a,b\}$, $\{a,b,d\}$ and $\{b,c,d\}$, with weights $3,4,7,2,6,1$, so $D_v(J)=1$. For the order $a<b$, $c<d$ on the same set, the upper set $\{c,d\}$ has weight $-2$, so $D_v=0$.
\end{example}

\begin{remark}\label{rem:order-poly}
Suppose that the elements of a poset $U$, for instance the classes of one part, receive timestamps from $s$ consecutive values. Then the number of admissible assignments is the weak order polynomial $\Omega_U(s)$, which counts isotone maps $U\to[s]$, or the strict order polynomial $\Om_U(s)$. These one-variable polynomials do not detect connectivity. Let $F_3$ be the fan with one element below three others and $2+2$ the disjoint union of two two-element chains. Counting by the value $t$ of the least element of $F_3$ gives
\begin{align*}
\Omega_{F_3}(s)&=\sum_{t=1}^{s}(s-t+1)^3=\Bigl(\frac{s(s+1)}2\Bigr)^2=\Omega_{2+2}(s),\\
\Om_{F_3}(s)&=\sum_{t=1}^{s}(s-t)^3=\Bigl(\frac{s(s-1)}2\Bigr)^2=\Om_{2+2}(s).
\end{align*}
Both are determined by the full $P$-partition generating function of $U$ with a natural labelling: $\Omega_U(s)$ is its value with $s$ variables set to $1$ and the others to $0$, and $\Om_U(s)=(-1)^{\abs U}\Omega_U(-s)$ \cite[Corollary~3.15.12]{Sta11}. That function does detect connectivity \cite[Section~4]{LW21}; see \cref{sec:related}. The detector of this section is of a different kind: it is designed for one intended preorder, and it also uses which elements receive equal levels.
\end{remark}

\section{Extracting quotient counts from temporal counts}\label{sec:extraction}

Throughout this section $P=(H,R,\theta)$ is a pattern with $N\ge1$ and $C=(C_1,\dots,C_m)$ is a connected isotone ordered partition of $R$ with index map $\pi$. We put $B_j=\theta^{-1}(C_j)$, which is nonempty by surjectivity, and $\rho=\pi\circ\theta\colon E(H)\to[m]$. For the preorder $\preccurlyeq$ of $P$, the restriction of $\preccurlyeq$ to $B_j$ is connected: two edges in one fibre are comparable, two edges in comparable classes are comparable, and $R[C_j]$ is connected. By \cref{lem:flag-weight} we fix, for every $j$, a generic weight $v_j$ on $B_j$ such that $D_{v_j}=1$ on the restriction of $\preccurlyeq$ to $B_j$.

Let $G$ be a graph with $n\ge1$ vertices, fix a linear order on $V(G)$, and let $\mathsf A(a,b)\in\{0,1\}$ indicate adjacency in $G$. A \emph{flag tuple} $\mathcal S=(\mathcal S_1,\dots,\mathcal S_m)$ consists of a flag $\mathcal S_j$ for $v_j$ on $B_j$ for every $j$. Its sign is $\varepsilon(\mathcal S)=\prod_j(-1)^{\abs{\mathcal S_j}}$, and it assigns to each $q\in B_j$ the \emph{level} $c_q=c_{\mathcal S_j}(q)\in\{0,\dots,N-1\}$. By \cref{sec:detector} there are at most $\prod_j\abs{B_j}^{\abs{B_j}}\le N^N$ flag tuples.

\subsection{The hosts}

For an integer $s\ge1$ let $\mathrm{rk}_s$ be the order isomorphism from $L_s=[m]\times V(G)\times\{0,\dots,N\}\times[s]$, ordered lexicographically, onto $[\abs{L_s}]$.

\begin{definition}\label{def:host}
For a flag tuple $\mathcal S$ and $s\ge1$, the host $\Gamma=\Gamma_{\mathcal S,s}$ has an isolated vertex $\bot$ and the vertices $(x,a)$ for $x\in V(H^\circ)$ and $a\in V(G)$; the vertices $(x,a)$ with fixed $x$ form the \emph{layer} of $x$. For every edge $q=xy$ of $H$, with a fixed orientation $(x,y)$, every triple $(a,b,g)\in V(G)^3$ with $\mathsf A(a,b)\mathsf A(a,g)\mathsf A(b,g)=1$, and every $i\in[s]$, the host has an edge with endpoints $(x,a)$ and $(y,b)$ and timestamp $\mathrm{rk}_s(\rho(q),g,c_q,i)$. We call $q$ the \emph{colour} and $g$ the \emph{key} of this edge; colours and keys are not part of the input. For $S\subseteq V(H^\circ)$ let $\Gamma[S]$ be the sub-host induced by $\bot$ and the layers of the vertices in $S$.
\end{definition}

\begin{lemma}\label{lem:host-legal}
$\Gamma_{\mathcal S,s}$ is a temporal host with $1+rn$ vertices and at most $Nsn^3$ edges. Every edge joins two different layers, and all edges between a vertex of the layer of $x$ and a vertex of the layer of $y$ have colour $xy$.
\end{lemma}

\begin{proof}
An edge of colour $q=xy$ joins the layers of $x\ne y$. Since $H$ is simple, at most one edge of $H$ joins $x$ and $y$, so the colour of an edge between the two layers is determined. Two edges with the same endpoints therefore have the same colour and differ in $(g,i)$, hence in their timestamps. The counts are immediate.
\end{proof}

\subsection{Filtering and coordinates}

For $\sem\in\{\mathrm w,\mathrm s\}$ define
\begin{equation}\label{eq:filtered}
\Phi_{\sem}(\mathcal S,s)=\sum_{S\subseteq V(H^\circ)}(-1)^{r-\abs S}\,\frac{\hsem\bigl(P,\Gamma_{\mathcal S,s}[S]\bigr)}{\abs{V(\Gamma_{\mathcal S,s}[S])}^{z}}.
\end{equation}
The oracle is always queried with the full pattern $P$, including its isolated vertices, and each answer is divided by the order of the host actually queried. For $\sigma\in\Aut(H^\circ)$ let $\alpha_\sigma$ be the induced permutation of $E(H)=E(H^\circ)$, $\alpha_\sigma(uv)=\sigma(u)\sigma(v)$.

\begin{lemma}\label{lem:filter}
$\Phi_{\sem}(\mathcal S,s)$ is the number of homomorphisms $(\nu,\xi)$, in the semantics $\sem$, from $P^\circ$ to $\Gamma_{\mathcal S,s}$ such that every layer contains the image of some vertex. For each of them, the map $\sigma$ sending $u\in V(H^\circ)$ to the vertex whose layer contains $\nu(u)$ is an automorphism of $H^\circ$, and $\xi(e)$ has colour $\alpha_\sigma(e)$ for every $e\in E(H)$.
\end{lemma}

\begin{proof}
By \eqref{eq:isolates} the summand for $S$ is $(-1)^{r-\abs S}\hsem(P^\circ,\Gamma[S])$, and the division is exact. Every vertex of $H^\circ$ lies on an edge, so its image is not the isolated vertex $\bot$. For a homomorphism of $P^\circ$ into $\Gamma=\Gamma_{\mathcal S,s}$ let $U$ be the set of vertices of $H^\circ$ whose layers contain an image. It is a homomorphism into $\Gamma[S]$ exactly when $U\subseteq S$, and $\sum_{S\supseteq U}(-1)^{r-\abs S}$ is $1$ if $U=V(H^\circ)$ and $0$ otherwise. By \cref{lem:host-legal}, $\sigma$ maps edges of $H^\circ$ to edges of $H^\circ$. If every layer is used, $\sigma$ is a surjective map of the finite set $V(H^\circ)$ to itself, hence bijective. It then maps distinct edges to distinct edges, hence permutes the finite set $E(H^\circ)$, so its inverse also preserves edges and $\sigma$ is an automorphism. The image of $e=uv$ joins the layers of $\sigma(u)$ and $\sigma(v)$, so its colour is $\alpha_\sigma(e)$.
\end{proof}

Fix $\sigma\in\Aut(H^\circ)$ and write $\alpha=\alpha_\sigma$. For maps $a\colon V(H^\circ)\to V(G)$ and $\chi\colon E(H)\to V(G)$, written $x\mapsto a_x$ and $q\mapsto \chi_q$, put
\[
W(a,\chi)=\prod_{q=xy\in E(H)}\mathsf A(a_x,a_y)\,\mathsf A(a_x,\chi_q)\,\mathsf A(a_y,\chi_q).
\]

\begin{lemma}\label{lem:coordinates}
The homomorphisms in \cref{lem:filter} with layer map $\sigma$ correspond bijectively to the triples $(a,\chi,i)$ with $a\colon V(H^\circ)\to V(G)$, $\chi\colon E(H)\to V(G)$ and $i\colon E(H)\to[s]$ such that $W(a,\chi)=1$ and the map
\[
t(e)=\mathrm{rk}_s\bigl(\rho(\alpha e),\,\chi_{\alpha e},\,c_{\alpha e},\,i_{\alpha e}\bigr)\qquad(e\in E(H))
\]
satisfies the temporal condition of the semantics $\sem$ for $P$, that is, $t(e)\le t(f)$ whenever $e\preccurlyeq f$, and in strict semantics also $t(e)<t(f)$ whenever $\theta(e)<\theta(f)$.
\end{lemma}

\begin{proof}
Given a homomorphism, write $\nu(\sigma^{-1}(x))=(x,a_x)$. For a target colour $q$, the edge $\xi(\alpha^{-1}(q))$ has colour $q$; let $\chi_q$ be its key and $i_q$ its last timestamp coordinate. Since $\alpha$ is a bijection, $\chi$ and $i$ are well defined. The edge exists, so $W(a,\chi)=1$, and $\tau(\xi(e))=t(e)$. Conversely, given $(a,\chi,i)$ with $W(a,\chi)=1$, let $\nu(u)=(\sigma(u),a_{\sigma(u)})$ and let $\xi(e)$ be the edge of colour $\alpha(e)$ between $\nu(u)$ and $\nu(v)$, for $e=uv$, with key $\chi_{\alpha e}$ and last coordinate $i_{\alpha e}$. It exists because $W(a,\chi)=1$, and it is unique because an edge is determined by its endpoints and timestamp. The two constructions are inverse to each other, and $(\nu,\xi)$ is a homomorphism exactly when $t$ satisfies the temporal condition.
\end{proof}

\subsection{The temporal condition}

For $\sigma$, $\chi$ and the levels of a flag tuple, define the \emph{base} of $e\in E(H)$ as $\operatorname{base}(e)=(\rho(\alpha e),\chi_{\alpha e},c_{\alpha e})$, ordered lexicographically. The data $(\sigma,\chi,\mathcal S)$ are \emph{viable} if $\operatorname{base}$ is isotone on $(E(H),\preccurlyeq)$. For $j\in[m]$ let $U_j=U_j(\sigma,\chi)$ be the preorder on $B_j$ in which $q\sqsubseteq q'$ if $\chi_q=\chi_{q'}$ and $\alpha^{-1}(q)\preccurlyeq\alpha^{-1}(q')$.

\begin{lemma}\label{lem:temporal}
Let $\sigma\in\Aut(H^\circ)$, $\chi\colon E(H)\to V(G)$ and a flag tuple $\mathcal S$ be given.
\begin{enumerate}[label=\textup{(\alph*)}]
\item The data $(\sigma,\chi,\mathcal S)$ are viable if and only if \textup{(i)} $\rho\circ\alpha$ is isotone on $\preccurlyeq$; \textup{(ii)} for every $j$, the map $e\mapsto \chi_{\alpha e}$ is isotone on $\preccurlyeq$ restricted to $\alpha^{-1}(B_j)$; and \textup{(iii)} for every $j$, the restriction of $c$ to $B_j$ is isotone on $U_j$.
\item In weak semantics with $s=1$, the map $t$ of \cref{lem:coordinates} satisfies the temporal condition if and only if the data are viable.
\item In strict semantics, if the data are not viable, no $i$ satisfies the temporal condition. If they are viable, then all edges of one class $x\in R$ have the same base, denoted $\operatorname{base}(x)$, and the maps $i$ satisfying the temporal condition correspond bijectively to the maps $\iota\colon R\to[s]$ with $\iota(x)<\iota(y)$ whenever $x<y$ and $\operatorname{base}(x)=\operatorname{base}(y)$, via $i_q=\iota(\theta(\alpha^{-1}q))$.
\end{enumerate}
\end{lemma}

\begin{proof}
(a) A map into a lexicographic product is isotone exactly when its first coordinate is isotone, its second coordinate is isotone on pairs $e\preccurlyeq f$ with equal first coordinates, and its third coordinate is isotone on pairs $e\preccurlyeq f$ with equal first two coordinates. For the third coordinate, $e\preccurlyeq f$ with $\rho(\alpha e)=\rho(\alpha f)=j$ and $\chi_{\alpha e}=\chi_{\alpha f}$ means exactly $\alpha e\sqsubseteq\alpha f$ in $U_j$.

(b) For $s=1$ the last coordinate is constant, and $\mathrm{rk}_1$ is an order isomorphism. In weak semantics the temporal condition is that $t$ is isotone on $\preccurlyeq$.

(c) In strict semantics $e\preccurlyeq f$ still implies $t(e)\le t(f)$, which forces $\operatorname{base}(e)\le\operatorname{base}(f)$. Assume viability. Edges $e,f$ of one class satisfy $e\preccurlyeq f\preccurlyeq e$, so $\operatorname{base}(e)=\operatorname{base}(f)$, and $t(e)=t(f)$ holds if and only if $i_{\alpha e}=i_{\alpha f}$. If $\theta(e)=x<y=\theta(f)$, then $\operatorname{base}(x)\le\operatorname{base}(y)$; when $\operatorname{base}(x)<\operatorname{base}(y)$ the inequality $t(e)<t(f)$ holds for every choice of $i$, and when $\operatorname{base}(x)=\operatorname{base}(y)$ it holds if and only if $i_{\alpha e}<i_{\alpha f}$. Hence the admissible $i$ are constant on the image under $\alpha$ of each class and their values $\iota$ satisfy the stated condition. Conversely every such $\iota$ defines an admissible $i$, and $\iota$ is determined by $i$ because every class is nonempty.
\end{proof}

For a viable datum and $b\in[m]\times V(G)\times\{0,\dots,N\}$ let $R_b=\{x\in R:\operatorname{base}(x)=b\}$, an induced subposet of $R$. These sets partition $R$. Let
\[
\Psi(\mathcal S)=\sum_{\sigma\in\Aut(H^\circ)}\ \sum_{a,\chi}W(a,\chi)\,\ind{(\sigma,\chi,\mathcal S)\text{ is viable}}.
\]

\begin{corollary}\label{cor:interpolation}
For every flag tuple $\mathcal S$ we have $\Phi_{\mathrm w}(\mathcal S,1)=\Psi(\mathcal S)$. Moreover there is a polynomial $p_{\mathcal S}$ of degree at most $h$ with $p_{\mathcal S}(s)=\Phi_{\mathrm s}(\mathcal S,s)$ for all integers $s\ge1$, and $p_{\mathcal S}(-1)=(-1)^h\,\Psi(\mathcal S)$.
\end{corollary}

\begin{proof}
The first identity follows from \cref{lem:filter,lem:coordinates} and \cref{lem:temporal}(b). In strict semantics the same lemmas and \cref{lem:temporal}(c) give
\[
\Phi_{\mathrm s}(\mathcal S,s)=\sum_{\sigma}\sum_{a,\chi}W(a,\chi)\,\ind{(\sigma,\chi,\mathcal S)\text{ is viable}}\prod_b\Om_{R_b}(s),
\]
because the conditions on $\iota$ for different $b$ are independent and each one counts strict maps $R_b\to[s]$. By \cref{lem:strict-poly} each product is a polynomial of degree $\sum_b\abs{R_b}=h$ whose value at $-1$ is $\prod_b(-1)^{\abs{R_b}}=(-1)^h$.
\end{proof}

The interpolation variable belongs to the time classes, while the host coordinates belong to individual target colours. If, for instance, $H$ is the path $uvw$ and both edges form one class, a viable datum with layer map $\sigma$ has $s$ admissible choices of $i$, not $s^2$, and the sign at $s=-1$ is $(-1)^1$.

In terms of preorders, for each base $b$ the restrictions to $\theta^{-1}(R_b)$ of the maps $e\mapsto i_{\alpha e}$ in \cref{lem:temporal}(c) are exactly the maps counted by Foissy's strict polynomial of the restriction of $\preccurlyeq$ to $\theta^{-1}(R_b)$, recalled after \cref{lem:strict-poly}, and the choices for different bases are independent. The equivalence classes of this restriction are the fibres of the elements of $R_b$, so Foissy's reciprocity theorem gives the sign $(-1)^{\abs{R_b}}$ for each base, however large the fibres are.

\subsection{The signed sum over flags}

Let $\mathcal A(P,C)$ be the set of $\sigma\in\Aut(H^\circ)$ for which $\rho\circ\alpha_\sigma$ is isotone on $\preccurlyeq$. For $\sigma\in\mathcal A(P,C)$ and $j\in[m]$ let $J_{\sigma,j}$ be the preorder on $B_j$ in which $q\sqsubseteq q'$ if $\alpha_\sigma^{-1}(q)\preccurlyeq\alpha_\sigma^{-1}(q')$. Define
\[
a_v(P,C)=\sum_{\sigma\in\mathcal A(P,C)}\ \prod_{j=1}^mD_{v_j}(J_{\sigma,j}).
\]

\begin{lemma}\label{lem:flag-sum}
$a_v(P,C)$ is a positive integer that can be computed from $P$, $C$ and the weights alone, and
\[
\sum_{\mathcal S}\varepsilon(\mathcal S)\,\Psi(\mathcal S)=a_v(P,C)\cdot\shom(Q_C,G).
\]
\end{lemma}

\begin{proof}
By \cref{lem:temporal}(a), only $\sigma\in\mathcal A(P,C)$ contribute to $\Psi$, and for such $\sigma$ the indicator of viability is the product of the indicator of condition (ii), which does not depend on $\mathcal S$, and of the indicators $\ind{c|_{B_j}\text{ is isotone on }U_j}$, the $j$-th of which depends only on $\mathcal S_j$. Summing over the flags of each part separately gives
\[
\sum_{\mathcal S}\varepsilon(\mathcal S)\Psi(\mathcal S)=\sum_{\sigma\in\mathcal A(P,C)}\ \sum_{a,\chi}W(a,\chi)\,\ind{\text{(ii)}}\prod_jD_{v_j}(U_j(\sigma,\chi)).
\]
If $\chi$ takes two different values on some $B_j$, then elements of $B_j$ with different values of $\chi$ are incomparable in $U_j$, so $U_j$ is not connected and $D_{v_j}(U_j)=0$ by \cref{lem:flag-disconnected}. If $\chi$ is constant on every $B_j$, say $\chi_q=g_{\rho(q)}$ for $g\in V(G)^m$, then condition (ii) holds and $U_j=J_{\sigma,j}$. Hence the sum equals
\[
\sum_{\sigma\in\mathcal A(P,C)}\ \prod_jD_{v_j}(J_{\sigma,j})\sum_{a,g}W(a,g\circ\rho).
\]
The product $W(a,g\circ\rho)$ contains the factor $\mathsf A(a_x,a_y)$ for every edge $xy$ of $H$ and the factor $\mathsf A(a_x,g_j)$ for every pair $\{x,j\}$ such that $x$ is an endpoint of an edge in $B_j$, possibly several times. These are exactly the edges of $Q_C$, and all factors are $0$ or $1$, so $W(a,g\circ\rho)$ indicates that $x\mapsto a_x$, $j\mapsto g_j$ is a homomorphism $Q_C\to G$. This proves the identity.

Every $D_{v_j}(J_{\sigma,j})$ is $0$ or $1$ by \cref{lem:flag}, so $a_v(P,C)$ is a nonnegative integer. The identity automorphism lies in $\mathcal A(P,C)$ because $\pi$ is isotone, and $J_{\mathrm{id},j}$ is the restriction of $\preccurlyeq$ to $B_j$, for which $D_{v_j}=1$ by the choice of $v_j$. Hence $a_v(P,C)\ge1$. The number $a_v(P,C)$ is computed by enumerating $\Aut(H^\circ)$ and, for each $j$, testing all subsets of $B_j$ for being negative upper sets of $J_{\sigma,j}$.
\end{proof}

No cancellation occurs between automorphisms: each of them contributes $0$ or $1$, and the set $\mathcal A(P,C)$ need not be a group. By the discussion after \cref{rem:detector}, $D_{v_j}(J_{\sigma,j})=1$ exactly when $v_j$ lies in the cone generated by the vectors $\mathbf 1_{q'}-\mathbf 1_q$ with $q\sqsubseteq q'$ in $J_{\sigma,j}$, and the hosts evaluate this indicator function through the flags of \cref{lem:flag}, each set at its own timestamp level.

\begin{theorem}[Extraction]\label{thm:extraction}
For every pattern $P$ with $N\ge1$, every connected isotone ordered partition $C$ of $R$ and every graph $G$ with at least one vertex,
\[
\shom(Q_C,G)=\frac1{a_v(P,C)}\sum_{\mathcal S}\varepsilon(\mathcal S)\,\Phi_{\mathrm w}(\mathcal S,1)=\frac{(-1)^h}{a_v(P,C)}\sum_{\mathcal S}\varepsilon(\mathcal S)\,p_{\mathcal S}(-1),
\]
where $p_{\mathcal S}$ is the polynomial of degree at most $h$ interpolating the values $\Phi_{\mathrm s}(\mathcal S,s)$ at $s=1,\dots,h+1$.
\end{theorem}

\begin{proof}
Combine \cref{cor:interpolation} and \cref{lem:flag-sum}.
\end{proof}

\subsection{Simple hosts}

An \emph{ownership} is a map $o\colon E(H)\to V(H^\circ)$ with $o(q)\in q$ for every $q$; let $O(x)=o^{-1}(x)$ and $b(o)=\max_x\abs{O(x)}$.

\begin{definition}\label{def:simple-host}
For a flag tuple $\mathcal S$, $s\ge1$ and an ownership $o$, the host $\Gamma^o=\Gamma^o_{\mathcal S,s}$ has an isolated vertex $\bot$ and the vertices $(x,a,\eta)$ with $x\in V(H^\circ)$, $a\in V(G)$ and $\eta\colon O(x)\to V(G)\times[s]$. For every edge $q=xy$ of $H$ with owner $o(q)=x$ and every two vertices $(x,a,\eta)$ and $(y,b,\eta')$, let $(g,i)=\eta(q)$; if $\mathsf A(a,b)\mathsf A(a,g)\mathsf A(b,g)=1$, the host has one edge between these vertices with timestamp $\mathrm{rk}_s(\rho(q),g,c_q,i)$, of colour $q$ and key $g$. Layers and the sub-hosts $\Gamma^o[S]$ are defined as before.
\end{definition}

\begin{lemma}\label{lem:simple-host}
The host $\Gamma^o_{\mathcal S,s}$ is simple, the order of $\Gamma^o_{\mathcal S,s}[S]$ is $1+\sum_{x\in S}n^{1+\abs{O(x)}}s^{\abs{O(x)}}$, and the right-hand side of \eqref{eq:filtered} computed with $\Gamma^o_{\mathcal S,s}$ in place of $\Gamma_{\mathcal S,s}$ is again $\Phi_{\sem}(\mathcal S,s)$.
\end{lemma}

\begin{proof}
Two vertices in the layers of $x$ and $y$ can only be joined by an edge of colour $q=xy$, and the coordinate $\eta(q)$ stored at the owner determines the only candidate edge, so the host is simple. The order is immediate. \Cref{lem:filter} and its proof hold verbatim. For a homomorphism with layer map $\sigma$, write $\nu(\sigma^{-1}(x))=(x,a_x,\eta_x)$ and let $(\chi_q,i_q)$ be the key and last coordinate of the image of $\alpha^{-1}(q)$. This image is the edge of colour $q$, which reads the stored coordinate $\eta_{o(q)}(q)$, so $\eta_{o(q)}(q)=(\chi_q,i_q)$. Every stored coordinate belongs to exactly one colour, and every colour is the image of exactly one edge of $P$, so all coordinates $\eta_x$ are determined by $(\chi,i)$. Conversely every triple $(a,\chi,i)$ as in \cref{lem:coordinates} defines the vertices $(x,a_x,\eta_x)$ with $\eta_x(q)=(\chi_q,i_q)$ and the corresponding edges. Thus \cref{lem:coordinates} holds for $\Gamma^o$ with the same timestamps, whether or not $\sigma$ preserves the ownership.
\end{proof}

\begin{corollary}\label{cor:reduction}
Let $P$ and $C$ be as above and let $o$ be an ownership with $b=b(o)$. Given a graph $G$ with $n$ vertices, $\shom(Q_C,G)$ can be computed with at most $2^rN^N$ queries to $\hw(P,\cdot)$, or with at most $(h+1)2^rN^N$ queries to $\hs(P,\cdot)$. All queries are on simple hosts with at most $1+rn^{b+1}(h+1)^b$ vertices and at most $Nn^{2b+2}(h+1)^{2b}$ edges. The remaining computation takes $f(P)\,(n+1)^{2b+2}$ arithmetic operations on numbers with $O_P(\log(n+2))$ bits.
\end{corollary}

\begin{proof}
If $n=0$, then $\shom(Q_C,G)=0$ because $Q_C$ has a vertex. Otherwise apply \cref{thm:extraction} with the hosts of \cref{lem:simple-host}, using $s=1$ in weak semantics and $s\in[h+1]$ in strict semantics, and Lagrange interpolation at $s=-1$, whose coefficients depend only on $h$. The scalar $a_v(P,C)$, the weights and the flag tuples depend only on $P$ and $C$. An oracle answer is at most $\abs{V(\Gamma)}^{\abs{V(H)}}\abs{E(\Gamma)}^N$, which gives the bound on bit lengths.
\end{proof}

\subsection{Exact scope of the method}

The construction can be run with an arbitrary ordered partition $(B_1,\dots,B_m)$ of $E(H)$ into nonempty sets and arbitrary generic weights $v_j$ on $B_j$. Define $\rho$ as its index map, let $Q$ be the graph on $V(H^\circ)\sqcup[m]$ with the edges of $H$ and the pairs $\{x,j\}$ for which $x$ is an endpoint of an edge of $B_j$, and define $\mathcal A$, $J_{\sigma,j}$ and $a_v$ by the same formulas.

\begin{proposition}\label{prop:scope}
In this generality the identity $\sum_{\mathcal S}\varepsilon(\mathcal S)\Psi(\mathcal S)=a_v\cdot\shom(Q,G)$ holds. If $a_v>0$, then there is a connected isotone ordered partition $C'$ of $R$ with $Q_{C'}$ isomorphic to $Q$.
\end{proposition}

\begin{proof}
The proofs of \cref{lem:filter,lem:coordinates,lem:temporal} and of the identity in \cref{lem:flag-sum} use neither that the $B_j$ are unions of fibres nor that they are connected. Suppose $a_v>0$, so some $\sigma\in\mathcal A$ has $D_{v_j}(J_{\sigma,j})=1$ for all $j$, and hence, by \cref{lem:flag-disconnected}, every $J_{\sigma,j}$ is connected. Let $B'_j=\alpha_\sigma^{-1}(B_j)$ and $\rho'=\rho\circ\alpha_\sigma$, which is isotone on $\preccurlyeq$ and therefore constant on fibres. Thus every $B'_j$ is a union of fibres, the sets $C'_j=\theta(B'_j)$ partition $R$, and the index map $\pi'$ with $\pi'(\theta(e))=\rho'(e)$ is isotone on $R$. The restriction of $\preccurlyeq$ to $B'_j$ is connected, being isomorphic to $J_{\sigma,j}$ via $\alpha_\sigma$, and applying $\theta$ to a path in its comparability graph and deleting repetitions gives a walk in $\Comp(R[C'_j])$. Hence $C'=(C'_1,\dots,C'_m)$ is connected and isotone. The map that is $\sigma$ on $V(H^\circ)$ and the identity on $[m]$ is an isomorphism from $Q_{C'}$ to $Q$, since $x$ is an endpoint of $e\in B'_j$ if and only if $\sigma(x)$ is an endpoint of $\alpha_\sigma(e)\in B_j$.
\end{proof}

Consequently, among the identities $\sum_{\mathcal S}\varepsilon(\mathcal S)\Psi(\mathcal S)=a_v\cdot\shom(Q,G)$ obtained in this way with generic weights and $a_v\ne0$, the largest treewidth of $Q$ is $\cqw(P)$.

\subsection{Hardness}

\begin{theorem}\label{thm:criterion}
Let $\mathcal C$ be a recursively enumerable class of patterns with unbounded connected quotient width, and let $\sem\in\{\mathrm w,\mathrm s\}$. Then the restriction of $\TempHom_{\sem}(\mathcal C)$ to simple hosts is $\#\mathrm W[1]$-hard. The reduction queries only patterns produced by the enumeration of $\mathcal C$.
\end{theorem}

\begin{proof}
\emph{Witnesses.} Fix an enumeration of $\mathcal C$. Define $(P_i,C_i)$ for $i\ge1$ recursively: run through the enumerated patterns $P$ with at least one edge and, for each, through the finitely many ordered partitions of its poset in a fixed order, and let $(P_i,C_i)$ be the first pair such that $C_i$ is connected and isotone and $\tw(Q_{C_i})\ge\max(i,\tw(Q_{C_{i-1}})+1)$, where $\tw(Q_{C_0})=-1$. Isotonicity, connectivity and treewidth are decidable for finite objects, and since $\cqw$ is unbounded on $\mathcal C$, each search terminates. Let $\mathcal F$ be the class of graphs isomorphic to some $F_i=Q_{C_i}$. It is recursively enumerable and has unbounded treewidth, so $\pHom(\mathcal F)$ is $\#\mathrm W[1]$-hard by \cref{thm:dj}. A graph $F$ on $t$ vertices has treewidth at most $t-1$, so $F\cong F_i$ implies $i\le t-1$. Computing $(P_1,C_1),\dots,(P_{t-1},C_{t-1})$ and testing isomorphism therefore finds, for $F\in\mathcal F$, some $i$ and an isomorphism $F\cong F_i$, in time bounded by a computable function of $t$; the size of $P_i$ is also bounded by such a function.

\emph{Case A: the underlying graphs of the members of $\mathcal C$ have treewidth at most $t_0$ for some $t_0$.} Then every such graph has degeneracy at most $t_0$ by \cref{lem:tw-facts}(c). Repeatedly delete a vertex of minimum degree and let it own its edges to the vertices still present; this gives an ownership with $b\le t_0$, computable from $P_i$. Given $(F,G)$ with $F\in\mathcal F$, find $i$ as above and compute $\shom(F,G)=\shom(Q_{C_i},G)$ by \cref{cor:reduction}. The queries are simple hosts of order $O_{P_i}(n^{t_0+1})$ and size $O_{P_i}(n^{2t_0+2})$, and the running time is $f(\abs F)\,(n+1)^{O(t_0)}$. Since $t_0$ depends only on $\mathcal C$, this is a parameterized Turing reduction from $\pHom(\mathcal F)$.

\emph{Case B: the treewidth of the underlying graphs is unbounded on $\mathcal C$.} Apply the witness construction to the underlying graphs: let $P_i'$ be the first enumerated member whose underlying graph $H_i'$ satisfies $\tw(H_i')\ge\max(i,\tw(H'_{i-1})+1)$, where $\tw(H'_0)=-1$. As above, the class $\mathcal F'$ of graphs isomorphic to some $H'_i$ is recursively enumerable, has unbounded treewidth, and allows recovery of $P'_i$ from $F\in\mathcal F'$ in time bounded by a computable function of $\abs F$. By \cref{lem:static-product}, $\shom(H_i',G)=\hsem(P_i',\Gamma_{P'_i}\times G)/\hsem(P_i',\Gamma_{P'_i})$, which takes one query on a simple host with $\abs{V(H_i')}\,n$ vertices; the denominator is computed by brute force. This is a parameterized Turing reduction from $\pHom(\mathcal F')$, which is $\#\mathrm W[1]$-hard by \cref{thm:dj}.

Exactly one of the two cases holds for $\mathcal C$, and in each case we obtain the claimed reduction.
\end{proof}

The proof does not need to decide which case applies to $\mathcal C$. The ownership construction alone has an exponent that depends on the pattern; the fixed exponent for the class comes from the case distinction. On multigraph hosts, \cref{thm:extraction} with the hosts of \cref{def:host} gives a reduction with an absolute exponent: $1+rn$ vertices and at most $N(h+1)n^3$ edges.

\section{An algorithm for bounded incidence treewidth}\label{sec:algorithm}

\begin{theorem}\label{thm:algorithm}
Let $P=(H,R,\theta)$ be a pattern with $N\ge1$, let $(\mathcal T,(X_t))$ be a tree decomposition of $T(P)$ of width $w$, and let $\Gamma$ be a temporal host with $n$ vertices, $M$ edges and $q$ distinct timestamps.
\begin{enumerate}[label=\textup{(\alph*)}]
\item If $M=0$, then $\hw(P,\Gamma)=\hs(P,\Gamma)=0$.
\item If $M\ge1$, then $\hw(P,\Gamma)$ and $\hs(P,\Gamma)$ can be computed in two phases. The preparation phase reads $\Gamma$ and the decomposition, sorts the edges of $\Gamma$ by timestamp, builds an index that answers whether $\Gamma$ has an edge with given endpoints and timestamp, and traverses $\mathcal T$ once; it takes time polynomial in the lengths of the encodings of $P$, of $\Gamma$ and of the decomposition. The arithmetic phase makes at most $Nn^2q$ queries to the index and $O\bigl(\abs{V(T(P))}^2(n+q)^{w+1}\bigr)$ arithmetic operations on integers with $O\bigl(\abs{V(H)}\log({n+1})+h\log({q+1})\bigr)$ bits.
\end{enumerate}
Consequently, $\TempHom_{\mathrm w}(\mathcal C)$ and $\TempHom_{\mathrm s}(\mathcal C)$ are FPT for every class $\mathcal C$ of patterns on which $\tw(T(P))$ is bounded.
\end{theorem}

\begin{proof}
(a) If $\Gamma$ has no edges, no edge of $H$ has an image, so both counts are $0$.

(b) Let $M\ge1$; then $n\ge2$ and $q\ge1$. Let $\Theta$ be the set of timestamps of $\Gamma$, and for $t\in\Theta$ and $a,b\in V(\Gamma)$ let $\mathsf A_t(a,b)=1$ if $\Gamma$ has an edge with endpoints $a,b$ and timestamp $t$, and $0$ otherwise; each such value is one query to the index. Since such an edge is unique, a homomorphism $(\nu,\xi)$ is determined by $\nu$ and the timestamps of the images of the edges. These timestamps are constant on each class, so they are given by a map $\gamma\colon R\to\Theta$. Conversely, $\nu\colon V(H)\to V(\Gamma)$ and $\gamma$ define a homomorphism if and only if $\mathsf A_{\gamma(\theta(e))}(\nu(u),\nu(v))=1$ for every edge $e=uv$ and $\gamma$ satisfies the temporal condition. In weak semantics the temporal condition is that $\gamma$ is isotone on $R$, and in strict semantics that $\gamma(x)<\gamma(y)$ whenever $x<y$. In both cases it suffices to require the inequality for every cover $x\lessdot y$, because every relation $x<y$ is the composition of a saturated chain of covers. By \eqref{eq:isolates} we obtain $\hsem(P,\Gamma)=n^z\,\Sigma$, where
\[
\Sigma=\sum_{\nu\colon V(H^\circ)\to V(\Gamma)}\ \sum_{\gamma\colon R\to\Theta}\ \prod_{e=uv\in E(H)}\mathsf A_{\gamma(\theta(e))}(\nu(u),\nu(v))\prod_{x\lessdot y}\ind{\gamma(x)\le\gamma(y)},
\]
with $<$ in place of $\le$ in strict semantics. Let $T^\circ(P)$ be the graph obtained from $T(P)$ by deleting the $z$ isolated vertices of $H$; its vertex set is $V(H^\circ)\sqcup R$, and it has the same edges as $T(P)$, since isolated vertices of $H$ are isolated in $T(P)$. The variables of $\Sigma$ are the vertices of $T^\circ(P)$: a vertex variable with values in $V(\Gamma)$ for every vertex of $H^\circ$, and a timestamp variable with values in $\Theta$ for every class. The isolated vertices of $H$ are not variables of $\Sigma$; they are accounted for exactly once, by the factor $n^z$. The factors of $\Sigma$ have as scopes the triangles $\{u,v,\theta(e)\}$ and the cover edges $\{x,y\}$, which are cliques of $T^\circ(P)$.

Deleting the isolated vertices of $H$ from every bag gives a tree decomposition $(\mathcal T,(X^\circ_t))$ of $T^\circ(P)$ of width at most $w$. Root $\mathcal T$ and let $\mathrm{top}(y)$ be the node closest to the root whose bag $X^\circ_t$ contains the vertex $y$ of $T^\circ(P)$; the preparation phase computes these nodes during its traversal of $\mathcal T$. We eliminate exactly the vertices of $T^\circ(P)$, in the order of nonincreasing depth of $\mathrm{top}(y)$. Let $T'$ be the graph on $V(T^\circ(P))$ in which two vertices are adjacent if some bag $X^\circ_t$ contains both; every factor scope is a clique of $T'$. If $y$ and $y'$ are adjacent in $T'$ and $y'$ comes after $y$, then $y'\in X^\circ_{\mathrm{top}(y)}$. Indeed, a bag containing both lies below $\mathrm{top}(y)$ and below $\mathrm{top}(y')$, so these two nodes lie on one root path, and $\mathrm{top}(y')$ is not deeper than $\mathrm{top}(y)$. Since the nodes whose bags contain $y'$ form a subtree, which contains a node below $\mathrm{top}(y)$ and contains $\mathrm{top}(y')$, it contains $\mathrm{top}(y)$. Thus the later neighbours of $y$ in $T'$, together with $y$, lie in one bag and form a clique.

Eliminating $y$ means multiplying all current factors whose scope contains $y$ and summing the product over the values of $y$; this replaces them by a single factor whose scope consists of later neighbours of $y$ in $T'$. By induction, all scopes are cliques of $T'$ restricted to the remaining vertices, and when $y$ is eliminated, the union of the scopes of the factors containing it is contained in $X^\circ_{\mathrm{top}(y)}$, which has at most $w+1$ elements. By distributivity, after all vertices of $T^\circ(P)$ have been eliminated, the product of the remaining constant factors is $\Sigma$.

The initial table of a triangle factor has $n^2q$ entries, each obtained by one query to the index, and the table of a cover factor has $q^2$ entries, each obtained by one comparison. There are at most $N+\abs{E(\Cov(R))}\le\abs{V(T(P))}^2$ initial factors and at most $\abs{V(T(P))}$ new ones. Each factor is consumed once, at a cost of $O((n+q)^{w+1})$ operations. Since $T(P)$ contains a triangle, $w\ge2$, so $n^2q$ and $q^2$ are at most $(n+q)^{w+1}$. Multiplying $\Sigma$ by $n^z$ takes $z\le\abs{V(H)}$ further multiplications. This gives the bound on the number of operations. Every intermediate value counts partial assignments of the variables, and the final value is at most $n^{\abs{V(H)}}q^h$, which gives the bound on the number of bits.

For the last statement, let $w$ bound $\tw(T(P))$ on $\mathcal C$ and let $P\in\mathcal C$ have $N\ge1$. Root a tree decomposition of $T(P)$ of width $\tw(T(P))$ with the fewest nodes. No bag is contained in the bag of a neighbour: contracting their edge and keeping the larger bag would give a decomposition of the same width with fewer nodes. So the bag of the root is nonempty (if it is the only node, its bag is $V(T(P))\ne\emptyset$), and every other node $t$ has a vertex $y$ in its bag but not in its parent's bag; as the nodes whose bags contain $y$ form a subtree, $t$ is the one closest to the root. Hence there are at most $\abs{V(T(P))}$ nodes, such a decomposition is found by exhaustive search in time depending only on $P$, and the preparation phase takes time polynomial in the lengths of the encodings of $P$ and $\Gamma$. Patterns without edges have count $n^{\abs{V(H)}}$.
\end{proof}

Up to the explicit bounds, \cref{thm:algorithm} is an instance of the theorem of Flum and Grohe that homomorphisms from relational structures of bounded treewidth can be counted in polynomial time \cite{FG04}. Indeed, $\Sigma$ is the number of homomorphisms from the structure with universe $V(H^\circ)\sqcup R$, the ternary relation of the triples $(u,v,\theta(e))$ and $(v,u,\theta(e))$ for the edges $e=uv$ and the binary relation of the pairs $(x,y)$ with $x\lessdot y$, to the structure with universe $V(\Gamma)\sqcup\Theta$, the triples $(a,b,t)$ with $\mathsf A_t(a,b)=1$ and the pairs $(t,t')$ with $t\le t'$, or $t<t'$ in strict semantics. Such a homomorphism maps $V(H^\circ)$ to $V(\Gamma)$ and $R$ to $\Theta$, because every element of $V(H^\circ)$ is the first and every element of $R$ the third entry of some triple. The Gaifman graph of the first structure is $T^\circ(P)$. We have included the proof for its explicit bounds and its uniform treatment of both semantics.

The theorem holds for arbitrary posets and arbitrary fibre sizes, without any assumption on the cover graphs. By \cref{thm:width}, a class has bounded $\tw(T(P))$ if and only if it has bounded toadwidth and its cover graphs have bounded degeneracy. On such classes, fixed-parameter tractability in both semantics also follows from \cite[Theorem~1.12]{MMR26} and \cref{eqv:sr}; the direct proof gives the explicit bounds. Conversely, \cite[Theorem~1.12]{MMR26} applies to classes such as that of \cref{ex:matching}, on which $\tw(T(P))$ is unbounded.

\section{From large incidence treewidth to large connected quotients}\label{sec:structure}

\subsection{Walls}

For $\ell\ge2$, the \emph{wall} $W_\ell$ is obtained from the graph on $[\ell]\times[2\ell]$, in which $(i,j)$ is adjacent to $(i,j+1)$ and, when $i+j$ is even, to $(i+1,j)$, by deleting the vertices of degree one. The vertices $(i,j)$ with $2\le i\le \ell-1$ and $2\le j\le 2\ell-1$ have degree three in $W_\ell$ and are called \emph{internal}. For $i<\ell$ and $j+2\le2\ell$ with $i+j$ even, the \emph{brick} $\mathrm{Br}(i,j)$ is the $6$-cycle
\[
(i,j),\ (i,j+1),\ (i,j+2),\ (i+1,j+2),\ (i+1,j+1),\ (i+1,j);
\]
its two vertical edges exist because $i+j$ and $i+j+2$ are even. A \emph{subdivision} of a graph $W$ in a graph $F$ consists of distinct \emph{nodes} $\phi(u)\in V(F)$ for $u\in V(W)$ and, for every edge $uu'$ of $W$, a path $\Pi_{uu'}$ in $F$ between $\phi(u)$ and $\phi(u')$, its \emph{thread}, such that the interiors of distinct threads are disjoint and avoid all nodes.

\begin{theorem}[Excluded grid theorem]\label{thm:wall}
There is a computable nondecreasing integer-valued function $g\ge1$ such that every graph of treewidth at least $g(\ell)$ contains a subdivision of $W_\ell$.
\end{theorem}

\begin{proof}[Source]
Robertson and Seymour \cite{RS86} proved that for every planar graph $W$ there is a constant $c_W$ such that every graph of treewidth at least $c_W$ has a minor isomorphic to $W$; polynomial bounds are due to Chekuri and Chuzhoy \cite{CC16}. Apply this to $W=W_\ell$ and take a positive integer nondecreasing majorant of the resulting computable bound. A minor of maximum degree at most three is contained as a subdivision \cite[Section~1.7]{Die17}.
\end{proof}

Every such function satisfies $g(\ell)>0$, because a graph with one vertex has treewidth $0$ and contains no subdivision of $W_\ell$.

\begin{lemma}\label{lem:wall-grid}
For $s\ge4$, $\tw(W_s)\ge s-2$.
\end{lemma}

\begin{proof}
For $2\le i\le s-1$ and $2\le c\le s-1$, contract the edge between $(i,2c-1)$ and $(i,2c)$ and delete all other vertices. Consecutive contracted vertices in a row are joined by the edge $(i,2c)(i,2c+1)$, and for consecutive rows $i,i+1$ exactly one of the columns $2c-1,2c$ carries a vertical edge. All these vertices are internal. The result is the $(s-2)\times(s-2)$ grid, and \cref{lem:tw-facts}(a),(e) give the bound.
\end{proof}

\begin{lemma}[Brick rerouting]\label{lem:BR}
Let $p\ge2$ and $\ell\ge10p+30$. Colour every edge of $W_\ell$ \emph{pure} or \emph{rich} so that every brick all of whose vertices are internal contains a rich edge. Then $W_\ell$ contains a subdivision of $W_p$ in which every vertex is internal and every thread contains a rich edge.
\end{lemma}

\begin{proof}
Use coordinates $(a,c)$ for $W_p$. Put $I_a=10a+10$, $J_c=10c+10$, $\Delta(a,c)=0$ if $a+c$ is even and $\Delta(a,c)=1$ otherwise, and $\phi(a,c)=(I_a,J_c+\Delta(a,c))$. For an edge $(a,c)(a,c+1)$ of $W_p$, let $\Pi$ be the segment of row $I_a$ between the columns $J_c+\Delta(a,c)$ and $J_{c+1}+\Delta(a,c+1)$. For an edge $(a,c)(a+1,c)$ of $W_p$, so that $a+c$ is even, let $\Pi$ start at $\phi(a,c)=(I_a,J_c)$, step down to $(I_a+1,J_c)$, and then for $\mu=0,\dots,4$ step right to $(I_a+2\mu+1,J_c+1)$ and down to $(I_a+2\mu+2,J_c+1)$ and, if $\mu<4$, left to $(I_a+2\mu+2,J_c)$ and down to $(I_a+2\mu+3,J_c)$. It ends at $(I_{a+1},J_c+1)=\phi(a+1,c)$. All steps are edges of $W_\ell$: the upper end of each vertical step has even coordinate sum, because $I_a+J_c$ is even.

These paths form a subdivision of $W_p$. Horizontal threads lie in the rows $I_a$, and consecutive ones in a row share only nodes. A vertical thread for $(a,c)$ lies in the columns $J_c,J_c+1$ and the rows $I_a,\dots,I_{a+1}$, and meets the rows $I_a$ and $I_{a+1}$ only in its end nodes. Vertical threads with different $c$ use disjoint pairs of columns, and those with the same $c$ have disjoint interiors, since $W_p$ does not contain both $(a,c)(a+1,c)$ and $(a+1,c)(a+2,c)$. Every vertex of a thread lies in a row congruent to $0$ modulo $10$ or in a column congruent to $0$ or $1$ modulo $10$.

Keep every thread that contains a rich edge, and reroute the others as follows.
\begin{itemize}
\item A horizontal thread in row $i=I_a$ between $\phi(a,c)$ and $\phi(a,c+1)$ contains the edges $(i,J_c+3)(i,J_c+4)$ and $(i,J_c+4)(i,J_c+5)$, which are the bottom edges of the brick $\mathrm{Br}(i-1,J_c+3)$. If the thread is pure, a rich edge of the brick lies on the path $(i,J_c+3),(i-1,J_c+3),(i-1,J_c+4),(i-1,J_c+5),(i,J_c+5)$, which replaces the two bottom edges. Its new vertices lie in a row congruent to $9$ and in columns congruent to $3,4,5$ modulo $10$.
\item A vertical thread for $(a,c)$ contains the edge $(I_a+5,J_c+1)(I_a+6,J_c+1)$, which is the left vertical edge of the brick $\mathrm{Br}(I_a+5,J_c+1)$; the other four vertices of this brick lie in the columns $J_c+2$ and $J_c+3$. If the thread is pure, a rich edge lies on the path $(I_a+5,J_c+1),(I_a+5,J_c+2),(I_a+5,J_c+3),(I_a+6,J_c+3),(I_a+6,J_c+2),(I_a+6,J_c+1)$, which replaces that edge. Its new vertices lie in rows congruent to $5,6$ and columns congruent to $2,3$ modulo $10$.
\end{itemize}
Both bricks are bricks, by parity. All vertices used lie in rows $19,\dots,10p+10$ and columns $20,\dots,20p+13$, so they are internal because $\ell\ge10p+30$; in particular both bricks consist of internal vertices. The new vertices avoid all original threads and nodes, by their residues. New vertices of horizontal and of vertical detours have different row residues. Two horizontal detours lie in different rows or, in the same row, in the disjoint column blocks $J_c+3,\dots,J_c+5$. Two vertical detours lie in disjoint column pairs or, for the same $c$, in disjoint row pairs. Hence the rerouted paths still form a subdivision of $W_p$, all of whose vertices are internal, and every thread contains a rich edge.
\end{proof}

\subsection{Forests of distinguished edges}

Let $H$ be a graph with at least one edge, $R$ a finite set, $\theta\colon E(H)\to R$ a surjection and $F_0$ a forest with vertex set $R$. Let $T_{F_0}$ be the graph on $V(H)\sqcup R$ with the edges of $H$, the incidences $\{u,\theta(e)\}$ for $u\in e$, and the edges of $F_0$, which we call \emph{distinguished}; for a partition $\mathcal P$ of $R$, $Q_{\mathcal P}$ is defined as in \cref{def:quotient}. No order on $R$ is used in this subsection, and the number of vertices of $H$ incident with a class is unrestricted.

\begin{theorem}\label{thm:forest-transfer}
Let $k\ge2$. If $\tw(T_{F_0})\ge g(10k+50)$, then there is a partition $\mathcal P$ of $R$ into sets inducing connected subgraphs of $F_0$ such that $\tw(Q_{\mathcal P})\ge k$.
\end{theorem}

\begin{proof}
Let $s=k+2$ and $\ell=10s+30=10k+50$. By \cref{thm:wall}, $T_{F_0}$ contains a subdivision $\mathsf S$ of $W_\ell$. Call an edge of $W_\ell$ pure if all edges of its thread are distinguished, and rich otherwise. If the edges of a cycle of $W_\ell$ were all pure, the union of their threads would be a cycle of distinguished edges, because threads meet only at their end nodes; this is impossible in the forest $F_0$. Hence every brick contains a rich edge, and \cref{lem:BR} yields a subdivision of $W_s$ inside $W_\ell$ whose threads each contain a rich edge. Replacing each of its edges by the corresponding thread of $\mathsf S$ gives a subdivision $\mathsf S^*$ of $W_s$ in $T_{F_0}$ in which every thread contains an edge that is not distinguished.

Let the parts of $\mathcal P$ be the vertex sets of the components of the graph formed by the distinguished edges of $\mathsf S^*$, together with singletons for the remaining elements of $R$. Each part induces a connected subgraph of $F_0$. Let $K$ be a component with at least two vertices.
\begin{enumerate}[label=(\alph*)]
\item $K$ contains at most one node. Otherwise a path in $K$ between two nodes leaves the first node along a thread; since interior vertices of threads have degree two in $\mathsf S^*$, it traverses the whole thread, which then consists of distinguished edges, a contradiction.
\item If $K$ contains no node, it is a subpath of the interior of one thread, because the interiors of the threads are the components of $\mathsf S^*$ minus its nodes.
\item If $K$ contains one node $\nu$, it consists of $\nu$ and initial segments of the threads at $\nu$: a path in $K$ from $\nu$ to another vertex avoids the other nodes, so it runs along a thread at $\nu$.
\end{enumerate}
Contract every such $K$ in $\mathsf S^*$. By (a)--(c) this shortens thread interiors and initial segments of threads at single nodes, identifies no two nodes and keeps a nondistinguished edge on every thread. The result is again a subdivision of $W_s$. It has no parallel edges: interior vertices of threads have two distinct neighbours, so two parallel edges would join two nodes and would be two threads between the same two nodes, which is impossible because $W_s$ is simple. It has no loops: an edge of $\mathsf S^*$ with both ends in one $K$ joins two elements of $R$, so it is distinguished and was contracted. Its edges are edges of $H$, which are edges of $Q_{\mathcal P}$, and incidences $\{u,x\}$, which become the edges $\{u,A\}$ of $Q_{\mathcal P}$ for the part $A\ni x$. Vertices of $H$ on $\mathsf S^*$ have degree at least two there, so they are not isolated in $H$. Mapping each contracted component and each remaining element of $R$ to its part, and each vertex of $H$ to itself, embeds the contracted subdivision into $Q_{\mathcal P}$. Hence $Q_{\mathcal P}$ contains a subdivision of $W_s$, and $\tw(Q_{\mathcal P})\ge\tw(W_s)\ge s-2=k$ by \cref{lem:tw-facts}(a) and \cref{lem:wall-grid}.
\end{proof}

\subsection{Ordering the parts}

We now return to a pattern $P=(H,R,\theta)$ with $N\ge1$ and its cover graph $F=\Cov(R)$ with the Hasse orientation. Let $d_F$ be the cycle rank of $F$. A \emph{cycle} of $F$ is the edge set of a connected subgraph in which every vertex has degree two.

\begin{lemma}\label{lem:cycle-count}
$F$ has at most $2^{d_F}-1$ cycles.
\end{lemma}

\begin{proof}
Choose a spanning tree in each component of $F$; their union $F_0$ is a spanning forest, and exactly $d_F$ edges of $F$ do not belong to $F_0$. Every cycle contains at least one of these $d_F$ edges. If two distinct cycles contained the same set of edges outside $F_0$, their symmetric difference would be a nonempty set of edges of $F_0$ in which every vertex has even degree. A nonempty forest has a vertex of degree one, a contradiction. Hence mapping a cycle to its set of edges outside $F_0$ is an injection into the nonempty subsets of a $d_F$-element set.
\end{proof}

\begin{lemma}\label{lem:split}
Let $\mathcal P$ be a partition of $R$ and let $\mathcal P'$ be obtained by replacing one part $A_0$ by two disjoint nonempty sets $A_1,A_2$ with union $A_0$. Then $\tw(Q_{\mathcal P})\le\tw(Q_{\mathcal P'})+1$.
\end{lemma}

\begin{proof}
Take a tree decomposition of $Q_{\mathcal P'}$, add the vertex $A_1$ to every bag, and then replace $A_1$ and $A_2$ by $A_0$ in every bag. The bags containing $A_0$ form the whole tree. A neighbour $x$ of $A_0$ in $Q_{\mathcal P}$ is a neighbour of $A_1$ or $A_2$ in $Q_{\mathcal P'}$, so some bag contains $x$ and $A_0$. All other vertices and edges are unaffected, and the width increases by at most one.
\end{proof}

Identifying two vertices is not a minor operation in general, which is why \cref{lem:split} is proved directly.

\begin{theorem}\label{thm:cycle-rank}
Let $k\ge2$, let $d\ge d_F$ and put $\mathsf a=2(2^d-1)$. If $\tw(T(P))\ge d+g\bigl(10(k+\mathsf a)+50\bigr)$, then $\cqw(P)\ge k$.
\end{theorem}

\begin{proof}
Let $F_0$ be a spanning forest of $F$ as in the proof of \cref{lem:cycle-count}. The graph $T(P)$ is obtained from $T_{F_0}$ by adding $d_F\le d$ edges, so $\tw(T_{F_0})\ge\tw(T(P))-d\ge g(10(k+\mathsf a)+50)$ by \cref{lem:tw-facts}(b). By \cref{thm:forest-transfer} there is a partition $\mathcal P$ of $R$ into sets inducing subtrees of $F_0$ with $\tw(Q_{\mathcal P})\ge k+\mathsf a$.

\emph{Protected edges.} For every cycle $Z$ of $F$ fix a cyclic traversal. Since the Hasse orientation has no directed cycle, $Z$ has an edge oriented along the traversal and an edge oriented against it; choose one of each and call them protected. By \cref{lem:cycle-count} there are at most $2(2^{d_F}-1)\le\mathsf a$ protected edges. For a protected edge in $F_0$, mark this edge. For a protected edge $\{x,y\}\notin E(F_0)$, mark one edge of the path between $x$ and $y$ in $F_0$, which exists because $x$ and $y$ lie in one component of $F$ and hence of $F_0$.

\emph{Refinement.} For every part $A\in\mathcal P$ delete the marked edges inside the tree $F_0[A]$, and let $\mathcal P'$ consist of the vertex sets of the resulting components. Each deletion inside a current part is a binary split, so $\mathcal P'$ arises from $\mathcal P$ by at most $\mathsf a$ binary splits, and $\tw(Q_{\mathcal P'})\ge k$ by \cref{lem:split}. Every part of $\mathcal P'$ induces a subtree of $F_0$, hence a connected subgraph of $F$. The two ends of every protected edge lie in different parts of $\mathcal P'$. For a protected edge of $F_0$ inside a part of $\mathcal P$ this holds because the edge was deleted from a tree. For a protected edge $\{x,y\}$ outside $F_0$ with $x,y$ in one part $A$ of $\mathcal P$, the path between $x$ and $y$ in $F_0$ lies in the subtree $F_0[A]$, and deleting its marked edge separates $x$ from $y$. Ends in different parts of $\mathcal P$ remain in different parts.

\emph{Acyclicity.} Consider the directed multigraph $D$ on the parts of $\mathcal P'$ with an arc from the part of $x$ to the part of $y$ for every cover $x\lessdot y$ whose ends lie in different parts. Suppose $D$ has a directed cycle. Then it has one through distinct parts $A_1,\dots,A_l$, $l\ge2$, using arcs that come from distinct covers $x_\iota\lessdot y_\iota$ with $x_\iota\in A_\iota$ and $y_\iota\in A_{\iota+1}$, indices modulo $l$. In each $A_{\iota+1}$ join $y_\iota$ to $x_{\iota+1}$ by the path in the tree $F_0[A_{\iota+1}]$, possibly of length zero. These paths lie in disjoint parts, so together with the covers they form a closed walk that repeats no vertex. If $l=2$ and both paths have length zero, then $y_1=x_2$ and $y_2=x_1$, so $x_1<y_1<x_1$, which contradicts antisymmetry. Hence we obtain a cycle $Z$ of $F$. The edges of $Z$ joining different parts of $\mathcal P'$ are exactly the covers $x_\iota\lessdot y_\iota$, and all of them are oriented along the traversal of $Z$ that follows the directed cycle. The two protected edges of $Z$ join different parts, so they are among these covers, but they are oriented in opposite directions with respect to every traversal of $Z$. This contradiction shows that $D$ is acyclic.

\emph{Conclusion.} List the parts of $\mathcal P'$ along a topological order of $D$. If $x<y$ in $R$, then along a saturated chain from $x$ to $y$ the index of the part does not decrease at covers inside a part and increases at the other covers. Hence the ordered partition is isotone. Its parts are connected by \cref{lem:convex-connected}, so it is a connected isotone ordered partition with quotient $Q_{\mathcal P'}$, and $\cqw(P)\ge k$.
\end{proof}

If $F$ is a forest, there are no cycles and no protected edges, and the proof shows that the parts of every partition of $R$ into sets inducing connected subgraphs of $F$ can be ordered isotonically. Connectivity of $R[A]$ alone does not suffice: for the chain $a<b<c$, the parts $\{a,c\}$ and $\{b\}$ cannot be ordered isotonically.

\begin{example}\label{ex:crown}
Without protection, contraction of connected parts can produce a directed cycle. Let $R$ have minimal elements $a_1,a_2$ and maximal elements $b_1,b_2$ with $a_i<b_j$ for all $i,j$, so that $\Cov(R)$ is a $4$-cycle. The parts $\{a_1,b_1\}$ and $\{a_2,b_2\}$ are connected and even convex, but the covers $a_1\lessdot b_2$ and $a_2\lessdot b_1$ run between them in opposite directions, so no order of the two parts is isotone.
\end{example}

Stanley gives the same partition of the same poset, with a least and a greatest element adjoined as two further singleton parts, as an example of a partition that is connected and convex but not compatible \cite[Fig.~1]{Sta86}.

\section{The classification for bounded total cycle rank}\label{sec:classification}

\begin{theorem}\label{thm:classification}
Let $d\ge0$ and let $\mathcal C$ be a class of patterns whose cover graphs have cycle rank at most $d$, and let $\sem\in\{\mathrm w,\mathrm s\}$.
\begin{enumerate}[label=\textup{(\roman*)}]
\item If $\tw(T(P))$ is bounded on $\mathcal C$, then $\TempHom_{\sem}(\mathcal C)$ is FPT.
\item If $\mathcal C$ is recursively enumerable and $\tw(T(P))$ is unbounded on $\mathcal C$, then the restriction of $\TempHom_{\sem}(\mathcal C)$ to simple hosts is $\#\mathrm W[1]$-hard, by a reduction that queries only patterns produced by the enumeration of $\mathcal C$.
\item For every pattern $P$ of total cycle rank at most $d$ and every $k\ge2$, $\cqw(P)\le\tw(T(P))$, and $\tw(T(P))\ge d+g(10(k+2^{d+1}-2)+50)$ implies $\cqw(P)\ge k$.
\end{enumerate}
\end{theorem}

\begin{proof}
Part (i) is \cref{thm:algorithm}, which needs no assumption on $d$. Part (iii) is \cref{lem:quotient-minor} together with \cref{thm:cycle-rank}, applied with the given $d$, which is at least the cycle rank of $\Cov(R)$; for $N=0$ the hypothesis of the implication in (iii) fails, because $\tw(T(P))\le0<g(\cdot)$. For (ii), part (iii) shows that $\cqw$ is unbounded on $\mathcal C$, and \cref{thm:criterion} applies.
\end{proof}

For recursively enumerable classes of uniformly bounded total cycle rank, bounded incidence treewidth is therefore equivalent to FPT under $\mathrm{FPT}\ne\#\mathrm W[1]$: a $\#\mathrm W[1]$-hard problem is not FPT if $\mathrm{FPT}\ne\#\mathrm W[1]$. The theorem includes all Hasse forests, for which $d=0$. The proof uses the bound $d$ for the whole class: the number of protected edges in \cref{thm:cycle-rank} grows with $d$, and we do not know whether a bound on the cycle rank of each block of the cover graph suffices. (A bound for each component implies a bound for each block.)

The following special cases are contained in \cref{thm:classification} with $d=0$: patterns with one selected total order, where $\Cov(R)$ is a path; disjoint unions of chains; posets whose components are tree orders or their duals; and arbitrary orientations of trees, such as fences, which have neither a least nor a greatest element. In all of them the fibres of $\theta$ may be arbitrary. For one selected total order and bijective $\theta$, \cref{thm:classification} classifies classes of patterns that each carry their own order, which is a different setting from the classification of \cite[Theorem~1.15]{MMR26}, where all total orders on each graph of the class are allowed.

The lower bound of that classification \cite[Lemma~5.16]{MMR26} therefore concerns only classes that contain, with every graph, all total orders of its edges, and it is $\mathrm W[1]$-hardness in the sense of \cite[Section~2.3]{MMR26}. Such a class has total cycle rank $0$, and \cref{thm:criterion} recovers this lower bound with $\#\mathrm W[1]$-hardness, in both semantics and on simple hosts. Suppose that the line graph of a graph $H$ has a semi-induced matching of size $k^2$ in the sense of \cite[Definition~1.14]{MMR26}: there are distinct edges $e_{(a,b)}$ and $f_{(a,b)}$ of $H$, $(a,b)\in[k]^2$, such that $e_{(a,b)}$ and $f_{(a,b)}$ share a vertex $v_{(a,b)}$ and $e_{(a,b)}\cap f_{(a',b')}=\emptyset$ whenever $(a,b)\ne(a',b')$. The vertices $v_{(a,b)}$ are distinct, since $v_{(a,b)}=v_{(a',b')}$ would lie in $e_{(a,b)}\cap f_{(a',b')}$. Order $E(H)$ totally by listing first the edges $e_{(a,b)}$ in lexicographic order of $(a,b)$, then the edges $f_{(a,b)}$ in lexicographic order of $(b,a)$, then the other edges, and let $\theta$ be the identity. The sets $\{e_{(a,b)}:b\in[k]\}$, the sets $\{f_{(a,b)}:a\in[k]\}$ and the singletons of the other edges are intervals of this order, so, listed along it, they form a connected isotone ordered partition $C$ of the resulting pattern $P$. In $Q_C$ the vertex of $\{e_{(a,b)}:b\in[k]\}$ and the vertex of $\{f_{(a',b)}:a'\in[k]\}$ are both adjacent to $v_{(a,b)}$, and these $k^2$ paths of length two are internally disjoint. Contracting one edge of each of them shows that $K_{k,k}$ is a minor of $Q_C$, so $\cqw(P)\ge\tw(K_{k,k})\ge k$ by \cref{lem:tw-facts}(a),(c). Hence, if $\mathcal H$ is a recursively enumerable class of graphs whose line graphs have unbounded semi-induced matching number, the class of all totally ordered patterns on graphs of $\mathcal H$ is recursively enumerable and has unbounded connected quotient width, and \cref{thm:criterion} applies. If the semi-induced matching number is bounded, the toadwidth of these patterns is bounded by \cite[Lemma~1.16]{MMR26}, so $\tw(T(P))$ is bounded by \cref{thm:width}(c), and both problems are fixed-parameter tractable by \cref{thm:algorithm}.

\section{Hosts that are disjoint unions of stars}\label{sec:stars}

In this section the underlying graph of every pattern is a \emph{star forest}: each component is an isolated vertex or a star $K_{1,t}$ with $t\ge1$. Let $P=(H,R,\theta)$ be such a pattern with $N\ge1$. The edge sets of the nonisolated components are the \emph{blocks} of $P$; let $\mathsf c$ be their number and $u$ the number of blocks of size one. In every block fix a \emph{centre}, the common vertex of its edges, or an arbitrary endpoint for a block of size one. Let $C$, $B_j$, $\rho$ and the weights $v_j$ be as in \cref{sec:extraction}. Let $F'_C$ be the bipartite graph whose vertices are the blocks and the elements of $[m]$, a block $\beta$ being adjacent to $j$ if $\beta\cap B_j\ne\emptyset$.

\begin{lemma}\label{lem:star-quotient}
$\tw(Q_C)=\max(2,\tw(F'_C))$.
\end{lemma}

\begin{proof}
The centre of $\beta$ is an endpoint of every edge of $\beta$ and of no other edge, so it is adjacent to $j$ in $Q_C$ exactly when $\beta$ is adjacent to $j$ in $F'_C$. Centres of different blocks are not adjacent. Hence $Q_C$ contains $F'_C$ as the subgraph induced by the centres and $[m]$. Every other vertex of $H^\circ$ lies on exactly one edge $q$, of some block $\beta$, and its neighbours in $Q_C$ are the centre of $\beta$ and $\rho(q)$, which are adjacent. Attaching for each such vertex a bag consisting of it and these two neighbours to a bag of a tree decomposition of $F'_C$ containing both gives a tree decomposition of $Q_C$ of width $\max(2,\tw(F'_C))$. Conversely $Q_C$ contains $F'_C$ and a triangle.
\end{proof}

Let $G$, $\mathsf A$, the flag tuples $\mathcal S$ with levels $c_q$, the sign $\varepsilon(\mathcal S)$ and $\mathrm{rk}_s$ be as in \cref{sec:extraction}.

\begin{definition}\label{def:star-host}
The host $\Lambda=\Lambda_{\mathcal S,s}$ has an isolated vertex $\bot$, a \emph{hub} $(\beta,y)$ for every block $\beta$ and every $y\in V(G)$, and, for every hub $(\beta,y)$, every $q\in\beta$, every $g\in V(G)$ with $\mathsf A(y,g)=1$ and every $i\in[s]$, a leaf joined to $(\beta,y)$ by an edge of colour $q$ and key $g$ with timestamp $\mathrm{rk}_s(\rho(q),g,c_q,i)$. The hub and its leaves have \emph{label} $\beta$. For a set $S$ of blocks and a set $D\subseteq E(H)$, the host $\Lambda[S,D]$ consists of $\bot$, all vertices with labels in $S$, and the edges between them whose colour is not in $D$.
\end{definition}

Every $\Lambda[S,D]$ is a simple host whose components are stars and isolated vertices, and
\[
\abs{V(\Lambda[S,D])}=1+\abs Sn+2s\abs{E(G)}\sum_{\beta\in S}\abs\beta,
\]
which does not depend on $D$. Let
\[
\Phi^\star_{\sem}(\mathcal S,s)=\sum_{S,D}(-1)^{\mathsf c-\abs S+\abs D}\,\frac{\hsem(P,\Lambda_{\mathcal S,s}[S,D])}{\abs{V(\Lambda_{\mathcal S,s}[S,D])}^z},
\]
where $S$ runs over the sets of blocks and $D$ over the subsets of $E(H)$. Let $\mathcal G$ be the set of bijections $\gamma\colon E(H)\to E(H)$ that map every block onto a block.

\begin{lemma}\label{lem:star-filter}
$\Phi^\star_{\sem}(\mathcal S,s)$ is the number of homomorphisms from $P^\circ$ to $\Lambda=\Lambda_{\mathcal S,s}$, in the semantics $\sem$, that use every label and every colour. For each of them the map $\gamma$ sending $e$ to the colour of $\xi(e)$ belongs to $\mathcal G$. For fixed $\gamma\in\mathcal G$, maps $\chi\colon E(H)\to V(G)$ and $i\colon E(H)\to[s]$, indexed by target colours, the number of such homomorphisms with colour map $\gamma$ whose image of $\gamma^{-1}(q)$ has key $\chi_q$ and last coordinate $i_q$ for all $q$ is
\[
\omega(\chi)=2^u\prod_{\beta}\Bigl|\bigcap_{q\in\beta}N_G(\chi_q)\Bigr|
\]
if the timestamps $t(e)=\mathrm{rk}_s(\rho(\gamma e),\chi_{\gamma e},c_{\gamma e},i_{\gamma e})$ satisfy the temporal condition, and $0$ otherwise; here $N_G(g)$ is the neighbourhood of $g$ in $G$.
\end{lemma}

\begin{proof}
By \eqref{eq:isolates} the division is exact and we may count homomorphisms of $P^\circ$. A homomorphism into $\Lambda$ lies in $\Lambda[S,D]$ exactly when the labels it uses lie in $S$ and the colours it uses avoid $D$, so the alternating sums over $S$ and $D$ retain exactly the homomorphisms using all labels and all colours. Each block spans a connected subgraph of $H$, so it is mapped into one component of $\Lambda$, which carries a single label. Since all $\mathsf c$ labels are used by the $\mathsf c$ blocks, blocks correspond bijectively to labels. Since all $N$ colours are used by the $N$ edges, $\gamma$ is a bijection, and it maps each block $\beta'$ into the block given by its label; comparing cardinalities, $\gamma(\beta')$ is that whole block. Thus $\gamma\in\mathcal G$.

Fix $\gamma$, $\chi$ and $i$. For a block $\beta'$ with at least two edges, the images of its edges have distinct colours and share the image of the centre, which therefore has degree at least two and is a hub $(\gamma(\beta'),y)$. The image of an edge $e=\hat c\ell$ of $\beta'$ is the edge from this hub to the leaf with colour $\gamma(e)$, key $\chi_{\gamma e}$ and last coordinate $i_{\gamma e}$; it exists if and only if $\mathsf A(y,\chi_{\gamma e})=1$, and it determines the image of $\ell$. A block $\beta'$ of size one is mapped onto an edge from a hub $(\gamma(\beta'),y)$ to a leaf in one of two orientations. Hence the homomorphisms correspond to the choices of $y_\beta\in\bigcap_{q\in\beta}N_G(\chi_q)$ for every block $\beta$ and of an orientation for every block of size one, subject to the temporal condition, which depends only on $t$.
\end{proof}

The analysis of the temporal condition in \cref{lem:temporal} uses only that the colour map is a bijection of $E(H)$, so it applies to $\gamma\in\mathcal G$. Let $\mathcal G(P,C)$ be the set of $\gamma\in\mathcal G$ for which $\rho\circ\gamma$ is isotone on $\preccurlyeq$, let $J_{\gamma,j}$ be the preorder on $B_j$ with $q\sqsubseteq q'$ if $\gamma^{-1}(q)\preccurlyeq\gamma^{-1}(q')$, and put $a^\star_v(P,C)=\sum_{\gamma\in\mathcal G(P,C)}\prod_jD_{v_j}(J_{\gamma,j})$.

\begin{theorem}\label{thm:star-identity}
For every star-forest pattern $P$ with $N\ge1$, every connected isotone ordered partition $C$ of $R$ and every graph $G$ with at least one vertex, $a_v^\star(P,C)$ is a positive integer and
\[
2^u\,a^\star_v(P,C)\,\shom(F'_C,G)=\sum_{\mathcal S}\varepsilon(\mathcal S)\,\Phi^\star_{\mathrm w}(\mathcal S,1)=(-1)^h\sum_{\mathcal S}\varepsilon(\mathcal S)\,p^\star_{\mathcal S}(-1),
\]
where $p^\star_{\mathcal S}$ is the polynomial of degree at most $h$ interpolating $\Phi^\star_{\mathrm s}(\mathcal S,s)$ at $s=1,\dots,h+1$.
\end{theorem}

\begin{proof}
By \cref{lem:star-filter} and \cref{lem:temporal}, $\Phi^\star_{\mathrm w}(\mathcal S,1)=\Psi^\star(\mathcal S)$, where
\[
\Psi^\star(\mathcal S)=\sum_{\gamma\in\mathcal G}\ \sum_\chi\omega(\chi)\,\ind{(\gamma,\chi,\mathcal S)\text{ is viable}},
\]
and as in \cref{cor:interpolation} the strict counts are polynomials in $s$ of degree at most $h$ with value $(-1)^h\Psi^\star(\mathcal S)$ at $s=-1$. As in the proof of \cref{lem:flag-sum}, the signed sum over flag tuples removes every $\chi$ that takes two values on some $B_j$, and gives
\[
\sum_{\mathcal S}\varepsilon(\mathcal S)\Psi^\star(\mathcal S)=a^\star_v(P,C)\sum_{g\in V(G)^m}\omega(g\circ\rho).
\]
For $\chi=g\circ\rho$, the factor of a block $\beta$ in $\omega(\chi)$ counts the $y_\beta\in V(G)$ adjacent to $g_j$ for every $j$ adjacent to $\beta$ in $F'_C$. Hence $\sum_g\omega(g\circ\rho)=2^u\shom(F'_C,G)$. The identity lies in $\mathcal G(P,C)$ and contributes $1$, and every term is $0$ or $1$.
\end{proof}

\begin{theorem}\label{thm:star-hosts}
Let $\mathcal C$ be a recursively enumerable class of star-forest patterns with unbounded connected quotient width, and let $\sem\in\{\mathrm w,\mathrm s\}$. Then $\TempHom_{\sem}(\mathcal C)$ restricted to hosts that are disjoint unions of stars and isolated vertices is $\#\mathrm W[1]$-hard.
\end{theorem}

\begin{proof}
By \cref{lem:star-quotient}, $\tw(F'_C)$ is unbounded over the connected isotone ordered partitions of members of $\mathcal C$. Select witnesses $(P_i,C_i)$ with $\tw(F'_{C_i})\ge\max(i,\tw(F'_{C_{i-1}})+1)$, where $\tw(F'_{C_0})=-1$, exactly as in the proof of \cref{thm:criterion}. The class of graphs isomorphic to some $F'_{C_i}$ is recursively enumerable, has unbounded treewidth, and allows recovery of $(P_i,C_i)$, so its homomorphism counting problem is $\#\mathrm W[1]$-hard by \cref{thm:dj}. If $G$ has no vertices, then $\shom(F'_{C_i},G)=0$. Otherwise, by \cref{thm:star-identity}, $\shom(F'_{C_i},G)$ is computed from at most $2^{\mathsf c+N}N^N$ queries in weak semantics, or $(h+1)2^{\mathsf c+N}N^N$ queries in strict semantics, on hosts $\Lambda[S,D]$ with at most $1+\mathsf cn+2(h+1)N\abs{E(G)}$ vertices, using the positive pattern-dependent number $2^ua_v^\star(P_i,C_i)$. The host size is linear in the size of $G$, so no case distinction is needed.
\end{proof}

\section{Toadwidth and incidence treewidth}\label{sec:width}

Throughout this section $P=(H,R,\theta)$ is a pattern with $N\ge1$. Let $F=\Cov(R)$, $w=\tw(T(P))$, $k=\tdw(P)\ge1$, let $\delta$ be the degeneracy of $F$, and put $\hat w=\max(w,3)$.

\begin{theorem}\label{thm:width}
Let $P$, $w$, $k$, $\delta$ and $\hat w$ be as above.
\begin{enumerate}[label=\textup{(\alph*)}]
\item $k\le3\cdot4^{\hat w+1}(2\hat w^2+5\hat w+4)$.
\item $w\le3\bigl(5k+\delta(\delta+1)k4^k\bigr)-1$.
\item If $F$ is a forest, then $w\le27k-1$ and $k\le3\bigl(1+136(\hat w+1)\bigr)(2\hat w^2+5\hat w+4)$.
\item If $\theta$ is injective, then $w\le3\bigl(4k+\delta(\delta+1)k4^k\bigr)-1$, and $w\le24k-1$ if moreover $F$ is a forest.
\item On every class of patterns the following are equivalent: $w$ is bounded; $k$ and $\delta$ are bounded; $k$ is bounded and for some $t$ no cover graph contains $K_{t,t}$ as a subgraph.
\end{enumerate}
\end{theorem}

The arguments follow the comparison of Gurski and Wanke between clique-width of line graphs and treewidth \cite{GW07,GW00}, adapted to arcs, to cover edges, which must be recovered from the transitive arc relation, and to classes with several edges.

\subsection{Cuts of expressions}

Fix a $k$-expression for $\oad(P)$. In its syntax tree, every leaf introduces an edge of $H$ and every node with two children is a union. Suppressing the nodes with one child gives a rooted binary tree $\mathfrak A$ whose leaves are the edges of $H$. For a node $t$ of $\mathfrak A$ let $X_t$ be the set of leaves below $t$.

\begin{lemma}\label{lem:cut}
For every node $t$, the set $X_t$ is the union of at most $k$ classes such that any two edges $e,e'$ in one class have the same relations to every $f\notin X_t$: $f$ is joined to $e$ by an undirected edge if and only if it is joined to $e'$, and the same holds for arcs from $e$ to $f$ and for arcs from $f$ to $e$.
\end{lemma}

\begin{proof}
Use the labels at the end of the subexpression of $t$. No outside edge is then present. Subsequent joins act uniformly on each label, and relabelling never separates equally labelled edges.
\end{proof}

For $X\subseteq E(H)$, let $Z(X)$ be the set of vertices of $H$ lying on an edge in $X$ and on an edge outside $X$, and let $\Split(X)$ be the set of classes $x\in R$ whose fibre $\theta^{-1}(x)$ meets both $X$ and $E(H)\setminus X$. Fix once and for all a \emph{representative} $r_x\in\theta^{-1}(x)$ of every class, and let $Y(X)=\{x\in R:r_x\in X\}$.

\begin{lemma}\label{lem:cut-bounds}
For every node $t$ of $\mathfrak A$, with $X=X_t$ and $Y=Y(X)$:
\begin{enumerate}[label=\textup{(\roman*)}]
\item $\abs{Z(X)}\le4k$;
\item $\abs{\Split(X)}\le k$;
\item $Y$ is the union of at most $k$ classes such that elements $x,x'$ of one class satisfy $x<y\Leftrightarrow x'<y$ and $y<x\Leftrightarrow y<x'$ for every $y\in R\setminus Y$;
\item $Y$ is the union of at most $k4^k$ classes such that elements of one class have the same neighbours in $R\setminus Y$ in the graph $F$.
\end{enumerate}
\end{lemma}

\begin{proof}
(i) For a class $K$ of \cref{lem:cut}, every outside edge meeting one edge of $K$ meets all of them. If $K$ contains disjoint edges $ab,cd$, every such outside edge joins $\{a,b\}$ to $\{c,d\}$, so the boundary vertices contributed by $K$ lie in these four vertices. Otherwise $K$ is a pairwise intersecting family of edges, hence a star or a triangle: from $ab,ac$, any edge avoiding $a$ must be $bc$, after which every edge lies in $\{a,b,c\}$. Families of at most two edges span at most three vertices. In a star with at least three leaves, every outside edge meeting $K$ contains its centre and no leaf (an edge from the centre to a leaf already belongs to $K$). Thus each class contributes at most four boundary vertices.

(ii) For every split class $x$ choose $e_x\in\theta^{-1}(x)\cap X$ and $f_x\in\theta^{-1}(x)\setminus X$. There are arcs both ways between $e_x,f_x$, but at most one between $e_{x'},f_x$ for $x'\ne x$. The $e_x$ therefore have distinct cut classes.

(iii) Group $x\in Y$ by the cut class of $r_x$. For $y\notin Y$, $r_y\notin X$, and the two arc directions between $r_x,r_y$ encode $x<y$ and $y<x$.

(iv) Refine (iii) by the sets of its classes containing an element above $x$ in $Y$, respectively below $x$ in $Y$. There are at most $k4^k$ refined classes. For $x,x'$ in one refined class and $y\notin Y$, (iii) preserves $x<y$. An intermediate $z$ with $x<z<y$ exists outside $Y$ simultaneously for $x,x'$ by (iii); inside $Y$, its existence is determined by the recorded classes above $x$ and their common relation to $y$. Hence $x\lessdot y\iff x'\lessdot y$; the reverse direction is dual.
\end{proof}

Call an edge of $F$ with exactly one end in $Y$ a \emph{crossing} edge of $Y$. Suppose every edge of $F$ has a designated \emph{parent} end; the other end is its \emph{child}. Let $\cpar(Y)$ be the set of parent ends of crossing edges of $Y$.

\begin{lemma}\label{lem:parents}
Let $\mathfrak A$ be as above.
\begin{enumerate}[label=\textup{(\alph*)}]
\item Order $R$ by repeatedly deleting a vertex of minimum degree from $F$, and let the parent of an edge be its end deleted later. Then every element has at most $\delta$ parents among its neighbours, and $\abs{\cpar(Y(X_t))}\le\delta(\delta+1)k4^k$ for every node $t$.
\item If $F$ is a forest, choose a root in every component and let the parent of an edge be its end closer to the root. Then $\abs{\cpar(Y(X_t))}\le4k$ for every node $t$.
\end{enumerate}
\end{lemma}

\begin{proof}
(a) A vertex has at most $\delta$ later-deleted neighbours. For a class $K$ of \cref{lem:cut-bounds}(iv), let $N_K$ be its common outside neighbourhood. Since $K\times N_K$ forms a biclique, one side $U$ has size at most $\delta$; otherwise it contains $K_{\delta+1,\delta+1}$, contradicting degeneracy. Every parent of a crossing edge at $K$ is a vertex of $U$ or one of its at most $\delta$ parents. This gives $\delta(\delta+1)$ per class.

(b) Fix a class $K$ of \cref{lem:cut-bounds}(iii). Its crossing covers $x\lessdot y$ cannot include disjoint edges $x_1y_1,x_2y_2$: (iii) would give $x_1<y_2$ and $x_2<y_1$. Contract the two edges in the forest. The saturated chains witnessing the cross relations become directed walks between the two contracted vertices in opposite directions. Their concatenation is a nonempty closed directed walk in an oriented forest, impossible because every nonempty closed walk in a forest traverses some edge both ways. Thus these crossing edges pairwise intersect and, being bipartite, form a star. The parents of a star lie among its centre and the centre's parent, at most two vertices. The downward crossing covers give another two. Sum over the at most $k$ classes.
\end{proof}

\begin{proposition}\label{prop:width-upper}
Parts \textup{(b)}, \textup{(d)} and the first bound in \textup{(c)} of \cref{thm:width} hold.
\end{proposition}

\begin{proof}
Choose parents by \cref{lem:parents}(a), or by (b) for forests. Put
$\mathcal D(X)=Z(X)\cup\Split(X)\cup\cpar(Y(X))$.
At an internal node $t$ with children $t_1,t_2$, use the bag
$\mathcal D(X_t)\cup\mathcal D(X_{t_1})\cup\mathcal D(X_{t_2})$.
At the leaf of $e=uv$ of class $x$, use $\{u,v,x\}$, adding all parents of $x$ if $e=r_x$. Attach singleton bags for static isolates. Internal bag sizes are at most $3(5k+\delta(\delta+1)k4^k)$, or $27k$ for forests, by \cref{lem:cut-bounds,lem:parents}. Leaf sizes are at most $3+\delta$, or $4$, and obey these bounds. Injective $\theta$ makes $\Split(X)$ empty and yields (d).

To check connectedness, label each tree edge above a nonroot node $t$ by $\mathcal D(X_t)$. This label lies in both endpoint bags: for a leaf $e$, $Z(\{e\})\subseteq e$, $\Split(\{e\})\subseteq\{\theta(e)\}$, and $Y(\{e\})$ is empty unless $e=r_x$, when every crossing parent is $x$ or a parent of $x$. At the root $\mathcal D(E(H))=\emptyset$. Thus internal bags are unions of incident labels.

The leaf of $e$ covers its incidence triangle; the leaf of $r_x$ covers every cover edge with child $x$. For a nonisolated static vertex $u$, the labels containing $u$ are exactly the tree edges separating two leaves of edges incident with $u$. Together with those leaves these form their minimal spanning subtree, exactly the bags containing $u$. For a class $x$, split labels and fibre leaves form the minimal subtree spanning $\theta^{-1}(x)$. Parent labels and the representative leaves $r_c$ of children $c$ of $x$ add precisely the paths from $r_x$ to $r_c$. All these subtrees meet at $r_x$, proving connectedness.
\end{proof}

\subsection{From tree decompositions to expressions}

Let $T^+$ be the graph obtained from $T(P)$ by adding a new vertex $\hat e$ for every $e=uv\in E(H)$, adjacent to $u$, $v$ and $\theta(e)$. The triangle $\{u,v,\theta(e)\}$ lies in a bag of every tree decomposition of $T(P)$, by \cref{lem:tw-facts}(d); attaching the bag $\{u,v,\theta(e),\hat e\}$ there shows $\tw(T^+)\le\hat w$. Let $\mathsf D$ be the directed graph on $R\cup\{\hat e:e\in E(H)\}$ with an arc $x\to y$ for every cover $x\lessdot y$ and arcs $\hat e\to\theta(e)$ and $\theta(e)\to\hat e$ for every $e$. Its underlying graph is a subgraph of $T^+$. For edges $e\ne f$ there is a directed walk from $\hat e$ to $\hat f$ if and only if $\theta(e)\le\theta(f)$: a walk projects to a directed walk of covers from $\theta(e)$ to $\theta(f)$ after deleting the steps through vertices $\hat g$, and conversely a saturated chain extends to such a walk. We write $p\rightsquigarrow p'$ if there is a directed walk, possibly of length zero, from $p$ to $p'$ in $\mathsf D$.

By \cite[Lemma~7.4]{CFK15}, $T^+$ has a nice tree decomposition of width at most $\hat w$: it is rooted, the root and leaf bags are empty, and every other node either introduces one vertex into the bag of its unique child, forgets one vertex of it, or is a join node with two children having the same bag. Since the root bag is empty and the occurrences of each vertex form a subtree, every vertex is forgotten at exactly one node. For a node $t$ let $V_t$ be the set of vertices forgotten at $t$ or below, $E_t=\{e:\hat e\in V_t\}$, and let $B_t$ be the set of vertices of $R\cup\{\hat e:e\in E(H)\}$ in the bag of $t$; so $\abs{B_t}\le\hat w+1$.

\begin{lemma}\label{lem:td-cut}
Let $t$ be a node.
\begin{enumerate}[label=\textup{(\alph*)}]
\item Every vertex outside $V_t$ adjacent in $T^+$ to a vertex of $V_t$ lies in the bag of $t$.
\item For $e\in E_t$ and $f\notin E_t$, $\theta(e)\le\theta(f)$ holds if and only if $\hat e\rightsquigarrow p\rightsquigarrow\hat f$ for some $p\in B_t$, and $\theta(f)\le\theta(e)$ holds if and only if $\hat f\rightsquigarrow p\rightsquigarrow\hat e$ for some $p\in B_t$.
\item $\abs{Z(E_t)}\le2(\hat w+1)$.
\end{enumerate}
\end{lemma}

\begin{proof}
(a) A bag containing an edge $yy'$ with $y\in V_t$, $y'\notin V_t$ lies below $t$. The occurrence subtree of $y'$ must reach $t$, since otherwise $y'$ would also be forgotten at or below $t$.

(b) Reachability between event vertices is the temporal order. A walk from $\hat e\in V_t$ to $\hat f\notin V_t$ first exits $V_t$ at a vertex of $B_t$ by (a); the reverse direction is identical. Concatenating the two walks proves each converse.

(c) A shared endpoint $z$ outside $V_t$ lies in the bag, being adjacent to an inside event vertex. If $z\in V_t$, an outside event vertex $\hat f$ incident with it lies in the bag by (a). Charge $z$ either to itself in the bag or to one of the two ends of such an $f$.
\end{proof}

For $e\in E_t$, its \emph{outside type} at $t$ is the triple formed by the sets of edges $f\notin E_t$ that share an endpoint with $e$, that receive an arc from $e$, and that send an arc to $e$ in $\oad(P)$. By \cref{lem:td-cut}(b) the last two sets are determined by the pair $(B^+_t(e),B^-_t(e))$ with $B_t^+(e)=\{p\in B_t:\hat e\rightsquigarrow p\}$ and $B_t^-(e)=\{p\in B_t:p\rightsquigarrow\hat e\}$. An edge $f\notin E_t$ shares an endpoint with $e$ if and only if it contains a vertex of $e\cap Z(E_t)$, so the first set is determined by the set $e\cap Z(E_t)$ of at most two elements, which by \cref{lem:td-cut}(c) takes at most $1+2(\hat w+1)+\binom{2(\hat w+1)}2=2\hat w^2+5\hat w+4$ values.

\begin{lemma}\label{lem:td-to-expression}
If for every node $t$ at most $\kappa$ outside types occur on $E_t$, then $\tdw(P)\le3\kappa$.
\end{lemma}

\begin{proof}
As $E_t$ grows, types coarsen by restriction to the smaller outside set. Two edges of one type have identical relations of both kinds and directions to every outside edge.
Colour the decomposition nodes with three colours, distinct on parent--child pairs and between the children of a join, and assign disjoint palettes of $\kappa$ labels to the colours. Inductively construct $\oad(P)[E_t]$ with one label per type in $t$'s palette. Leaf sets are empty.

At an introduce node, or when forgetting a nonevent vertex, $E_t$ and its types are unchanged; relabel the child's palette into $t$'s. When forgetting $\hat e$, introduce $e$ with a label from the third palette and union it with the child's expression. For every child type, add the undirected join and either directed join precisely when that relation holds to $e$, which is uniform on the type. Relabel into $t$'s palette according to the coarsened types. At a join node the children use different palettes; between any pair of child types the relations are uniform, since each child lies outside the other. Add precisely those joins and relabel into $t$'s palette. An empty child requires only relabelling the other.

These operations obey the definition: unions have disjoint label sets, joins use distinct labels, and destination palettes for relabelling are unused (allowed by \cite[Definition~1.8]{MMR26}). A relation is created exactly at the lowest node containing its two edges. Subsequent joins concern a newly introduced edge or different children, never two already combined edges. The empty root bag gives $E_t=E(H)$, so the result is the desired graph using at most $3\kappa$ labels.
\end{proof}

\begin{proposition}\label{prop:width-lower}
Part \textup{(a)} and the second bound in \textup{(c)} of \cref{thm:width} hold.
\end{proposition}

\begin{proof}
In general the two reachability subsets of $B_t$ have at most $4^{\hat w+1}$ possibilities. The endpoint subset has at most $2\hat w^2+5\hat w+4$ possibilities, so \cref{lem:td-to-expression} proves (a).

If $F$ is a forest, the underlying graph $\mathsf F$ of $\mathsf D$ is obtained by attaching each $\hat e$ as a leaf to $\theta(e)$. Its edges are traversable in one direction (covers) or both (event--class edges). Reachability is equivalent to traversability of the unique path.
Fix $t$ and let $b=|B_t|$. In each component containing terminals from $B_t$, take their minimal spanning subtree $\mathsf S$ and mark its terminals and vertices of degree at least three. There are at most $2b$ marks and at most $2b$ segments between marks, because a tree has at most its number of leaves minus two vertices of degree at least three. For $p\in\mathsf S$ put
$\Pi(p)=(\{q\in B_t:p\rightsquigarrow q\},\{q\in B_t:q\rightsquigarrow p\})$.
At an interior point of a segment with ends $a,a'$, every terminal path exits through an end. Thus $\Pi(p)$ is determined by the segment and the four truth values $p\rightsquigarrow a$, $a\rightsquigarrow p$, $p\rightsquigarrow a'$, $a'\rightsquigarrow p$. Including marked points gives at most $2b+16\cdot2b=34b$ values.

For $e\in E_t$, $\hat e$ is not a terminal. If its component has none, both reachability sets are empty. Otherwise let $p$ be its nearest point of $\mathsf S$. Each component of $(B_t^+(e),B_t^-(e))$ is the corresponding component of $\Pi(p)$ or empty, according to traversability between $\hat e$ and $p$. Hence at most $4\cdot34b+1\le136(\hat w+1)+1$ pairs occur. Multiply by the endpoint-subset bound and apply \cref{lem:td-to-expression}.
\end{proof}

\subsection{Degeneracy and bicliques}

\begin{lemma}\label{lem:biclique}
If $F$ contains no $K_{t,t}$ as a subgraph, where $t\ge2$, then $\delta\le2k4^k(t-1)+t-2$.
\end{lemma}

\begin{proof}
Put $\kappa=k4^k$. For nonempty $S\subseteq R$, it suffices to find a vertex of degree at most $2\kappa(t-1)+t-2$ in $F[S]$. If $|S|\le\kappa(t-1)$ this is immediate. Otherwise restrict $\mathfrak A$ to the representative leaves $r_x$, $x\in S$, and suppress unary nodes. Choose a lowest node whose class set $Y'$ has more than $\kappa(t-1)$ elements. Its children have at most this many, so $|Y'|\le2\kappa(t-1)$. This is a cut of the original tree, restricted to $S$. By \cref{lem:cut-bounds}(iv), $Y'$ has at most $\kappa$ outside-neighbourhood classes, one of size at least $t$. Its common neighbourhood in $S\setminus Y'$ has at most $t-1$ vertices, since $K_{t,t}$ is excluded. A vertex of this class therefore has degree at most $|Y'|-1+t-1$.
\end{proof}

\begin{proof}[Proof of \cref{thm:width}]
Parts (a)--(d) are \cref{prop:width-upper,prop:width-lower}. For (e), patterns without edges have $w\le0$ and $k=\delta=0$ and do not affect boundedness, so we may apply (a)--(d) to the others: if $w$ is bounded, then $k$ is bounded by (a), and $\delta\le w$ because $F$ is a subgraph of $T(P)$ and by \cref{lem:tw-facts}(c); as $K_{t,t}$ has degeneracy $t$, no cover graph contains $K_{w+1,w+1}$. If $k$ and $\delta$ are bounded, $w$ is bounded by (b). If $k$ is bounded and $K_{t,t}$ is excluded, then $K_{t',t'}$ with $t'=\max(t,2)$ is excluded and $\delta$ is bounded by \cref{lem:biclique}.
\end{proof}

\begin{proof}[Proof of \cref{cor:intro-mmr}]
Let the total cycle rank be at most $d$, so $\delta\le\max(2,d+1)$ by \cref{lem:rank-degeneracy}. Patterns without edges have toadwidth $0$ and $\tw(T(P))\le0$, so it suffices to consider the members with at least one edge. If the toadwidth is unbounded on them, $w$ is unbounded by \cref{thm:width}(a), and \cref{thm:classification}(ii) gives hardness. If it is bounded, $w$ is bounded by \cref{thm:width}(b), and \cref{thm:algorithm} applies.
\end{proof}

The condition on the cover graphs in \cref{thm:width}(e) cannot be omitted.

\begin{example}\label{ex:matching}
Let $H$ be a matching with edges $e_1,\dots,e_n,f_1,\dots,f_n$, let $\theta$ be a bijection and let $e_i<f_j$ for all $i,j$, with no other comparabilities. The mixed graph $\oad(P)$ has no undirected edges and has an arc from every $e_i$ to every $f_j$. It has a $3$-expression: introduce $e_1$ with label $1$ and add each further $e_i$ by a union with $\mathrm{intro}_2(e_i)$ followed by $\mathrm{relabel}_{2,1}$; build the $f_j$ with labels $3$ and $2$ in the same way; take the union of the two parts and apply $\text{a-join}_{1,3}$. Every union combines disjoint label sets. On the other hand $F=K_{n,n}$ is a subgraph of $T(P)$ of degeneracy $n$, so $\tw(T(P))\ge n$. By \cite[Theorem~1.12]{MMR26} and \cref{eqv:sr}, counting from this class is FPT in both semantics.
\end{example}

\section{Mixed orders and comparison factors}\label{mix:section}

A \emph{comparison rectangle} is a pair $B=(X_B,Y_B)$ of nonempty subsets of $R$ with $x<y$ for every $x\in X_B$, $y\in Y_B$. A \emph{cover system} $\mathfrak S=(\mathcal B,E_{\rm dir})$ consists of such rectangles and direct comparisons $(x,y)$ with $x<y$, together covering every cover relation. Its graph $J_{\mathfrak S}(P)$ retains $H$ and every class--endpoint incidence, contains the edges of $E_{\rm dir}$, and has one new vertex $z_B$ adjacent to $X_B\cup Y_B$ for each $B\in\mathcal B$. Thus $T(P)$ is the case with no rectangles and all covers direct.

\begin{lemma}[Comparison factors]\label{mix:factors}
For every cover system, $\cqw(P)\le\tw(J_{\mathfrak S}(P))$. Given a width-$w$ decomposition of this graph, either count is computable, after host reading and timestamp indexing, in
\[
 h^{|\mathcal B|}\operatorname{poly}(|P|+|\mathfrak S|)(n+q)^{w+1}
\]
arithmetic operations. As usual, edged patterns on event-empty hosts have count zero, and edgeless patterns have count $n^{|V(H)|}$.
\end{lemma}
\begin{proof}
List $X_B=(x_{B,1},\ldots,x_{B,r_B})$. For each choice $p_B\in[r_B]$, add a timestamp variable $z_B\in\Theta$ and constraints
\[
 \gamma(x_{B,p_B})=z_B,\quad
 \gamma(x_{B,j})<z_B\ (j<p_B),\quad
 \gamma(x_{B,j})\le z_B\ (j>p_B).
\]
Impose $z_B\le\gamma(y)$ for $y\in Y_B$ and all direct comparisons, making only these comparisons strict in strict semantics. Retain each host-edge factor on $\{u,v,\theta(uv)\}$. A valid timestamp map uniquely determines the maximum $z_B$ and its first maximizing index $p_B$; conversely the constraints imply all covers, hence the full order. Summing over $p$ counts each homomorphism once, even for overlapping rectangles. Every scope is a clique of $J_{\mathfrak S}(P)$, so \cref{thm:algorithm}'s elimination applies, retaining isolates or multiplying by $n^z$ once. There are at most $h^{|\mathcal B|}$ choices and polynomially many factors. Intermediate integers have $O((|V(H)|+h+|\mathcal B|)\log(n+q+2)+|\mathcal B|\log(h+1))$ bits; exact arithmetic adds polynomial logarithmic overhead, and timestamp bit lengths are charged in preparation.

For a connected isotone partition $\mathcal A$, each part is convex and cover-connected. Replace its cover spanning-tree edges $xy$ that are not direct by paths $xz_By$ through rectangles containing them. A rectangle cannot be used by distinct parts $A,A'$: their internal pairs $x<y$, $x'<y'$ give cross comparisons $x<y'$, $x'<y$, forcing equal part indices. These are therefore disjoint connected branch sets. Contract them, retain $H^\circ$, and delete surplus edges and vertices to obtain $Q_{\mathcal A}$ as a minor.
\end{proof}

\subsection{Repairing connected parts}

Write $K_s$ for the endpoints of all edges in class $s$. Call $s$ \emph{clique-covered} if $K_s$ is a clique of $H$; in particular a class carrying one edge is clique-covered. The \emph{quotient digraph} of a partition has an arc $A\to A'$ between distinct parts when $x<y$ for some $x\in A$, $y\in A'$. Clique-coveredness is sufficient for the following attachment, not a necessary repair hypothesis.

\begin{lemma}[Coarsening and clique attachment]\label{mix:repair}
Let $\mathcal A$ be any partition of $R$ and $\mathcal A^*$ a coarsening. Suppose that a set $I$ of parts of $\mathcal A$ consists of clique-covered singletons, each lying in a merged part, and that every part of $\mathcal A^*$ contains at most $t\ge1$ parts outside $I$. Then
\[
 \tw(Q_{\mathcal A})\le t\bigl(\tw(Q_{\mathcal A^*})+1\bigr)-1.
\]
If the parts of $\mathcal A$ are comparability-connected, their unions over the strong components of the quotient digraph form a connected isotone coarsening. Every singleton in a nontrivial strong component is interior in $R$.
\end{lemma}
\begin{proof}
In a width-$w^*$ decomposition of $Q_{\mathcal A^*}$ replace each part vertex $U$ by its at most $t$ constituents outside $I$. The resulting bags, of size at most $t(w^*+1)$, decompose $Q_{\mathcal A}-I$: every replacement has $U$'s occurrence subtree and every required incidence descends from one at $U$. Static vertices and edges remain. For $\{s\}\in I$ inside $U$, $K_s\cup\{U\}$ is a clique of the coarse quotient, so $|K_s|\le w^*$. Attach $K_s\cup\{\{s\}\}$ as a leaf at a bag containing the clique $K_s$. These independent removed vertices give valid attachments of size at most $w^*+1$.

Paths of quotient arcs join comparability-connected parts into connected unions. Strong-component contraction is acyclic, so a topological listing is isotone. A singleton in a nontrivial strong component has both an incoming and an outgoing arc, witnessing $a<s<c$.
\end{proof}

\subsection{The mixed structural theorem}

A \emph{cyclic component} of a graph is a connected component of the union of its edges lying on cycles. Let $d_b(F)$ be the sum of the cycle ranks of its cyclic components with more than $b$ vertices. Fix integers $b\ge1$ and $d,c\ge0$. A \emph{mixed structure of type $(b,d,c)$} partitions $R$ into unions of whole connected components
\[
 R=R_1\sqcup R_{\rm ord}\sqcup R_2\sqcup R_{\rm free}
\]
with the following properties. On $R_1$, $d_b(\Cov(R)[R_1])\le d$. Each nontrivial component of $R_{\rm ord}$ is an ordinal sum $P_1\oplus\cdots\oplus P_m$, $m\ge2$, of nonempty posets of size at most $b$. Each nontrivial component of $R_2$ either has its covers covered by at most $b$ comparison rectangles (a \emph{dense component}), or is a weak order $L_1<\cdots<L_m$, $m\ge2$, whose levels are antichains. Every interior class of $R_2$ is clique-covered. Finally, $R_{\rm free}$ consists of at most $c$ dense components, with no restriction on their class fibres. There is no fibre restriction on $R_1$ or $R_{\rm ord}$ either.

The associated system $\mathfrak S$ uses all covers of $R_1\cup R_{\rm ord}$ directly, the chosen rectangles on dense components, and $(L_i,L_{i+1})$ on weak orders. Singleton components require no comparison. A component satisfying several descriptions is assigned one of them.

\begin{theorem}[Mixed transfer]\label{mix:transfer}
Let $P$ have an edge and a mixed structure of type $(b,d,c)$. Put
\[
 a=2(2^d-1),\qquad t=\max(2b,3),\qquad \beta=\max(b+1,4).
\]
For $k\ge3$,
\begin{equation}\label{mix:threshold}
 \tw(J_{\mathfrak S}(P))+1\ge
 \beta\bigl[g\bigl(10(t(k+1)+a)+40\bigr)+1\bigr]+d+bc
 \quad\Longrightarrow\quad \cqw(P)\ge k.
\end{equation}
If $R_2=\emptyset$, one may take $\beta=b$ and $t=3$; if also $R_{\rm ord}=\emptyset$, one may take $t=1$. If $R_2$ has only dense components, $\beta=b+1$ suffices.
\end{theorem}
\begin{proof}
\emph{Groups and forest.}
On $R_1$ group each cyclic component of size at most $b$, leaving other classes singleton. Edges leaving a cyclic component are bridges: a nonbridge lies on a cycle and belongs to that same component. Consequently contracting these groups creates no surviving loops or parallel edges, every surviving cycle avoids nontrivial groups, and the contracted graph has cycle rank at most $d$. Choose a spanning forest, omitting at most $d$ edges; each omitted edge lies on a cycle and joins singleton groups.

On an ordinal component group the summands $P_i$ and join consecutive groups in a path; all other classes remain singleton groups. On a dense component of $R_2$, choose $a_B\in X_B$, $b_B\in Y_B$ for each rectangle and use the edges $a_By$ and $xb_B$. Every covered cover $xy$ has the walk $x,b_B,a_B,y$, so this skeleton is connected; take a spanning tree. All its edges meet the at most $2b$ chosen centres. On a weak order choose $c_i\in L_i$, use the spine $c_1\cdots c_m$, attach $x\in L_i\setminus\{c_i\}$ to $c_{i-1}$ for $i\ge2$, and attach $L_1\setminus\{c_1\}$ to $c_2$. On $R_{\rm free}$ use singleton groups and no edges. Singleton components are isolated in the distinguished forest. Together these choices give a forest $\widehat F$ on the groups $\mathcal G$. Let $\widehat T$ retain $H$, the incidences to groups, and $\widehat F$. The group map $\widehat\theta$ is onto. Disconnected ordinal summands are allowed because \cref{thm:forest-transfer} uses no order on $\mathcal G$.

\emph{Lifting bags.}
Expand each group in a decomposition of $\widehat T$ into its at most $b$ classes. Add one endpoint of each omitted $R_1$ edge to every bag, costing at most $d$. For each dense $R_2$ component, put all its thresholds in every bag meeting that component; these bags form a connected subtree because its distinguished tree is connected. For the weak-order rectangle $(L_i,L_{i+1})$, put its threshold in bags meeting $\{c_1,c_2\}$ if $i=1$, and $\{c_{i-1},c_i\}$ otherwise. These anchor sets are connected; every class in either level is an anchor or adjacent to one. This covers all threshold edges, also at $i=1$ and $m=2$. A spine vertex anchors at most three rectangles (the third can occur at $c_2$), contributing itself and at most three thresholds. Covers in an ordinal component lie within one summand or between consecutive summands, so the expanded path bags cover them. Finally add the at most $bc$ free-component thresholds globally. All vertex occurrence sets remain connected, and every edge of $J_{\mathfrak S}(P)$ is covered. Thus
\begin{equation}\label{mix:bag-bound}
 \tw(J_{\mathfrak S}(P))+1\le\beta\bigl(\tw(\widehat T)+1\bigr)+d+bc.
\end{equation}
The contributions per old bag vertex are at most $b$ on grouped components, $b+1$ on dense $R_2$, $4$ on weak orders, and $1$ otherwise. This proves also the stated specializations. The additive $d$ is outside $\beta$, since omitted edges join singleton groups.

\emph{Extraction and protection.}
Put $k'=t(k+1)-1+a$. Equations \eqref{mix:threshold} and \eqref{mix:bag-bound} give $\tw(\widehat T)\ge g(10k'+50)$, since $10k'+50=10(t(k+1)+a)+40$. Apply \cref{thm:forest-transfer} to obtain a partition of $\mathcal G$ into $\widehat F$-connected sets whose quotient has width at least $k'$.

The contracted $R_1$ graph has at most $2^d-1$ cycles by \cref{lem:cycle-count}. Each uses only singleton groups and has two edges with opposed Hasse orientations along a traversal. Protect such a pair on every cycle. Mark a protected forest edge itself; for a protected nonforest edge mark one edge of its forest path. Split partition trees at the marked edges. There are at most $a$ binary splits, so \cref{lem:split} leaves quotient width at least $t(k+1)-1$. The endpoints of every protected edge are now in different parts. Lift the group partition to a partition $\mathcal A$ of $R$; the quotient graph is unchanged.

The parts on $R_1$ admit an isotone listing. Otherwise, replacing quotient comparisons by saturated chains gives a directed cycle through distinct parts witnessed by crossing covers. Join successive crossing endpoints by simple cover paths within their disjoint, cover-connected parts. These paths and the covers form a simple undirected cover cycle; the only possible two-edge degeneracy contradicts antisymmetry. It is not inside a group, hence is one of the surviving protected cycles. Every cross-part edge on it points along the chosen traversal, but its protected opposed edges both cross parts, a contradiction.

\emph{Repair on dense and weak-order components.}
Take strong-component unions on $R_2$. On a dense component every nonsingleton part of $\mathcal A$ contains a centre, so there are at most $2b$ such parts. Singletons in nontrivial strong components are interior by \cref{mix:repair}, hence clique-covered.

For a weak order we show that a strong component contains at most two nonsingleton parts. Every nonsingleton tree part $A$ contains a spine interval $c_\alpha,\ldots,c_\omega$. Its other elements are leaves attached to that interval, so its level range $[\mu(A),M(A)]$ lies in $[\alpha,\omega+1]$, except that the part containing $c_2$ may contain level-one leaves. There is at most one exceptional part $E$ containing $c_2$, not $c_1$, and such a leaf. If the part $A_1$ of $c_1$ is nonsingleton, merge it with $E$ when $E$ exists; the spine edge connects them. Now enlarge every nonsingleton base part by all classes strictly between its least and greatest levels.

Every absorbed class $x$ was a singleton: its level $j$ satisfies $2\le j\le\omega$, the spine vertex $c_j$ is in the absorbing part, and $x$ is a leaf with parent $c_{j-1}$. That parent is in the part except possibly when $j=2$ in an unmerged exceptional part; then the part of $c_1$ is a singleton. A different nonsingleton tree part containing $x$ would have to contain its parent, impossible in either case. Consecutive base parts in spine order have
$M(A)\le\omega(A)+1\le\alpha(A')=\mu(A')$; an exceptional part is first. Their enlargements are therefore disjoint. They are connected because each absorbed class lies between two classes of its base part. Assign an enlarged part the key $\mu(A)+\tfrac12$, and a remaining singleton its level. A comparison from an enlarged part to a singleton forces the latter level to be at least $M(A)$; a reverse comparison forces it to be at most $\mu(A)$; comparisons between enlarged parts respect their separated ranges. These keys give an isotone listing. Each enlarged part contains at most two original nonsingleton parts, and every isotone coarsening must merge each strong component. This proves the required bound, including the exceptional case and two-level orders.

\emph{Ordinal repair and conclusion.}
On an ordinal component the group parts are consecutive index intervals. A union of at least two consecutive summands is comparability-connected; only a single-summand interval can fail. Sweep left to right, keeping a connected interval and merging a disconnected one with the next interval. If a disconnected interval is last, append it to the preceding emitted group. That group exists: with just one interval all $m\ge2$ summands are present, so it is connected. Previously emitted groups have one or two original intervals, hence the final group uses at most three, including when the last append follows a two-interval group. All output groups are connected and consecutive, and their listing is isotone.

Keep the $R_1$ parts and the singleton $R_{\rm free}$ parts. Combine their listings with the repaired components to form $\mathcal A^*$. Each new part contains at most $t$ old parts after excluding the clique-covered singletons in nontrivial $R_2$ strong components. The bag argument of \cref{mix:repair} applies even though old single-summand ordinal parts may be disconnected. Therefore
\[
 t(k+1)-1\le\tw(Q_{\mathcal A})
 \le t\bigl(\tw(Q_{\mathcal A^*})+1\bigr)-1,
\]
so $\cqw(P)\ge\tw(Q_{\mathcal A^*})\ge k$.
\end{proof}

\subsection{Classification and toadwidth}

\begin{proposition}[Comparison factors and toadwidth]\label{mix:toad}
For every cover system, with $\widehat w=\max(3,\tw(J_{\mathfrak S}(P)))$,
\[
 \tdw(P)\le3\cdot4^{\widehat w+1}(2\widehat w^2+5\widehat w+4).
\]
\end{proposition}
\begin{proof}
Add $\hat e$ adjacent to the clique $\{u,v,\theta(e)\}$ for each $e=uv$, using a four-vertex leaf bag, so the width is at most $\widehat w$. Direct comparisons give arcs $x\to y$, rectangles give $x\to z_B\to y$, and $\hat e,\theta(e)$ are joined both ways. Each walk between successive classes is stationary or increasing, while every cover is realized; hence $\hat e$ reaches $\hat f$ exactly when $\theta(e)\le\theta(f)$.

In a nice decomposition use the forgotten-event sets of \cref{lem:td-cut}. Its proof applies with thresholds as additional bag vertices: walks between an inside and an outside event cross the bag, so the two temporal outside relations are determined by two bag subsets, at most $4^{\widehat w+1}$ choices. A shared static endpoint lies in the bag or belongs to an outside event vertex in the bag, giving at most $2(\widehat w+1)$ shared endpoints and $2\widehat w^2+5\widehat w+4$ event subsets. The three-palette construction of \cref{lem:td-to-expression} uses only these outside types and proves the bound.
\end{proof}

\begin{corollary}[Mixed classification]\label{mix:classification}
Fix $b,d,c$. On a recursively enumerable class of patterns admitting mixed structures of this type, both counts are FPT if $\cqw$ is bounded, and $\#\mathrm W[1]$-hard under parameterized counting Turing reductions otherwise, already on simple hosts with full original class members as oracle patterns. Bounded $\cqw$ is equivalent to bounded minimum factor-graph treewidth over all cover systems and implies bounded toadwidth unconditionally. If $R_2=R_{\rm free}=\emptyset$, bounded $\cqw$, bounded $\tw(T(P))$ and bounded toadwidth are equivalent without a complexity assumption.
\end{corollary}
\begin{proof}
The contrapositive of \cref{mix:transfer} gives a uniform factor-graph bound from a uniform bound on $\cqw$. Given a pattern, all genuine rectangles and direct comparisons, their finite cover systems, and optimal decompositions can be enumerated in computable pattern-only time; duplicate rectangles are unnecessary. Choose a minimum-width system and apply \cref{mix:factors}. No structure or class recognizer is required. The converse factor-width implication is also \cref{mix:factors}. The hardness alternative is \cref{thm:criterion}, with its r.e. witness and original-pattern reduction; it is not inferred from structural width alone. \Cref{mix:toad} gives the toadwidth implication.

For the last assertion $J_{\mathfrak S}(P)=T(P)$. We verify the reverse width implication by bounding cover degeneracy. In an ordinal component each class has at most $b-1$ neighbours in its summand and $b$ in each adjacent summand, hence degree at most $3b-1$. On $R_1$, take a nonempty subgraph of minimum degree at least two and a leaf block $B$ of one component. It is cyclic: a leaf bridge would have an endpoint of degree one. Except possibly for one cut vertex, its vertices have all their neighbours inside $B$. It lies in an original cyclic component $K$. If $|K|\le b$, a non-cut vertex has degree at most $b-1$. Otherwise $B$ has cycle rank $r\le d$ and $n_B\ge3$ vertices. If there is a cut vertex, its internal degree is at least two, so the other vertices have average degree at most
\[
 \frac{2(n_B-1+r)-2}{n_B-1}
 =2+\frac{2(r-1)}{n_B-1}\le r+1\le d+1.
\]
If there is no cut vertex, choose any vertex to exclude from this same estimate. Subgraphs of minimum degree at most one cause no difficulty. Thus the whole cover graph has degeneracy at most $\max(2,d+1,3b-1)$. \Cref{thm:width}(b) gives bounded incidence width from bounded toadwidth, completing all implications.
\end{proof}

Alternatively, bounded factor width gives weak FPT by \cref{mix:toad} and \cite[Theorem~1.12]{MMR26}, then strict FPT by \cref{eqv:sr}. On the full mixed class, both the FPT-if-and-only-if formulation and the reverse implication from bounded toadwidth to bounded $\cqw$ require $\mathrm{FPT}\ne\#\mathrm W[1]$; the last clause of \cref{mix:classification} is unconditional. The theorem includes bounded total cycle rank ($b=1$, $R_2=R_{\rm ord}=R_{\rm free}=\emptyset$), bounded-size cyclic components with bounded residual total rank, unrestricted dense height-two components, and bounded-size ordinal summands with arbitrary fibres. General cover posets and unrestricted wide three-level components remain open.

\section{Spindle patterns and double stars}\label{sp:section}

A \emph{spindle} is the poset $\{a\}\sqcup S\sqcup\{c\}$, where $S\ne\emptyset$ is an antichain and $a<s<c$ for every $s\in S$. A \emph{spindle pattern} has only spindles and singletons as its connected order components. Equality fibres remain arbitrary. We prove a classification when $T(P)$ excludes a fixed clique minor.

A \emph{double-star instance} is a finite simple graph $G$ with pairwise disjoint specified sets $C_j=\{a_j,c_j\}\sqcup S_j$ inducing exactly $K_{2,|S_j|}$, with poles $a_j,c_j$ and nonempty hub set $S_j$. A \emph{resolution} independently contracts each whole $C_j$, or retains at most one of $a_js,c_js$ for each $s\in S_j$ (possibly neither). All nongadget edges remain; contractions are followed by deleting loops and duplicate edges. Write $r(G)$ for the maximum treewidth over \emph{all mixed resolutions}. The spindles of $P$ are double-star gadgets in $T(P)$; write $W_{\rm sp}(P)=r(T(P))$. These operations do not change the patterns queried by counting reductions.

\subsection{Resolution width and connected quotients}
Choose the excluded-wall function $g$ in \cref{thm:wall} to be positive, integer-valued, computable and nondecreasing.

\begin{proposition}[Resolution transfer]\label{sp:resolution}
For an edged spindle pattern,
\[
 \cqw(P)\le W_{\rm sp}(P)\le\tw(T(P)),\qquad
 W_{\rm sp}(P)\ge g(10k+50)\Longrightarrow\cqw(P)\ge k\quad(k\ge2).
\]
Consequently $W_{\rm sp}(P)+1\le g(10\cqw(P)+60)$.
\end{proposition}
\begin{proof}
In a connected isotone partition, a part containing both poles of a spindle contains every hub: its part index lies between the equal indices of the poles. Otherwise its parts are $\{a\}\cup S_a$, $\{c\}\cup S_c$ and singleton remaining hubs, where $S_a,S_c$ are disjoint. Contract the spindle in the first case; in the second retain precisely the arms inside its pole parts. Contracting those retained stars, removing other cover edges and deleting static isolates gives its static quotient as a minor of the resolution. Every resolution is a minor of $T(P)$, proving the first inequalities.

Conversely, in a resolution the group classes of contracted spindles are isolated in the distinguished comparison graph; every uncontracted component is two stars and isolated hubs. This distinguished graph is a forest. Every partition into sets connected in it lifts to a connected isotone partition of the original order: in each uncontracted spindle list its $a$-part, singleton hubs and $c$-part, and lift a contracted group to the whole spindle. Concatenate the lists for different order components. The static quotient is unchanged. Apply the order-free \cref{thm:forest-transfer} to a resolution of width at least $g(10k+50)$, with its grouped onto map $\theta$ and this forest. Its hypotheses place no restriction on fibre sizes or static incidences. The lifted quotient proves the implication. Since an edged pattern has $\cqw(P)\ge2$, use $k=\cqw(P)+1$ and integrality for the final assertion.
\end{proof}

\begin{proposition}[Double-star encoding]\label{sp:encoding}
A universal bound $\tw(G)\le\varphi(r(G))$ on double-star instances exists if and only if $\tw(T(P))$ is bounded by a function of $\cqw(P)$ on spindle patterns.
\end{proposition}
\begin{proof}
The empty graph is immediate. Replace bounding functions by their nondecreasing envelopes. One direction follows from \cref{sp:resolution}. For the other, make a class $x$ for each vertex of $G$, order each gadget as a spindle, and leave other classes incomparable. Replace every nongadget edge $xy$ by a private static path $u m v$, with $um$ in class $x$ and $mv$ in class $y$. Give every still empty class a private isolated edge. Then $H$ is simple and $\theta$ onto. In $T(P)$ the edge $xy$ becomes $x m y$, with triangles $xmu$ and $ymv$; an otherwise empty class has a triangle attached at that class. Hence $G$ is a minor of $T(P)$.

The construction commutes with each resolution, and $r(T(P))\le\max(2,r(G))$. Indeed, no nongadget edge has both ends in one gadget, so its two class ends remain distinct. In a decomposition of the corresponding resolution of $G$, attach $\{x,y,m\}$ at a bag containing $xy$, then bags $\{x,m,u\}$ and $\{y,m,v\}$; parallel original connections use separate copies of these bags. Empty-class triangles attach at a bag containing that class. Removing redundant edges leaves a decomposition of the resolved $T(P)$ of width at most the displayed maximum. Now $\cqw(P)\le r(T(P))$ by \cref{sp:resolution}, so the assumed spindle bound also bounds $\tw(G)$ in terms of $r(G)$. This is a structural encoding, with no class-closure assumption for counting.
\end{proof}

\subsection{Windows and thread lifting}
For odd $h\ge3$, write $\overline W_h$ for the elementary wall on $[2h]\times[h]$ with all horizontal edges and vertical edges $(x,y)(x,y+1)$ exactly when $x+y$ is even, deleting the degree-one corners $(2h,1),(1,h)$. This is the coordinate-swapped convention of \cref{sec:structure}. Its bricks are the cycles
\[
 B(x,y)=((x,y),(x+1,y),(x+2,y),(x+2,y+1),(x+1,y+1),(x,y+1)),\quad x+y\equiv0\pmod2.
\]
A vertex belongs to at most three bricks, by the six candidate indices and parity. Thus a brick shares a vertex with at most twelve other bricks. Subdivisions retain their original elementary vertices, called \emph{coarse vertices}, and their edge-threads.

We need an analytic certificate valid in every plane embedding. In $\overline W_5$ the sixteen bounded faces are $B(x,y)$ for $y=1,3$, $x=1,3,5,7$, and for $y=2,4$, $x=2,4,6,8$. The perimeter $D$ is a simple cycle and contains every degree-two vertex. Here are all nonempty brick--perimeter intersections, each the single perimeter path with the listed endpoints and length:
\[
\begin{array}{c|c|c@{\qquad}c|c|c}
B&\text{endpoints}&\text{length}&B&\text{endpoints}&\text{length}\\\hline
(1,1)&(2,2),(3,1)&4&(8,4)&(9,4),(8,5)&4\\
(3,1)&(3,1),(5,1)&2&(6,4)&(8,5),(6,5)&2\\
(5,1)&(5,1),(7,1)&2&(4,4)&(6,5),(4,5)&2\\
(7,1)&(7,1),(9,2)&3&(2,4)&(4,5),(2,4)&3\\
(8,2)&(9,2),(9,3)&3&(1,3)&(2,4),(2,3)&3\\
(7,3)&(9,3),(9,4)&1&(2,2)&(2,3),(2,2)&1
\end{array}
\]
Trace the bottom row, right zigzag, top row and left zigzag to obtain the table; its lengths sum to $30$. Suppressing the degree-two vertices makes the perimeter a $12$-cycle and each listed path one edge. Two bounded faces meet in at most one edge: intersecting brick indices differ by two in the same row interval and by one in adjacent row intervals; nonadjacent intervals are disjoint. All facial boundaries remain simple cycles of length at least three. No new edge duplicates an old edge: coordinate distance excludes this except for the two length-three side paths with vertically adjacent endpoints, whose possible shortcut is absent by parity. The suppressed graph is therefore simple, cubic and polyhedrally embedded, hence $3$-connected \cite[Proposition~1.1]{MV06}. Whitney's theorem makes its facial cycles independent of the plane embedding \cite[Theorem~1.2]{Bri21}.

The three bricks at $o_0=(5,3)$ are $B(3,3),\allowbreak B(5,3),\allowbreak B(4,2)$, and those at $o_1=(6,3)$ are $B(5,3),\allowbreak B(4,2),\allowbreak B(6,2)$; all avoid $D$. Call $(x,y)$ \emph{safe} when
\begin{equation}\label{sp:safe}
 7\le x\le2h-6,\qquad4\le y\le h-3.
\end{equation}
If $x+y$ has parity $i$, translating $\overline W_5$ by $(x,y)-o_i$ preserves parity and fits inside $[2,2h-1]\times[2,h-1]$. Its bricks at $(x,y)$ are the ambient bricks there. A point of a subdivided wall has its own coarse vertex as \emph{anchor}, or, if internal to a thread, either coarse end of that thread.

\begin{lemma}[Window attachment]\label{sp:window}
Let $S$ be a subdivision of $\overline W_h$ in a plane graph. Suppose $v\in V(S)$ has a safe anchor $b$. If a path from $v$ to $y\in V(S)$ has no internal vertex in $S$, then $y$ lies on a brick containing $v$ and $b$ (containing the coarse edge of $v$ when $v$ is internal to a thread). The same holds for an edge of $S$.
\end{lemma}
\begin{proof}
Take the translated subdivided five-wall window at $b$. By the certificate and Whitney's theorem, the faces through $v$ are its brick faces through $v$, all with boundaries disjoint from its perimeter. A path having no wall edge has its interior in one such face. If $y$ is in the window it lies on this brick boundary. Otherwise take the individual component of $S$ minus the window that contains $y$. Its drawing together with its attachment edges lies in that same face. Every attachment is a coarse perimeter vertex: interior thread vertices use both neighbours within their thread, and a degree-three window vertex uses all its ambient wall edges. Attachments would therefore lie both on the perimeter and on the disjoint brick boundary, an impossibility since wall connectivity gives at least one attachment. A wall edge is covered by an incident brick. No connectedness assertion about the whole complement of the window is used.
\end{proof}

\begin{lemma}[Thread lifting]\label{sp:threads}
Let $S$ subdivide a graph $W_0$ without isolated vertices. If $\pi:V(S)\to V(J)$ maps each edge to an edge or a point and every fibre meets at most $s$ threads, then
\[
 \tw(W_0)+1\le2s(\tw(J)+1).
\]
\end{lemma}
\begin{proof}
In a decomposition of $J$, replace each bag vertex by the two coarse ends of every thread meeting its fibre. Each edge of $W_0$ is covered. Bags meeting the image of any fixed thread form a subtree, since its image is connected. For a coarse vertex $u$, these subtrees for all incident threads meet the bags containing $\pi(u)$; their union is exactly the occurrence set of $u$ in the new bags. Thus running intersection holds and each bag grows by a factor at most $2s$.
\end{proof}

\subsection{The regular flat-wall interface}
We use the terminology and original plane \emph{bipartite leveling} of Sau--Stamoulis--Thilikos (SST) \cite[Sections~2.2--2.3 and~3.4]{SST24}. In a regular flatness pair $(W,\mathfrak R)$ in $G_0$, the compass is $G_0[Y]$ for a separation $(X,Y)$, with $V(W)\subseteq Y$ and $X\cap Y$ on the wall perimeter. Its rendition splits the compass edges into flaps; different flaps meet only at ground vertices. The leveling $L=W_{\mathfrak R}$ has the ground vertices and one vertex $v_F$ for each flap, with edges $xv_F$ for ground vertices $x$ in its base. SST embeds $L$ in a disk. We use no edges between base vertices.

\begin{lemma}[Leveling and original threads]\label{sp:leveling}
In a regular flatness pair, let $\psi$ fix ground vertices and send each other compass vertex to its unique flap vertex. Each compass edge maps to a walk of length at most two in $L$. There is a wall representation $R_W\subseteq L$ such that:
\begin{enumerate}[label=\textup{(\roman*)},nosep]
\item $\psi(u)\in V(R_W)$ for every $u\in V(W)$;
\item every original thread with degree-three coarse ends through $u$ has its represented thread through $\psi(u)$;
\item original degree-three vertices have distinct represented branch vertices.
\end{enumerate}
In particular, for a subwall whose coarse vertices all have degree three in the outer wall, its represented threads form a subdivision of the same elementary subwall. If $u$ lies on one of its original $xy$-threads, $\psi(u)$ lies on the represented $xy$-thread, possibly at its end $x$ or $y$.
\end{lemma}
\begin{proof}
An edge lies in one flap. Its image is a point if both ends are nonground, an edge if exactly one is ground, and the two-edge walk $xv_Fy$ if both are ground.

For the thread assertions we use the \emph{construction in the proof} of \cite[Lemma~16, pp.~23--24 of the arXiv version]{SST24}, rather than only its abstract subdivision statement. It retains all wall ground vertices, inserts the flap vertex of each short ground--ground wall edge, and selects the flap vertex of every nontrivial flap containing a wall edge. In such a flap the construction replaces a single wall path by a path through $v_F$, or replaces three arms at its unique nonground degree-three wall vertex by a star centred at $v_F$. The path has no internal ground vertex. These replacements give the subdivision isomorphism for $W$ with its short edges subdivided once that SST proves.

Every nonground wall vertex has its incident wall edges in its unique flap, so that flap is selected. This proves (i). A point in a path flap lies on the represented thread; a point on a star arm maps to the star centre, an end of its represented thread. Ground vertices stay fixed, proving (ii). The construction pairs the branch vertices bijectively, proving (iii). In the subwall under consideration, no coarse vertex is suppressed or identified with another. A star centre met by an original $xy$-thread must represent $x$ or $y$, since that thread has no internal original degree-three vertex. Restricting the represented outer threads therefore proves the last assertions, including the stated anchors.
\end{proof}

\begin{lemma}[The $459$-thread bound]\label{sp:459}
Let $(W,\mathfrak R)$ be a regular flatness pair in $G_0$, of odd height $h=m+20$, $m\ge3$. Inside its elementary wall take
\[
 \overline W_1=\overline W_{m+12}+(4,4),\qquad
 \overline W^{\circ}=\overline W_m+(12,6)
 \quad\text{in the coordinates of }\overline W_1,
\]
and let $W^{\circ}$ use their full original threads. If $U\subseteq V(G_0)$ satisfies $|U|\le2$ or $G_0[U]$ has diameter at most two, then $U\cap V(W^{\circ})$ meets at most $459$ threads of $W^{\circ}$.
\end{lemma}
\begin{proof}
The translations have even coordinate sums, so preserve parity. Every coarse vertex of $\overline W_1$ is an interior degree-three vertex of the outer wall; by \cref{sp:leveling} its represented threads form a subdivision $R_1$ of precisely $\overline W_1$. Put $h_1=m+12$. Coordinates of the innermost wall lie in
\[
 [13,2h_1-12]\times[7,h_1-6].
\]
For $|U|\le2$ there are at most six threads. Otherwise fix $x\in U\cap W^{\circ}$; if the intersection is empty there is nothing to prove. For any $y$ in the intersection, a path of length at most two in $G_0[U]$ lies wholly in the compass: both ends are in $Y\setminus X$, and its middle vertex cannot lie in $X\setminus Y$, by separation. Its image is a walk of length at most four in the original bipartite leveling. Both images lie on $R_1$. The last assertion of \cref{sp:leveling} lets us choose an initial anchor of $\psi(x)$ within $\overline W^{\circ}$, even when $x$ is internal to an original thread.

If the images coincide, the initial anchor already anchors every original thread through $y$, so no transition is needed. Otherwise take a shortest leveling path of length at most four between the images and split it at its visits to $R_1$. There are at most four transitions, each an $R_1$-edge or a path internally disjoint from $R_1$. By \cref{sp:window}, choose the next anchor in a brick through the previous one; each transition changes its coordinates by at most $(2,1)$. Before the fourth transition the drift is at most $(6,3)$, so every application starts in the safe range \eqref{sp:safe}. Every final anchor therefore lies in the $17$ by $9$ integer box centred at the initial anchor. If $\psi(y)$ is internal to a represented thread, choose an end of that same thread in its last brick; if it is a branch vertex, use that vertex. By \cref{sp:leveling}, all original threads through $y$ are incident with this anchor. There are at most three per coarse vertex, giving $3\cdot17\cdot9=459$. This counts original threads, with no restriction on subdivision lengths, flap sizes or $|U|$.
\end{proof}

\subsection{Excluded clique minors}
SST's trichotomy \cite[Theorem~8, p.~16 of the arXiv version]{SST24} supplies, for a graph $G$, an odd $h\ge3$ and $t\ge1$, either a $K_t$ minor, a decomposition of $G$ of width at most $c_th$, or a set $A$ of at most $O(t^{24})$ vertices and a \emph{regular} flatness pair of height $h$ in $G-A$. We take its computable $c_t=2^{O(t^2\log t)}$ at least one and nondecreasing. The additional compass decomposition in that theorem is not needed.

\begin{theorem}[Excluded-minor double-star transfer]\label{sp:minor-transfer}
Every $K_t$-minor-free double-star instance satisfies
\begin{equation}\label{sp:K}
 \tw(G)\le c_t\bigl[918(r(G)+1)+22\bigr].
\end{equation}
\end{theorem}
\begin{proof}
The empty graph is immediate. Put $w=r(G)\ge0$, let $m$ be the least odd integer greater than $918(w+1)$, and set $h=m+20\le918(w+1)+22$. Apply the trichotomy. The minor outcome is excluded and the decomposition outcome proves the bound. Suppose it instead gives $(W,\mathfrak R)$ in $G_0=G-A$.

Cut all arms of every gadget whose two poles are in $A$, and contract every other gadget. This is a resolution $J$, so $\tw(J)\le w$. Map the vertices of the innermost wall $W^{\circ}$ of \cref{sp:459} to their images in $J$. A wall edge that is a gadget arm cannot belong to a cut gadget, since the wall avoids $A$; it is contracted. Every nongadget edge survives, possibly as an edge with the same image as another. Thus wall edges map to edges or points.

A noncontraction fibre is a singleton, meeting at most three threads. A contraction fibre lies in $U=C_j\setminus A$, with at least one surviving pole. If no hub survives, $|U|\le2$. Otherwise the induced graph is a star or $K_{2,s}$, of diameter at most two. By \cref{sp:459} every fibre meets at most $459$ original inner threads. This use of $U$ does not require $U\subseteq Y$: the compass-separation argument places its short paths in $Y$ when their ends are on the inner wall. Thread lifting yields
\[
 \tw(\overline W_m)+1\le918(\tw(J)+1)\le918(w+1).
\]
Contract the horizontal pairs $(2i-1,y),(2i,y)$ of $\overline W_m$, using a singleton at either removed corner. Each consecutive pair of rows is joined in each such column by its surviving parity edge; horizontal adjacency is retained. This gives an $m$ by $m$ grid minor. Its row--column crosses form a bramble of order $m$: fewer than $m$ vertices miss a row and a column. Their connected pairwise touching occurrence subtrees in any decomposition have a common bag, which must meet all crosses and has size at least $m$. Hence $\tw(\overline W_m)+1\ge m>918(w+1)$, a contradiction. The flat-pair outcome is impossible. The low-width outcome decomposes the original $G$, so no additive $|A|$ term is required.
\end{proof}

\begin{corollary}[Spindle classification]\label{sp:classification}
Fix $t$. For every edged spindle pattern with $K_t$-minor-free $T(P)$,
\[
 \tw(T(P))\le c_t\bigl[918g(10\cqw(P)+60)+22\bigr].
\]
On classes of these patterns, bounded connected quotient width, bounded incidence treewidth and bounded toadwidth are equivalent. For every recursively enumerable such class $\mathcal C$, both weak and strict counting are FPT in the bounded case, on legal temporal multigraph hosts. In the unbounded case they are $\#\mathrm W[1]$-hard already on simple hosts under parameterized counting Turing reductions querying only full original members of $\mathcal C$.
\end{corollary}
\begin{proof}
Apply \cref{sp:minor-transfer} to $T(P)$ and use the strict integer bound of \cref{sp:resolution}. The reverse width implication follows from its first inequality. The cover graph is a disjoint union of $K_{2,s}$ and isolated vertices, hence has degeneracy at most two; \cref{thm:width} gives both toadwidth implications unconditionally here.

For bounded width apply \cref{thm:algorithm}, finding a decomposition by a pattern-only computation. The vertex-plus-individual-edge-map model, arbitrary equality fibres and distinct timestamps on parallel host events are unchanged. Charge reading, timestamp indexing and the bit cost of exact arithmetic as in that theorem. Edgeless patterns count $n^{|V(H)|}$, with $0^0=1$, and edged patterns on event-empty hosts count zero.

For unbounded width the equivalences give unbounded $\cqw$ on the original r.e. class, so \cref{thm:criterion} applies. Its witness enumeration selects original patterns and their finite connected isotone partitions; unboundedness makes the searches terminate. Its class-wide static-width split and ownership construction supply simple hosts without changing the oracle patterns or imposing closure. The full-pattern isolate normalization uses each actual host size before interpolation, as in that proof. Our structural resolutions are not oracle patterns. The separation $\mathrm{FPT}\ne\#\mathrm W[1]$ is needed only to say ``FPT if and only if bounded width.''
\end{proof}

\begin{remark}[Bounded planarity deletion]\label{sp:planarity}
If $G-Z$ is planar, the resolution $\rho$ cutting all arms when both poles are in $Z$ and contracting all other gadgets satisfies the sharper explicit bound
\[
 \tw(G)\le |Z|+16848\bigl(\tw(G_\rho)+1\bigr)+115.
\]
For the empty graph the bound is immediate; otherwise here is the planar specialization. In a subdivided $h$-wall take the inner $m$-wall translated by $(8,4)$, where $h=m+8$. Every brick meeting an inner coarse vertex has all vertices safe. A diameter-two set meets at most $702$ inner threads: fix one intersection point. By \cref{sp:window}, a path of length at most two either reaches its other end in one of at most three incident bricks, or visits a wall point and then a brick sharing a vertex with one of them. There are at most $3\cdot13=39$ such bricks, at most $6\cdot39$ coarse vertices and at most $3\cdot6\cdot39=702$ incident threads. The case of at most two vertices gives at most six. The fibre argument above, now in $G-Z$, and \cref{sp:threads} exclude a subdivided $h$-wall when $m$ is the least odd integer greater than $1404(\tw(G_\rho)+1)$.

A minor model of a subcubic graph yields a subdivision: in each branch set prune to the tree linking its at most three attachments and use their common branch point (or a point on the two-attachment path). Thus $G-Z$ has no $\overline W_h$ minor, and no $2h$ by $2h$ grid minor. The planar grid theorem \cite[Theorem~(6.2)]{RST94} gives $\tw(G-Z)\le12h-5\le16848(\tw(G_\rho)+1)+115$. Add $Z$ to every bag. The bounded-planarity-deletion classification also follows from \cref{sp:classification}: a graph made planar by $k$ deletions excludes $K_{k+5}$, since at least five branch sets of such a model would avoid the deletion set.
\end{remark}

\subsection{Scope and the need for mixed resolutions}
Two examples clarify the theorem without asserting new hardness families.

For any finite simple nonempty graph $F$, form a central gadget $C_0=\{a_0,c_0\}\sqcup\{s_v:v\in V(F)\}$ and, for each edge $e=uv$, a one-hub gadget $C_e=\{a_e,c_e,t_e\}$. Add the nongadget edges $s_va_e,c_es_u$ and no others. In this instance $G(F)$, every deletion-only resolution is a forest: the central gadget becomes two stars and isolated hubs, and the pieces of each cut $C_e$ attach as pendant paths separately at $s_v,s_u$. The all-contracted resolution is a star. But the paths $s_va_et_ec_es_u$ subdivide $F$, and deleting all central arms while contracting all $C_e$ leaves the subdivision $s_vq_es_u$. If $F$ is planar, $G(F)-\{a_0,c_0\}$ is planar. This shows both why all mixed resolutions are needed and why contracting a gadget with both poles in the deleted set would invalidate the bounded-fibre argument. It does not refute the double-star problem: the displayed mixed resolution retains the large width of $F$.

For a scope witness let $Q'_0$ be $K_{3,3}$ with a distinct singleton antichain class on each of its nine edges. Its incidence graph retains the static $K_{3,3}$ and adds a triangle vertex on each edge. Bags $\{b_1,b_2,b_3,a_i\}$, with attached edge-triangle bags, give width three; hence it is $K_5$-minor-free and nonplanar. For $n\ge3$, let $\mathcal W_n$ have $n$ spindles $\{a_j\}\sqcup\{s_{j,1},\ldots,s_{j,n}\}\sqcup\{c_j\}$. Every hub carries two disjoint private static edges. Take private paths $\Pi_j$ of $2n$ edges, $1\le j\le n+1$: for $2\le j\le n$ their classes alternate between $c_{j-1},a_j$, while $\Pi_1$ uses only $a_1$ and $\Pi_{n+1}$ only $c_n$. The incidence graph is planar: each spindle is a planar $K_{2,n}$ with hub triangles, and each connector is a path with its two pole fans on opposite sides; consecutive pieces meet only at a pole. Bags $\{a_j,c_j,s_{j,i}\}$ and hub-triangle bags have width two; connector bags consisting of its two pole classes and two consecutive path vertices have width three. Gluing at the shared poles proves $\tw(T(\mathcal W_n))\le3$.

Join $\mathcal W_n$ and $n$ copies of $Q'_0$ in a chain by fresh static bridge edges in new singleton classes. Their incidence triangles are one-vertex sums, so the joined graph still has width at most three and excludes $K_5$. Its planarity-deletion number is at least $n$, since the $n$ vertex-disjoint static $K_{3,3}$ copies each need a deletion. The spindle chain is outside every fixed mixed type of \cref{mix:transfer}: its cyclic components have unbounded size and total residual rank, its antichain middle levels cannot be split into bounded-size ordinal summands, and there are unboundedly many components with non-clique-covered interior hubs. These are scope witnesses for the hypotheses, all of bounded width; no unbounded-width or hardness conclusion is inferred from them.

\section{Stars, fences and open questions}\label{sec:examples}

\subsection{Stars}

The lower-set dynamic programme below needs no width hypothesis.

\begin{lemma}\label{lem:star-count}
Let $P=(H,R,\theta)$ be a pattern such that $H^\circ$ is a star $K_{1,N}$ with $N\ge1$, and let $\Gamma$ be a temporal host with $n$ vertices and $M$ edges. Then $\hw(P,\Gamma)$ and $\hs(P,\Gamma)$ can be computed with $O\bigl((3^h+N)M+n+\abs{V(H)}\bigr)$ arithmetic operations on integers with $O\bigl(\abs{V(H)}\log(n+M+1)\bigr)$ bits, after sorting the edges at each vertex of $\Gamma$ by timestamp and a preprocessing of $P$ that does not depend on $\Gamma$. Consequently, $\TempHom_{\mathrm w}(\mathcal C)$ and $\TempHom_{\mathrm s}(\mathcal C)$ are FPT for every class $\mathcal C$ of patterns whose graphs are stars together with isolated vertices.
\end{lemma}

\begin{proof}
Remove the $z$ isolates and finally multiply by $n^z$ by \eqref{eq:isolates}. Fix a centre $c$ (either endpoint if $N=1$), put $a_x=|\theta^{-1}(x)|$, and let $d_y(t)$ count the individual host events at $y$ of timestamp $t$.
For fixed centre image $y$ and timestamp map $\gamma$, edges in class $x$ independently choose among $d_y(\gamma(x))$ events. Looplessness uniquely determines the leaf images. Thus, on arbitrary legal multigraph hosts,
\[
\hsem(P^\circ,\Gamma)=\sum_{y\in V(\Gamma)}\sum_\gamma
                  \prod_{x\in R}d_y(\gamma(x))^{a_x},
\]
where $\gamma$ is weakly or strictly isotone as appropriate.

For fixed $y$, only its incident timestamps $t_1<\cdots<t_L$ contribute. Weakly isotone maps correspond bijectively to lower-set chains
$\emptyset=I_0\subseteq\cdots\subseteq I_L=R$, assigning $I_i\setminus I_{i-1}$ to $t_i$. Strictness says exactly that each difference is an antichain. Set $\mathrm{DP}_0(I)=\ind{I=\emptyset}$ and
\[
 \mathrm{DP}_i(J)=\sum_{I\subseteq J}\mathrm{DP}_{i-1}(I)
                  d_y(t_i)^{a(J\setminus I)},\qquad
 a(S)=\sum_{x\in S}a_x,
\]
where $I,J$ are lower sets and $J\setminus I$ must be an antichain in strict semantics. Then $\mathrm{DP}_L(R)$ is the inner sum. The at most $3^h$ pairs, their admissibility and exponents are prepared from $P$. Computing powers through $N$ costs $O(N)$ per $(y,t_i)$. Since $\sum_yL_y\le2M$ and isolated host vertices contribute zero, the operation bound follows, including vertex reading and the final isolate factor. Values are at most $n^{|V(H)|}\max(1,M)^N$, giving the bit bound. Edgeless patterns are immediate, so the class is FPT.
\end{proof}

For $\ell\ge2$ let $\mathrm{Gr}_\ell$ be the $\ell\times \ell$ grid, and colour its vertices black and white so that $(i,j)$ is black when $i+j$ is even. Let $R_\ell$ be the poset on $[\ell]^2$ in which $a<b$ if $a$ is black, $b$ is white and $ab\in E(\mathrm{Gr}_\ell)$. Since no element is both below and above another element, $R_\ell$ is a poset of height two, every relation is a cover, and $\Cov(R_\ell)=\mathrm{Gr}_\ell$. Let $P_\ell=(K_{1,\ell^2},R_\ell,\theta_\ell)$, where $\theta_\ell$ is a bijection from the edges of the star onto $[\ell]^2$.

\begin{proposition}\label{prop:grid-stars}
For every $\ell\ge2$:
\begin{enumerate}[label=\textup{(\alph*)}]
\item $\cqw(P_\ell)=2$;
\item $\tw(T(P_\ell))\ge \ell$, and the total cycle rank of $P_\ell$ is $(\ell-1)^2$;
\item $\tdw(P_\ell)\ge \ell/48$.
\end{enumerate}
\end{proposition}

\begin{proof}
(a) There is one static star block meeting every partition part. Thus $F'_C$ is a star for every connected isotone $C$, and \cref{lem:star-quotient} gives width two.

(b) The cover graph is $\mathrm{Gr}_\ell\subseteq T(P_\ell)$, of treewidth at least $\ell$. Its cycle rank is $2\ell(\ell-1)-\ell^2+1=(\ell-1)^2$.

(c) Let $k=\tdw(P_\ell)$ and use its expression tree $\mathfrak A$. Descend while a child has at least $\ell^2/3$ leaves. The resulting node is not a leaf and has between $\ell^2/3$ and $2\ell^2/3$ leaves. Its class set $S$ and complement $\bar S$ each have at least $\ell^2/3$ vertices. At least $\ell/3$ grid edges cross this cut: either that many rows are mixed, or the size bounds force a row wholly in each side, and then every column has a crossing edge.

Let $\mathsf M$ be the $S\times\bar S$ adjacency matrix over $\QQ$. The grid edges are precisely comparable class pairs. Hence \cref{lem:cut} gives at most $k$ distinct rows and $\rk\mathsf M\le k$. A row basis is supported on at most $4\rk\mathsf M$ columns; all rows are supported there, and each column has at most four nonzero entries. Thus the number of crossing edges is at most $16\rk\mathsf M\le16k$, proving $k\ge\ell/48$.
\end{proof}

The class $\{P_\ell:\ell\ge2\}$ is explicit and recursively enumerable, has bijective $\theta_\ell$ and height-two orders, and is FPT in both semantics by \cref{lem:star-count}. Its cover graphs have degeneracy two (choose a lexicographically largest vertex in any subgraph), so bounded cover degeneracy does not make incidence width necessary for tractability.

In fact $\tdw(P_\ell)\ge\ell+1$ for $\ell\ge3$: delete all undirected joins from its expression and turn every directed join into an undirected one. This constructs the grid, and is also a usual clique-width expression, whose unions need not have disjoint label sets. The grid has clique-width $\ell+1$ by \cite{GR00}. The direct proof above avoids this external bound.

\subsection{Four fences}

\begin{example}\label{ex:four-fences}
Orient the edges of $\mathrm{Gr}_\ell$, $\ell\ge2$, lexicographically. For each vertex $u$, let $\mathrm{St}_u$ be a star with one edge $p_{u,e}$ per incident grid edge. For each oriented edge $e=uv$, add two isolated $K_2$ components with edges $a_e,b_e$. Let $P^{\mathrm f}_\ell=(H^{\mathrm f}_\ell,R^{\mathrm f}_\ell,\mathrm{id})$ have precisely the relations
\[
 p_{u,e}<a_e>b_e<p_{v,e}.
\]
Its order is a disjoint union of four-element fences; its cover graph is a disjoint union of three-edge paths and has total cycle rank zero. Static homomorphisms are polynomial-time countable: multiply $\sum_y\deg_G(y)^t$ over its star components of $t$ edges.

Partition the classes into whole fences in any order. This is connected and isotone, and its quotient contains the subdivided grid whose nodes are the star centres and whose subdividing vertices are the fence parts. Hence $\cqw(P^{\mathrm f}_\ell)\ge\ell$. The class is explicit and recursively enumerable, so \cref{thm:star-hosts} gives $\#\mathrm W[1]$-hardness in both semantics already on disjoint-star hosts with isolates.
\end{example}

Restricting \cref{thm:criterion} to parts with a least or a greatest element misses this hardness: a part joining the two star edges of a fence must contain the whole fence, which has neither.

\begin{proposition}\label{prop:rooted-fails}
For every $\ell\ge2$ and every isotone ordered partition $C$ of the poset $R^{\mathrm f}_\ell$ of \cref{ex:four-fences} in which every part has a least or a greatest element, $\tw(Q_C)=2$.
\end{proposition}

\begin{proof}
A part with a least element lies in one fence and is comparability-connected; the greatest-element case is dual. Isotonicity makes it convex, hence cover-connected. If it contains both $p_{u,e}$ and $p_{v,e}$, it contains their entire fence path, which has two minimal and two maximal elements, impossible. Thus every part meets at most one star $\mathrm{St}_u$. In $F'_C$, all other block vertices $\{a_e\},\{b_e\}$ have degree one. A cycle would therefore require a part adjacent to two stars $\mathrm{St}_u$, so $F'_C$ is a forest and \cref{lem:star-quotient} gives width two.
\end{proof}

\subsection{Open questions}

The preceding classifications do not settle arbitrary posets. The grid-star class has bounded connected quotient width and is tractable, and no class of bounded connected quotient width is known here to be $\#\mathrm W[1]$-hard.

\begin{question}\label{q:cqw}
Let $\mathcal C$ be a recursively enumerable class of patterns of bounded connected quotient width. Are $\TempHom_{\mathrm w}(\mathcal C)$ and $\TempHom_{\mathrm s}(\mathcal C)$ fixed-parameter tractable?
\end{question}

A positive answer would classify all recursively enumerable classes under $\mathrm{FPT}\ne\#\mathrm W[1]$. By the semantic and host-model equivalences it suffices to answer this for weak counting on simple hosts; no general algorithm is known.

\begin{question}\label{q:blocks}
Let $\mathcal C$ be a class of patterns on which $\tw(T(P))$ is unbounded and in which every block of every cover graph has cycle rank at most $d$. Is $\cqw$ unbounded on $\mathcal C$? Is it unbounded if instead the cover graphs have bounded treewidth?
\end{question}

A positive answer would extend the incidence-treewidth classification by \cref{thm:criterion,thm:algorithm}. Grid stars have cover graphs of unbounded treewidth and do not answer this question. Cactus covers already pose the unresolved choice between contraction and cutting while retaining large quotient treewidth. For the three-level spindles $a<S<c$, \cref{sp:classification} solves the fixed-excluded-minor case; the unrestricted double-star problem remains open. Its remaining obstruction can be stated solely in terms of clique minors.

\begin{proposition}\label{prop:hadwiger-frontier}
There is a function $\varphi$ such that $\tw(G)\le\varphi(r(G))$ for every double-star instance if and only if there is a function $\psi$ such that $\eta(G)\le\psi(r(G))$ for every such instance, where $\eta(G)$ is the largest order of a clique minor.
\end{proposition}
\begin{proof}
The forward direction follows from $\eta(G)\le\tw(G)+1$. Conversely, with $r=r(G)$, replace $\psi$ by an integer upper bound. Then $G$ excludes $K_{\psi(r)+1}$, and \cref{sp:minor-transfer} gives
$\tw(G)\le c_{\psi(r)+1}[918(r+1)+22]$, a function of $r$ alone.
\end{proof}

By \cref{sp:resolution,sp:encoding}, this is equivalently the question whether bounded $\cqw$ bounds the Hadwiger number of $T(P)$ on spindle classes. No unrestricted bound, and hence no full connected-quotient classification, is asserted.

\begin{question}\label{q:width-poly}
Is $\tw(T(P))$ bounded by a polynomial in the toadwidth and the degeneracy of $\Cov(R)$, and is the toadwidth bounded by a polynomial in $\tw(T(P))$?
\end{question}

\Cref{thm:width} gives polynomial bounds when $\Cov(R)$ is a forest and exponential bounds in general.

Further directions are patterns with parallel edges, which \cite[Definition~2.3]{MMR26} allows and which we exclude because the colour of a host edge in \cref{def:host} is determined by its layers only for simple $H$; and fine-grained bounds, since our reductions use many oracle queries and hosts whose order is polynomial in the static target with an exponent depending on the class.

\appendix
\crefalias{section}{appendix}
\crefname{appendix}{Appendix}{Appendices}
\section{Proofs of standard facts}\label{app:facts}

\begin{proof}[Proof of \cref{lem:tw-facts}]
(a) Delete a vertex from all bags, leave the bags unchanged when deleting an edge, and replace both ends $x,y$ of a contracted edge by its new vertex. The occurrence subtrees of $x,y$ intersect at a bag containing $xy$, so their union is connected; no bag grows.

(b) Add $x$ to every bag; this covers $xy$ and increases the width by at most one.

(c) Restrict a decomposition to a nonempty subgraph $F'$ and remove any leaf bag contained in its neighbour. If only one bag remains, every vertex has degree at most its size minus one. Otherwise a leaf bag has a vertex absent from its neighbour; that vertex occurs only in the leaf bag and all its neighbours lie there. Thus every nonempty subgraph has a vertex of degree at most $\tw(F)$.

(d) Root the tree. Each subtree has a unique vertex nearest the root. Choose such a vertex $a$ of greatest depth. For every other subtree, a vertex in its intersection with the chosen subtree has a root path passing through $a$ and its own nearest vertex, the latter no deeper than $a$. Thus $a$ belongs to every subtree. Apply this to the occurrence subtrees of the vertices of a clique.

(e) If $B$ induces a connected subgraph, the union of the occurrence subtrees of its vertices is a subtree: those of the ends of each edge intersect. For two connected vertex sets that intersect or have an edge between them, these unions intersect. By (d), every family of pairwise touching connected sets therefore has a bag meeting every member.
In the $k\times k$ grid, take the crosses $C_{ij}$ consisting of row $i$ and column $j$ of $[k-1]^2$, for $i,j\in[k-1]$, together with $L=\{(i,k):i\in[k]\}$ and $D=\{(k,j):j\in[k-1]\}$. All are connected and pairwise touching: crosses intersect, every cross has an edge to $L$ and to $D$, and $D$ has an edge to $L$. A set meeting all crosses contains at least $k-1$ vertices of $[k-1]^2$, since otherwise some row and some column are both missed. It also contains a vertex of $L$ and a vertex of $D$, which are disjoint from each other and from $[k-1]^2$. Hence a bag has at least $k+1$ vertices.
\end{proof}

\section*{Declarations}
\paragraph{Funding.} No funding was received for this work.
\paragraph{Competing interests.} The author declares no relevant financial or non-financial competing interests.
\paragraph{Data and code availability.}
The results are established by proofs without an external empirical dataset. Supporting scripts and historical check outputs are preserved in the accompanying audit archive; they illustrate selected finite examples and do not replace the proofs.

\section*{Declaration of generative AI and AI-assisted technologies}
OpenAI ChatGPT, Anthropic Claude and Google Gemini were used for mathematical exploration, proof development and review, computational checks, and manuscript preparation. These uses of AI do not constitute independent human verification.

\bibliographystyle{plainnat}
\bibliography{refs}

\end{document}